\documentclass{article}
\usepackage[T1]{fontenc}
\usepackage{microtype,graphicx,booktabs}
\usepackage[hyperfootnotes=false]{hyperref}

\usepackage[preprint]{icml2027}
\usepackage{amsmath,amssymb,amsthm}
\usepackage{tikz}
\usetikzlibrary{arrows.meta}
\newtheorem{theorem}{Theorem}[section]
\newtheorem{lemma}[theorem]{Lemma}
\newcommand{\E}{\mathbb E}
\newcommand{\Prob}{\mathbb P}
\newcommand{\ind}{\mathbf 1}
\newcommand{\eps}{\varepsilon}
\newcommand{\KL}{\mathrm{KL}}
\newcommand{\kl}{\mathrm{kl}}

\newcommand{\para}[1]{\par\addvspace{.5\baselineskip}\noindent\textbf{#1}\enspace\ignorespaces}
\newcounter{algline}
\newcommand{\algstep}[2][0]{%
  \par\refstepcounter{algline}\noindent
  \hangindent=\dimexpr 2em+#1em\relax
  \makebox[2em][r]{\footnotesize\arabic{algline}:\enspace}%
  \hspace*{#1em}#2\par}
\newcommand{\algphase}[2]{%
  \par\vspace{.5\baselineskip}\noindent
  \hyperref[#1]{\textcolor{black}{\textbf{#2}}}\par\vspace{.5\baselineskip}}

\newcommand{\cG}{\mathcal G}

\newcommand{\ee}{\mathrm e}
\newcommand{\sgn}{\operatorname{sgn}}
\newcommand{\Var}{\operatorname{Var}}

\newcommand{\tr}{\operatorname{tr}}
\newcommand{\diag}{\operatorname{diag}}

\newcommand{\dd}{\mathrm d}

\newcommand{\cost}{\mathcal C}
\newcommand{\signcost}{\mathcal S}
\IfFileExists{ueuf.fd}{\newcommand{\fr}{\mathfrak f}}{\newcommand{\fr}{\mathrm{f}}}
\newcommand{\lom}{\log_{\!+}}

\DeclareMathOperator{\sech}{sech}
\DeclareMathOperator{\osc}{osc}
\icmltitlerunning{Trial Complexity of Multi-Platform Autobidding}
\begin{document}
\renewcommand{\today}{December 30, 2026}
\hypersetup{pdfsubject={Preprint},pdfauthor={Yiyang Huang, Zhengyang Liu, Yonglei Yan, Zihe Wang},pdftitle={Trial Complexity of Multi-Platform Autobidding with Predictions and Aggregate Feedback}}
\twocolumn[
\icmltitle{Trial Complexity of Multi-Platform Autobidding\texorpdfstring{\\}{\space}with Predictions and Aggregate Feedback}
\begin{icmlauthorlist}
  \icmlauthor{Yiyang Huang}{bit}
  \icmlauthor{Zhengyang Liu}{bit}
  \icmlauthor{Yonglei Yan}{bit}
  \icmlauthor{Zihe Wang}{ruc}
\end{icmlauthorlist}
\icmlaffiliation{bit}{Beijing Institute of Technology, Beijing, China}
\icmlaffiliation{ruc}{Renmin University of China, Beijing, China}
\icmlcorrespondingauthor{Zhengyang Liu}{zhengyang@bit.edu.cn}
\icmlkeywords{Multi-platform autobidding, return on investment, full-bandit feedback, pure exploration, learning with predictions}
\vskip 0.3in
]
\printAffiliationsAndNotice{}

\begin{abstract}
Online advertisers conduct bidding trials across multiple platforms before deployment to determine where and how much to bid. To reduce the number of trials, advertisers use predictions of the value and payment of different bids. In this paper, we study multi-platform autobidding with predictions and aggregate feedback under budget and return-on-investment (ROI) constraints. In particular, we establish a threshold for the prediction error bound that depends on the advertiser's tolerance for value loss. When advertisers must keep almost all platforms active, lowering the prediction error bound below this threshold can reduce the optimal trial limit from quadratic to linear in the number of platforms. We also show that when each platform offers at least two nonzero bid levels, testing the fewest platforms allowed minimizes the number of trials up to a constant factor. With only one nonzero bid level, varying the trial size can save a polynomial factor over the best fixed size.
\end{abstract}

\section{Introduction}\label{sec:intro}
In online ad auctions, the same ad may appeal more to users on one platform than on another, leading to different costs and returns. Even on a single platform, raising the bid may yield diminishing marginal returns. An advertiser may therefore obtain more value by spreading its budget across platforms. This motivates multi-platform autobidding under a shared budget constraint and an overall return-on-investment (ROI) constraint \citep{deng}. ROI is total value divided by total payment. The advertiser chooses where and how much to bid to maximize total expected value while meeting both constraints.

\para{Trials and Predictions.}
Untested bids can waste money and reduce returns. Advertisers therefore run \emph{trials} on live traffic before deployment to estimate the value and payment of different bids. Each trial costs time and money. To reduce the number of trials, advertisers can train a model on historical data to make \emph{predictions} of expected value and payment \citep{aggarwal}. Predictions guide the choice of bids to test, and the trial results guide the choice of bids for deployment. The difference between a predicted value or payment and its true mean is the \emph{prediction error}. Advertisers therefore seek more accurate predictions to reduce the number of trials. Let $E$ bound the root mean square prediction error across platforms for value and payment separately. We write $E=\eta u$, where $u$ is the tolerance the advertiser sets for average value loss per platform and $\eta$ measures the bound relative to $u$. This raises two natural questions. \emph{How small must $E$ be to substantially reduce the number of trials? When does further reducing $E$ leave the order of the trial limit unchanged?}

\para{Aggregation.}
During a trial, the advertiser may need to keep several platforms active to maintain audience coverage. Ads on several platforms may influence the same purchase. Crediting its full value to the platform that received the last click can therefore obscure the contributions of the others \citep{likannan2014}. The advertiser can avoid assigning purchases to platforms by counting each purchase once and reporting only total value and total payment. We call these two totals \emph{aggregate feedback}. Each trial tests nonzero bids on $k$ of the $n$ platforms. The \emph{trial size} $k$ ranges from a minimum $l$ to a maximum $r$, so $l\le k\le r$. The advertiser varies the participating platforms to learn about individual bids. Larger trials cover more platforms but can make their contributions harder to distinguish. \emph{How should the advertiser choose $k$ within this range to minimize the number of trials needed?}

\citet{rejwan} estimate individual rewards by comparing totals from groups of $k$ arms. In our setting, the advertiser must learn about both value and payment to choose bids under budget and ROI constraints. It remains unclear how prediction accuracy and trial size affect the number of trials needed. With two nonzero bid levels per platform ($m=2$), $l=n-1$ and fixed positive risks of an unacceptable plan and a late decision, we prove that lowering the prediction error bound $E$ from $3u$ to $u$ reduces the optimal trial limit from $\Theta(n^2/u^2)$ to $\Theta(n/u^2)$. Theorem~\ref{thm:window-full} in Appendix~\ref{ap:critical} extends this comparison to any admissible $l$. The limit falls from $\Theta(n^2/((n-l)u^2))$ to $\Theta(n/u^2)$. Thus, accurate predictions become particularly valuable when the advertiser can pause only a few platforms. The size of the reduction also matters. We identify a critical window around $2u$ in which lowering $E$ leaves the order of the trial limit unchanged. We also establish that the minimum trial size achieves the optimal order when each platform offers at least two nonzero bids. With one nonzero bid, the same choice can increase the trial limit by a polynomial factor.

\subsection{Main Results}\label{sec:main}
Each of the $n$ platforms offers $m$ nonzero bid levels, and each trial covers $k\in[l,r]$ platforms. At the lowest nonzero bid, $E=\eta u$ bounds the root mean square prediction errors in value and payment separately. The advertiser sets the average loss allowance $u$, and $\eta$ may vary with $n$. We bound two risks for a planned limit of $t$ trials. For any predictions, the probability that the recommended plan exceeds a tolerance for value loss, budget violation or ROI violation must be at most $\delta$. When both errors are at most $E$, the probability of an \emph{overrun} (more than $t$ trials) must be at most $\beta$. For each algorithm $\pi$ meeting the first requirement, let $q_\pi(\eta,\beta)$ be the smallest $t$ meeting the second. Taking the infimum over such algorithms gives the \emph{optimal trial limit} $Q_\eta^{[l,r]}(\beta)$, or $Q_\eta(\beta)$ when the interval is clear. We use $\lesssim$, $\gtrsim$ and $\asymp$ for upper, lower and two-sided bounds up to constant factors. We will formalize the model in Section~\ref{sec:model}.

\para{The Value of Predictions.}
Suppose the advertiser can pause at most one platform per trial ($l=n-1$). Theorem~\ref{thm:general} identifies how far the prediction error bound must fall to reduce the order of the optimal trial limit in this setting.

\begin{theorem}[Optimal trial limit]\label{thm:general}
Let $n\ge2$, $l=n-1$, $l\le r\le n$ and $0<u\le1/16$. Fix $m\ge2$ and $0<\delta,\beta\le1/3$. For $\eta\ge0$, let $g=\min\{1,|\eta-2|\}$. Then
\begin{equation}\label{eq:mainrates}
 Q_\eta(\beta)\asymp\frac{1}{u^2}
 \begin{cases}
 n^2g^2, & \eta>2+n^{-1/4},\\
 n^{3/2}, & |\eta-2|\le n^{-1/4},\\
 n/g^2, & \eta<2-n^{-1/4}.
 \end{cases}
\end{equation}
The comparison constants depend only on $m,\delta,\beta$. Given $\eta$ and $\beta$, there exists an algorithm $\pi$ that stops almost surely, satisfies the first risk requirement for any predictions and achieves $q_\pi(\eta,\beta)\le C Q_\eta(\beta)$ for an absolute constant $C$.
\end{theorem}

For fixed $u$, lowering $\eta$ from a fixed value above $2$ to one below $2$ reduces the trial limit from quadratic to linear in $n$. This linear cost remains even with perfect predictions.

\begin{figure}[t]
\centering
\begin{tikzpicture}[x=1.038cm,y=0.98cm,font=\footnotesize,line cap=round,line join=round]
\definecolor{cold}{HTML}{1659A2}
\definecolor{warm}{HTML}{B74023}
\definecolor{band}{HTML}{DDF3ED}
\definecolor{edge}{HTML}{086E65}
\definecolor{ink}{HTML}{162C42}
\fill[band] (2.78,0) rectangle (4.02,3.51);
\foreach \y/\p in {.28/1,1.01/{5/4},1.74/{3/2},2.47/{7/4},3.2/2}{
  \draw[black!16,thin] (0,\y)--(6.8,\y);
  \ifdim\y pt<.3pt
    \node[left,inner sep=2pt] at (0,\y) {$\frac{n}{u^2}$};
  \else
    \node[left,inner sep=2pt] at (0,\y) {$\frac{n^{\p}}{u^2}$};
  \fi}
\draw[edge,densely dashed] (2.78,0)--(2.78,3.51) (4.02,0)--(4.02,3.51);
\draw[ink,-{Stealth[length=3pt]}] (0,0)--(0,3.62);
\node[ink,anchor=west,inner sep=0pt] at (.11,3.47) {Order of $Q_\eta(\beta)$};
\draw[ink,-{Stealth[length=3pt]}] (0,0)--(6.94,0) node[right,inner sep=1pt] {$\eta$};
\foreach \x/\lab in {0/0,1.28/1,5.52/3}{
 \draw[ink] (\x,0)--(\x,-.07) node[below,inner sep=2pt] {\vphantom{$n^{-\frac{1}{4}}$}$\lab$};}
\draw[ink] (2.78,0)--(2.78,-.07) node[below,xshift=-2pt,inner sep=2pt] {$2-n^{-\frac{1}{4}}$};
\draw[ink] (4.02,0)--(4.02,-.07) node[below,xshift=2pt,inner sep=2pt] {$2+n^{-\frac{1}{4}}$};
\draw[cold,line width=1.08pt] (0,.28)--(1.28,.28) .. controls (1.63,.52) and (1.92,.77) .. (2.14,1.01) .. controls (2.40,1.29) and (2.59,1.51) .. (2.78,1.74);
\draw[warm,line width=1.08pt] (4.02,1.74) .. controls (4.21,1.97) and (4.40,2.19) .. (4.66,2.47) .. controls (4.88,2.71) and (5.17,2.96) .. (5.52,3.2)--(6.8,3.2);
\draw[ink,line width=1.14pt] (2.78,1.74)--(4.02,1.74);
\foreach \x in {2.78,4.02}{\fill[ink] (\x,1.74) circle(1.45pt);}
\fill[cold] (2.14,1.01) circle(1.6pt);
\fill[warm] (4.66,2.47) circle(1.6pt);
\node[cold] at (1.24,1.47) {$2-n^{-\frac{1}{8}}$};
\node[warm] at (5.56,2.01) {$2+n^{-\frac{1}{8}}$};
\node[edge,fill=band,inner sep=1pt,align=center,font=\scriptsize] at (3.4,.96) {Critical\\window};
\draw[edge,{Stealth[length=2.7pt]}-{Stealth[length=2.7pt]}] (2.81,2.96)--(3.99,2.96);
\node[edge,fill=band,inner sep=.5pt,font=\scriptsize] at (3.4,2.48) {$2n^{-\frac{1}{4}}$};
\end{tikzpicture}
\caption{Order of the optimal trial limit as a function of the prediction error multiplier $\eta$ for $l=n-1$. The shaded window has width $2n^{-\frac{1}{4}}$. The trial limits at the two marked points differ by a factor of order $\sqrt n$.}
\label{fig:transition}
\end{figure}
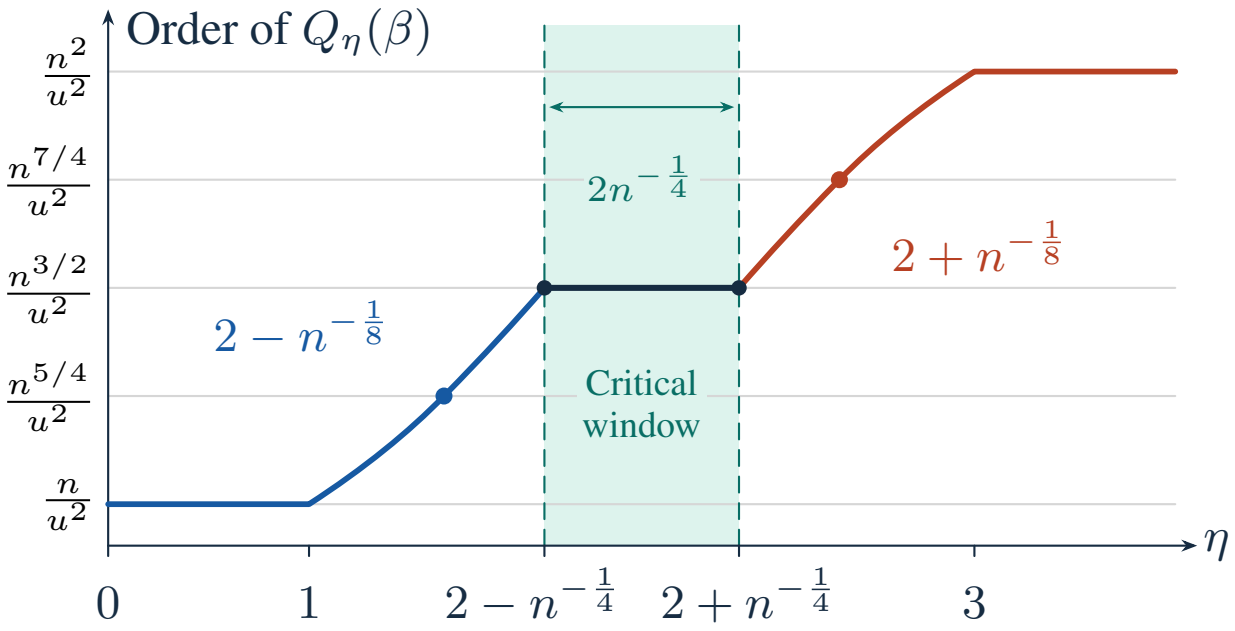

What if $\eta$ crosses $2$ by a smaller amount? Throughout the shaded window $|\eta-2|\le n^{-1/4}$ in Figure~\ref{fig:transition}, the trial limit remains of order $n^{3/2}/u^2$, even as $E$ falls below $2u$. The marked points $\eta=2\pm n^{-1/8}$ lie on opposite sides of the window. Both give $g=n^{-1/8}$, so~\eqref{eq:mainrates} yields $\Theta(n^{7/4}/u^2)$ on the right and $\Theta(n^{5/4}/u^2)$ on the left.

In Theorem~\ref{thm:window-full} of Appendix~\ref{ap:critical}, we extend the result to any admissible trial-size interval $[l,r]$. The window width depends on $n-l$, and lowering $E$ from $3u$ to $u$ saves a factor of order $n/(n-l)$ in trials. We derive both results from Theorem~\ref{thm:full}. For fixed $\eta\ne2$, Theorem~\ref{thm:fixed-eta} also allows $m$ and $\delta$ to vary.

\para{Optimal Trial Sizes.}
We next compare three ways to choose $k\in[l,r]$. The advertiser can use the \emph{minimum} size $l$, choose a \emph{fixed} size before seeing predictions, or use a \emph{variable} size across trials. Let $Q_{\rm fix}$ be the optimal trial limit for the best deterministic fixed size in $[l,r]$. To measure the cost of restricting the size to $[l,r]$, we compare this limit with the best unrestricted fixed-size limit $Q_{\rm best}:=\min_{1\le k<n}Q_\eta^{[k,k]}(\beta)$. In Theorem~\ref{thm:sizes}, we establish how the number of bid levels determines whether varying the size can help.

\begin{theorem}[Optimal trial sizes]\label{thm:sizes}
Let $1\le l\le r\le n$, $l<n$, $0<u\le1/16$, $0<\delta\le1/3$, $0\le\beta\le1/3$ and $\eta\ge0$. When $m\ge2$,
\begin{equation}\label{eq:minimum}
Q_\eta^{[l,l]}(\beta) \asymp Q_{\rm fix} \asymp Q_\eta^{[l,r]}(\beta).
\end{equation}
When $m=1$ and $u$ is fixed,
\begin{equation}\label{eq:separate}
Q_\eta^{[l,l]}(\beta) \ge Q_{\rm fix} \asymp_u\max\bigl\{Q_{\rm best},Q_\eta^{[l,r]}(\beta)\bigr\}.
\end{equation}
The constants in \eqref{eq:minimum} are absolute. The subscript in \eqref{eq:separate} permits dependence only on $u$. If $m\ge2$ and $l\le n/2$, the common order in \eqref{eq:minimum} is $(n\log m+\log(1/\delta))/u^2$.
\end{theorem}

When $m\ge2$, equation~\eqref{eq:minimum} shows that varying the trial size cannot improve the order achieved by the minimum size. When $m=1$, always using the minimum size can be a poor choice. More specifically, for $\eta=2$, $[l,r]=[1,\lfloor n/2\rfloor]$ and fixed positive $u,\delta,\beta$, the trial limits for these three choices are $\Theta(n^{2/3})$, $\Theta((n\log n)^{2/5})$ and $\Theta(n^{1/3})$, respectively. Thus, varying the size reduces the trial limit by a factor of $\Theta(n^{1/3})$ compared with always using the minimum size. We give the details in Appendix~\ref{ap:sizes}.

\subsection{Related Work}\label{sec:related}

\para{Autobidding and Resource Constraints.}
Related work studies bandits with knapsacks \citep{knapsack}, regret and pacing in autobidding \citep{lucier}, and equilibrium computation in generalized second-price auctions \citep{exactauto,fewgsp} and second-price pacing markets \citep{fewbuyers,fewgoods}. \citet{deng} study bidding under shared budget and ROI constraints with separate feedback from each channel. We study the same constraints with aggregate feedback. To reduce the number of queries, \citet{aggarwal} use predicted optimal bids to narrow the search. We predict expected value and payment at the lowest nonzero bid and use trials to learn the gains from higher bids.

\para{Identification from Linear Observations.}
To choose platforms, we draw on experimental design in linear bandits \citep{soare,fiez,game} and on comparisons of aggregate feedback in top-$k$ identification \citep{rejwan} and combinatorial pure exploration \citep{du}. Since several bid plans may be acceptable, we prove the lower bound using change-of-measure arguments from fixed-confidence identification \citep{kcg,garivier} and its extension to multiple answers \citep{multi}.

\para{Predictions with Guarantees.}
Learning-augmented algorithms provide guarantees even for poor predictions \citep{lykouris,purohit}. Prediction-powered and active inference use observations to correct predictions \citep{ppi,active}. We use aggregate feedback to check the predicted values and payments. If the checks fail, we learn from scratch on fresh trials. This protects the quality of the plan even with inaccurate predictions.

\section{Preliminaries}\label{sec:model}
Each advertiser goes through three stages, \emph{prediction}, \emph{trials} and \emph{deployment}. The advertiser uses predictions of expected value and payment to choose which platforms and bids to test. After each trial, the advertiser observes only the total value and total payment across these platforms. The advertiser uses this aggregate feedback to decide whether to run another trial or choose a bid plan for deployment.

\subsection{Multi-Platform Autobidding}\label{sec:market}
The advertiser chooses bids on $n\ge2$ platforms indexed by $[n]=\{1,\ldots,n\}$, each offering $m\ge1$ nonzero bid levels. On platform $i\in[n]$, let $b_{ij}$ denote the bid at level $j$, where $0\le j\le m$ and $0=b_{i0}<b_{i1}<\cdots<b_{im}$. Bid $b_{ij}$ yields a random value and payment with means $v_{ij}$ and $p_{ij}$, respectively. A zero bid skips the platform and yields zero value and payment. Otherwise, we draw them independently from fixed unknown distributions on $[0,1]$. Draws are independent across platforms and trials. We assume that both means increase strictly with the bid level. To model diminishing returns, we assume that the marginal payment per unit of value, $\frac{p_{ij}-p_{i,j-1}}{v_{ij}-v_{i,j-1}}$, is nondecreasing in $j$ for $1\le j\le m$. Thus each extra unit of expected value costs at least as much as the last.

A \emph{bid plan} $X$ specifies a bid or a mixture of two adjacent bids on each platform. We sum expected values and payments across platforms to obtain $V(X)$ and $P(X)$, respectively, using linear interpolation for mixtures. A plan is \emph{feasible} if these totals satisfy two constraints. The budget constraint limits total expected payment to the public budget $B\ge0$. The ROI constraint limits payment per unit of value to $\tau\ge0$, which requires $V(X)/P(X)\ge1/\tau$ when $\tau>0$ and $P(X)>0$. Our benchmark is the maximum feasible expected value $V^*$, given by
\[
 V^*=\max_X\{V(X): P(X)\le B,\ P(X)\le\tau V(X)\}.
\]
With unknown means, finding an optimal plan can take many trials. The advertiser therefore tolerates a \emph{value loss} $V^*-V(X)$ of up to $\eps$, or $u=\eps/n$ per platform on average, where $0<u\le1/16$. The value requirement is therefore $(V^*-V(X))/n\le u$.

\subsection{Predictions}\label{sec:predictions}
We consider predictions only for the lowest nonzero bid $b_{i1}$ on each platform. The advertiser can use historical data to predict $v_{i1}$ and $p_{i1}$ and trials to estimate gains from higher bids. We clip the value prediction $\hat v_i$ and payment prediction $\hat p_i$ to $[0,1]$. Let $E=\eta u$ bound each root mean square \emph{prediction error} across platforms, with $\eta\ge0$. The budget $B$, the cap $\tau$ and the outcome distributions define a \emph{market}. An input consists of a market and the predictions. We write $\cG_\eta$ for the set of inputs satisfying
\[
 \sqrt{\tfrac1n\sum_{i=1}^n(v_{i1}-\hat v_i)^2}\le E,\quad
 \sqrt{\tfrac1n\sum_{i=1}^n(p_{i1}-\hat p_i)^2}\le E.
\]
To compare the errors on each platform with the tolerance $u$, we define the \emph{normalized errors}
\[
 \xi_i^{(1)}=(v_{i1}-\hat v_i)/u,\qquad
 \xi_i^{(2)}=(\hat p_i-p_{i1})/u.
\]
We reverse the sign of the payment error so that a positive error always favors the advertiser. It indicates either higher value or lower payment than predicted. For both value and payment, the mean squared normalized error across platforms is at most $\eta^2$. The advertiser cannot check these bounds directly because the means are unknown.

\subsection{Trials and Aggregate Feedback}\label{sec:trials}
To learn these means, the advertiser tests bids on a \emph{panel} of $k$ platforms. The \emph{trial size} $k$ lies in $[l,r]$, where $1\le l\le r\le n$ and $l<n$. In trial $t$, the advertiser selects a panel $K_t\subseteq[n]$ of size $k_t=|K_t|\in[l,r]$ and chooses one of the $m$ nonzero bid levels on each selected platform. The advertiser observes only \emph{aggregate feedback}, consisting of the panel's total value and total payment. Given the predictions and past feedback, a \emph{trial policy} $\pi$ either stops and recommends a plan or selects the next panel and bids.

\para{Trial Deadline.}
Repeated trials with the same panel and bids can produce different totals. We call deviations from the expected totals \emph{observation noise}. Since the policy uses these observations to decide when to stop, the number of trials $T$ is random. For a planned limit of $t$ trials, an \emph{overrun} occurs if $T>t$. Its probability $\Prob_\pi(T>t)$ accounts for both observation noise and the policy's random choices. Given an overrun risk limit $0\le\beta\le1/3$, we define the \emph{deadline} $q_\pi(\eta,\beta)$ as the least nonnegative integer $t$ for which this probability is at most $\beta$ on every input in $\cG_\eta$.
\begin{equation}\label{eq:deadline}
 q_\pi(\eta,\beta)=\inf\{t:\sup_{\cG_\eta}\Prob_\pi(T>t)\le\beta\}.
\end{equation}
We hold all other parameters fixed. If no finite $t$ suffices, the deadline is infinite. For $\beta=0$, the policy must meet the deadline almost surely on $\cG_\eta$.

\subsection{Deployment and Performance Guarantees}\label{sec:guarantees}
After the trials, the advertiser deploys a bid plan $X$. Since $[l,r]$ restricts only trial sizes, $X$ may use any number of platforms, including zero. The budget and ROI constraints apply only to deployment. Even if the policy meets its deadline, $X$ may still violate these constraints. To check these constraints and measure value loss, we use the plan's total expected value $V=V(X)$ and payment $P=P(X)$.

\para{Bid Plan Quality.}
The policy chooses a plan using estimates of these two quantities. We therefore allow the plan to lose up to $\eps=nu$ in value relative to the best feasible plan and to exceed the budget by up to $\eps$. A loss of $\eps$ in value and an increase of $\eps$ in payment together raise $P-\tau V$ by $(1+\tau)\eps$. We call a plan \emph{acceptable} if it satisfies all three bounds below.
\begin{equation}\label{eq:reliable}
\left\{
\begin{aligned}
 V&\ge V^*-\eps,\\
 P&\le B+\eps,\\
 P-\tau V&\le(1+\tau)\eps.
\end{aligned}
\right.
\end{equation}
Let $0<\delta\le1/3$ bound the probability of recommending an unacceptable plan. We call a policy \emph{reliable} if, for every market and any predictions, it stops almost surely and recommends an acceptable plan with probability at least $1-\delta$. We count unacceptable plans as failures even when the policy returns them after the deadline.

\para{Optimal Trial Limit.}
We bound the failure probability by $\delta$ for all inputs and the overrun probability by $\beta$ only for inputs in $\cG_\eta$. We define the \emph{optimal trial limit} $Q_\eta^{[l,r]}(\beta)$ as the infimum of the deadlines in \eqref{eq:deadline} over all reliable policies.
\[
 Q_\eta^{[l,r]}(\beta)=\inf_{\pi\ \mathrm{reliable}}q_\pi(\eta,\beta).
\]
We write $Q_\eta(\beta)$ when the interval is clear.

\para{Choice of $u$, $\delta$ and $\beta$.}
We assume $u\le1/16$ to keep trial outcomes in $[0,1]$ in the markets we construct for the lower bound. The restrictions $\delta,\beta\le1/3$ ensure that on $\cG_\eta$ a reliable policy returns an acceptable plan by its deadline with probability at least $1-\delta-\beta\ge1/3$. We use these guarantees in Lemma~\ref{lem:bounded-counts}.

\section{Analysis of the Optimal Trial Limit}\label{sec:rate}
We study how the prediction error bound and trial size affect the optimal trial limit. To see why improving a plan can save trials, suppose its average value loss is just below $u$. Even a small estimation error can obscure whether the plan meets the value requirement in \eqref{eq:reliable}. We can use some trials to identify platforms that yield more value or cost less than predicted. Favoring these platforms can reduce the loss enough that we need fewer trials to verify the plan.

We balance these costs in Section~\ref{sec:scale}, then use the balance to explain the critical window in Section~\ref{sec:window} and compare trial sizes in Section~\ref{sec:window-sizes}. In Sections~\ref{sec:alg} and~\ref{sec:lower}, we prove matching upper and lower bounds.

\subsection{Allocating Trials}\label{sec:scale}
We now decide how to divide trials between improving a plan and checking its value, budget and ROI guarantees. \emph{How many trials should we spend improving the plan to minimize the total number of trials?}

We multiply trial counts by $I=u^2\min\{l,n-l\}/l$ to normalize costs. In Section~\ref{sec:necessary}, we show why a trial reveals at most $O(I)$ information in the markets we construct. The baseline cost $D=\log(1/\delta)+(I/u^2)n\log m$ covers failure risk and comparisons of nonzero bids. We use natural logarithms. It remains to decide where to bid.

Let $x\in[0,1]$ measure how strongly we favor platforms that outperform their predictions. A larger $x$ raises the cost $\signcost(x)$ of estimating error signs but leaves more room for error in verification. We measure this \emph{verification margin} $\varrho$ in units of $u$ and model it by $2-\eta+x$ clipped to $[0,1]$. Write $\cost(\varrho)$ for the normalized verification cost, with $\cost(0)=\infty$. Estimating first-bid outcomes from scratch costs $n$ beyond the baseline. We take the cheaper option, so $\mathcal T_\eta(x)=\min\{n,\cost(\varrho)\}$. Lemma~\ref{lem:balance} tells us how to choose $x$.

\begin{lemma}[Optimal Trial Allocation]\label{lem:balance}
Both $\signcost$ and $\mathcal T_\eta$ are continuous on $[0,1]$. As $x$ increases, $\signcost(x)$ increases strictly from zero to at least $n$, while $\mathcal T_\eta(x)$ is nonincreasing and lies in $(0,n]$. Hence a unique $x_*\in(0,1]$ satisfies
\begin{equation}\label{eq:crossing}
 \signcost(x_*)=\mathcal T_\eta(x_*).
\end{equation}
The sum at this point is at most twice its minimum, since
\begin{equation}\label{eq:allocation}
 \signcost(x_*)\le\min_{0\le x\le1}\{\signcost(x)+\mathcal T_\eta(x)\}\le2\signcost(x_*).
\end{equation}
\end{lemma}

Below $x_*$, verification or learning from scratch costs at least $\signcost(x_*)$. Above $x_*$, sign estimation alone costs at least as much. We thus budget $O(\signcost(x_*)/I)$ trials to improve the plan. By Theorem~\ref{thm:full} and Appendix~\ref{ap:closed}, adding $D$ to the minimum in \eqref{eq:allocation} and dividing by $I$ gives
\[
 Q_\eta(\beta)\asymp\frac{D+\signcost(x_*)}{I}.
\]
We give the cost formulas in Appendix~\ref{sec:coef} and prove Lemma~\ref{lem:balance} in Appendix~\ref{ap:balance}.

\subsection{Proof of Theorem~\ref{thm:general}}\label{sec:window}
We prove Theorem~\ref{thm:general} by setting $l=n-1$ in Theorem~\ref{thm:window-full}, which covers every admissible interval $[l,r]$. In Appendix~\ref{ap:general}, we combine the bounds in Sections~\ref{sec:recover} and~\ref{sec:lower-proof} to prove Theorem~\ref{thm:full}. In Appendix~\ref{ap:critical}, we use Lemma~\ref{lem:balance} to evaluate this bound near $E=2u$ and obtain Theorem~\ref{thm:window-full}.

For $l=n-1$ and fixed $m,\delta,\beta$ as in Theorem~\ref{thm:general}, $D\asymp1$ and $I\asymp u^2/n$. At $\eta=2$ the verification margin is $x$, so we balance $\signcost(x)=nx^2$ against $\mathcal T_2(x)\asymp\min\{n,1/x^2\}$. This gives $x_*\asymp n^{-1/4}$ and cost $\Theta(\sqrt n)$, or $\Theta(n^{3/2}/u^2)$ trials. For $|\eta-2|\le n^{-1/4}$ and large $n$, taking $x=2n^{-1/4}$ keeps the margin of order $n^{-1/4}$. Both costs then have order $\sqrt n$. Decreasing $x$ cannot lower the verification cost, and increasing it cannot lower the cost of estimating signs.

\begin{proof}[Proof of Theorem~\ref{thm:general}]
Set $l=n-1$ in Theorem~\ref{thm:window-full}. Since $n-l=1$, the logarithmic correction equals one and the window has half-width $n^{-1/4}$. Thus \eqref{eq:window-full} gives all three cases of \eqref{eq:mainrates} with the same algorithm guarantee.
\end{proof}

\subsection{Proof of Theorem~\ref{thm:sizes}}\label{sec:window-sizes}
We prove Theorem~\ref{thm:sizes} using two lower bounds on $Q_{\rm fix}$. Dropping the interval restriction gives $Q_{\rm best}$ because size $n$ alone precludes reliability, as shown in Appendix~\ref{ap:sizes}. Allowing sizes to vary in $[l,r]$ gives $Q_\eta^{[l,r]}(\beta)$.

Since $l$ is always an admissible fixed size, we have
\[
 \max\{Q_{\rm best},Q_\eta^{[l,r]}(\beta)\}
 \le Q_{\rm fix}\le Q_\eta^{[l,l]}(\beta).
\]
Each replacement needs one platform inside the panel and one outside. At size $k$, we can replace at most $h_k=\min\{k,n-k\}$ platforms. The size $k_+=\max\{l,\min(r,\lceil n/2\rceil)\}$ maximizes $h_k$ on $[l,r]$. For $m=1$ and $l<n/2$, small panels help locate large errors but limit replacements. Lemma~\ref{lem:fixedsize} balances these costs. We prove it in Appendix~\ref{ap:sizes}.

\begin{lemma}[Choice of a Fixed Trial Size]\label{lem:fixedsize}
Let $m=1$, $l<n/2$ and fix $u$. If $\eta\le7/4$, then $Q_\eta^{[k_+,k_+]}(\beta)\lesssim_u Q_\eta^{[l,r]}(\beta)$. If $\eta>7/4$, there is a size $k_*\le\lceil n/2\rceil$ with $Q_\eta^{[k_*,k_*]}(\beta)\asymp_u Q_{\rm best}$ such that $k=\min\{k_+,\max(l,k_*)\}$ satisfies
\[
 Q_\eta^{[k,k]}(\beta)\lesssim_u Q_{\rm best}+Q_\eta^{[l,r]}(\beta).
\]
\end{lemma}

For $\eta\le7/4$, even $x=0$ leaves a margin of at least $1/4$. We choose $k_+$ to maximize the number of replacements during verification. For $\eta>7/4$, we clip $k_*$ to $[l,k_+]$. Raising it to $l$ can make large errors harder to locate. Lowering it to $k_+$ can make smaller errors harder to estimate. We bound either extra cost in terms of $Q_\eta^{[l,r]}(\beta)$ in Appendix~\ref{ap:sizes}.

\begin{proof}[Proof of Theorem~\ref{thm:sizes}]
We compare $[l,r]$ and $[l,l]$ using Theorem~\ref{thm:full}. If $l\ge n/2$, both give $k_+=l$. Since \eqref{eq:general} depends on the interval only through $l$ and $k_+$, both limits have the same order. If $m\ge2$ and $l\le n/2$, both give $I=u^2$ and $D=\log(1/\delta)+n\log m\gtrsim n$. The extra cost in \eqref{eq:general} is at most $n$, so both limits have order $D/u^2$. For $m\ge2$, this places $Q_{\rm fix}$ between two limits of the same order, proving \eqref{eq:minimum}.

For $m=1$, fix $u$. If $l<n/2$, Lemma~\ref{lem:fixedsize} bounds $Q_{\rm fix}$ by the sum of the lower bounds up to a factor depending only on $u$. Their sum is at most twice their maximum. Together with the case $l\ge n/2$, this proves \eqref{eq:separate}.
\end{proof}

\section{Upper Bound on Trial Numbers}\label{sec:alg}
We construct a trial policy attaining the upper bound in Theorem~\ref{thm:full}. We must control the failure risk $\delta$ for any predictions, but the overrun risk $\beta$ applies only on $\cG_\eta$. This lets us spend extra trials when the predictions prove misleading.

In Phase I of Algorithm~\ref{alg:point}, we choose a trial budget before observing outcomes. For a normalized budget $0\le z\le n$, define $x(z)$ by $\signcost(x(z))=z$. Does $z$ also cover verification or learning from scratch? By Lemma~\ref{lem:budget}, $\mathcal T_\eta(x(z))\le z$ first holds at the crossing in Lemma~\ref{lem:balance}. We search a grid of powers of two from $1$ to $n$, including $n$ itself. The first passing budget $z_g$ satisfies $\signcost(x_*)\le z_g\le2\signcost(x_*)$. Set $x_g=x(z_g)$.

We first fix a large constant $K_*$ to scale the Phase II margin, then a small cutoff $c>0$ as in Appendix~\ref{ap:phasecost}. If $D+z_g\ge cn$, learning from scratch costs only a constant factor more, so we go directly to Phase III. Otherwise, we build and verify a candidate in Phase II and use the Phase III fallback if verification or recovery fails.

\begin{algorithm}[!htbp]
\caption{Trial Policy for Panels of Size $l$ to $r$}\label{alg:point}
\small\raggedright\setlength{\parskip}{0pt}
\setcounter{algline}{0}
\noindent\makebox[4em][l]{\textbf{Input}}Predictions, $n,m,B,\tau,[l,r],u,\delta,\eta,\beta$.\par
\noindent\makebox[4em][l]{\textbf{Output}}A bid plan using adjacent bid levels.\par
\algphase{lem:budget}{Phase I. Choose a Trial Strategy}
\algstep{Normalize the inputs as in Appendix~\ref{ap:phasecost}.}
\algstep{Find the first grid budget $z_g$ passing \eqref{eq:budgettest} by bisection.}
\algstep{Set $x_g=x(z_g)$ as in Lemma~\ref{lem:budget}.}
\algstep{\textbf{if} $D+z_g\ge cn$ \textbf{then} go to Step~\ref{line:full}.}
\algphase{sec:choose}{Phase II. Build and Verify a Bid Plan}
\algstep{\textbf{if} $\eta\le 2^{-10}$ \textbf{then}}
\algstep[1]{Check the value and payment predictions.}
\algstep[1]{\textbf{if} $m\ge2$ \textbf{then} estimate gains at size $l$.}
\algstep{\textbf{else}}
\algstep[1]{Set the initial margin $d=\min\{1/4,\max(0,2-\eta)\}$.}
\algstep[1]{Set the verification margin $\varrho=\max\{d,K_*x_g\}$.}
\algstep[1]{Screen at size $l$ and estimate the remaining error sums.}
\algstep[1]{\textbf{if} $\varrho>d$ \textbf{then} adjust bid probabilities using error signs.}
\algstep[1]{Calibrate the estimated value and payment pairs.}
\algstep{\textbf{end if}}
\algstep{\textbf{if} any check fails \textbf{then} go to Step~\ref{line:full}.}
\algstep{Optimize over the convex hull of the estimated pairs.}
\algstep{\textbf{if} adjacent bids can be recovered \textbf{then return} them.}
\algphase{sec:panel}{Phase III. Learn from Scratch}
\algstep{\label{line:full}Run fresh trials and \textbf{return} the fallback plan.}
\end{algorithm}

\subsection{Learning from Aggregate Feedback}\label{sec:panel}
In Phases II and III, we estimate individual bid outcomes by comparing panel totals. At the first nonzero bid, replacing panel member $i$ with an outside platform $i'$ changes expected value by $v_{i'1}-v_{i1}$. A common shift in first-bid values leaves all differences unchanged. To recover the mean, we sample panels of size $k$ with equal probability. Each platform appears with probability $k/n$, so the expected total divided by $k$ gives the mean.

For higher bids, we keep the panel fixed. Raising only the bid on platform $i$ to level $j$ changes expected value by $v_{ij}-v_{i1}$. Adding this gain to the first-bid value gives the value at level $j$. We estimate payments in the same way.

Even unchanged bids contribute random fluctuations. Let $N$ be the number of comparisons. To estimate several differences at once, we use the orthogonal sign sequences in Appendix~\ref{ap:panels}. Multiplying the observations by one sequence and averaging isolates one difference in expectation, with variance $O(k/N)$ at size $k$ \citep{hoeffding}.

In Phase III, we estimate first-bid outcomes and gains from scratch. In Phase II with $\eta\le2^{-10}$, we test whether the mean absolute error exceeds $u/128$ for value or payment. The random signs in Appendix~\ref{ap:windowtest} help detect errors that cancel in a total. If both tests pass, we use the first-bid predictions and estimate only gains. Appendix~\ref{sec:coef} defines the cost $s_\eta$ of controlling false rejections. We prove Lemma~\ref{lem:basic} in Appendix~\ref{ap:search}.

\begin{lemma}[Fallback and small-error experiments]\label{lem:basic}
The fallback violates \eqref{eq:reliable} with probability at most $\delta/2$ and costs $O(D+n)$. For $\eta\le2^{-10}$, a candidate costs $O(D+s_\eta)$.
\end{lemma}

\subsection{Constructing and Verifying a Bid Plan}\label{sec:choose}
In Phase II we use the estimates from Section~\ref{sec:panel} to decide where and how much to bid. For a weight $w\in[0,1]$ on value, we score a plan by $wV-(1-w)P$. On each platform we add the estimated gains to the predicted first-bid score. A first-bid error shifts all nonzero scores equally. It preserves their ranking but can move the highest score across zero, the score for skipping the platform.

On each platform, let $\theta$ be the highest estimated nonzero bid score in units of $u$. Near zero, a small error can reverse the decision to bid. We use the highest-scoring nonzero bid with probability $1/2+\theta/4$ clipped to $[0,1]$ and otherwise skip the platform. We call this probability the \emph{activation weight}.

Lemma~\ref{lem:activation-loss} explains the threshold $E=2u$ and will be proved in Appendix~\ref{ap:candidate-details}.

\begin{lemma}[Score loss under predictions]\label{lem:activation-loss}
On $\cG_\eta$ with exact gains, the activation rule loses at most $u(1/2+\eta^2/8)$ in average score per platform relative to the best bids (including zero), for every $w\in[0,1]$.
\end{lemma}

At $\eta=2$ this bound exhausts $u$. Near a predicted tie, even a weak estimate of the error sign can reduce the loss and leave room for verification.

For $\eta>2^{-10}$, we estimate the slack in the score bound as in Appendix~\ref{ap:resid}. At high confidence, we first screen for large errors as in Appendix~\ref{ap:fine}. If $d=\min\{1/4,\max(0,2-\eta)\}$ satisfies $d\ge K_*x_g$, we set $\varrho=d$. Otherwise, we adjust the activation weights using sign estimates from Appendix~\ref{ap:weak} to obtain $\varrho=K_*x_g$. Lemma~\ref{lem:response} bounds the cost in each case. Its proof appears in Appendix~\ref{ap:hull}.
\begin{samepage}
\begin{lemma}[Responses at precision $\varrho$]\label{lem:response}
For absolute constants $c_*,\varrho_*>0$ and a sufficiently large constant $K$, suppose $\signcost(\varrho)\ge K\cost(\varrho)$. A candidate costs $O(D+\cost(\varrho))$ if $0<\varrho\le1/4$ and $\eta\le2-\varrho$. It costs $O(D+\cost(\varrho)+\signcost(\varrho))$ if $0<\varrho\le\varrho_*$ and $\eta\le2+c_*\varrho$.
\end{lemma}
\end{samepage}
As we show in Appendix~\ref{ap:phasecost}, $K_*$ ensures $\cost(\varrho)=O(z_g)$ and, when we estimate signs, $\signcost(\varrho)\le K_*^2z_g$. Both costs fit the Phase I budget up to constant factors.

A high score can conceal low value or high payment. We estimate both on fresh trials. With one nonzero bid, we can screen at size $l$ and measure at a larger size as in Appendix~\ref{ap:hull}. With several, we use the methods of Appendices~\ref{ap:batch} and~\ref{ap:combine} to estimate gains at size $l$.

We take the convex hull of the estimated value and payment pairs and the origin. For each weight, the best score in this hull is at least the optimum's score minus the allowed loss. If no mixture offered enough value at low enough payment, a separating line would contradict this bound, as we show in Appendix~\ref{ap:phasecost}. Thus we can maximize estimated value under relaxed constraints without knowing $V^*$.

By diminishing returns, adjacent bids can match the mixture's value at no greater payment. We switch to Phase III if the check in Appendix~\ref{ap:windowgain} fails to certify that conversion errors fit the remaining tolerance. In Appendix~\ref{ap:phasecost}, we combine Lemmas~\ref{lem:basic} and~\ref{lem:response} to prove Lemma~\ref{lem:candidate} for both branches.

\begin{lemma}[Candidate verification and recovery]\label{lem:candidate}
In Algorithm~\ref{alg:point}, Phase II has normalized cost $O(D+\signcost(x_*))$. On any input, this phase returns an unacceptable bid plan with probability at most $\delta/2$. On $\cG_\eta$, it goes to Phase III with probability at most $\beta$.
\end{lemma}

\subsection{Proof of the Upper Bound}\label{sec:recover}
We prove the upper bound in Theorem~\ref{thm:full} by combining the Phase II guarantee in Lemma~\ref{lem:candidate} with the fallback guarantee in Lemma~\ref{lem:basic}.

Phases II and III of Algorithm~\ref{alg:point} have finite budgets. Phase II returns an unacceptable plan with probability at most $\delta/2$. Phase III uses fresh trials, so its failure risk is at most $\delta/2$ after any history that triggers it. Thus the policy $\pi$ stops with failure risk at most $\delta$.

Phase II costs $O(D+\signcost(x_*))$. If we go directly from Phase I to Phase III, then $cn\le D+z_g\le D+2\signcost(x_*)$ by Lemma~\ref{lem:budget}. The same normalized budget therefore covers the fallback cost $O(D+n)$.

Only a switch from Phase II to Phase III can exceed this budget. On $\cG_\eta$, its probability is at most $\beta$. Dividing by $I$ gives
\[
 q_\pi(\eta,\beta)\lesssim\frac{D+\signcost(x_*)}{I}.
\]
Since $\signcost(x_*)\le n$, even running both phases takes $O((D+n)/I)$ trials.

\section{Lower Bound on Trial Numbers}\label{sec:lower}
We prove a lower bound matching the upper bound in Section~\ref{sec:recover}. A reliable policy need only return an acceptable plan. How much must it learn about individual platforms? In Section~\ref{sec:pairs}, we quantify the preference the plan must give to better platforms. In Section~\ref{sec:necessary}, we bound how much each trial reveals about them. We combine these bounds in Section~\ref{sec:lower-proof}.

\subsection{Distinguishing Platforms}\label{sec:pairs}
We show why identical predictions can require different bidding probabilities. We form $\lfloor n/2\rfloor$ pairs. At the first nonzero bid, the favorable member has expected value $R_*u$ above its prediction and expected payment $R_*u$ below its prediction, with $R_*\in[2,5]$. The other has opposite errors. We set $\varsigma_i=+1$ for the favorable member, $-1$ for the other and $0$ for any unpaired platform. Swapping signs preserves the predictions.

The favorable first bid meets the ROI target exactly. Equal positive bidding probabilities violate the exact ROI constraint, while skipping both members sacrifices value. Let $y_i$ be the activation weight on platform $i$, the probability of a nonzero bid. Lemma~\ref{lem:pair-corr} bounds the weight difference required by \eqref{eq:reliable}. We give the proof in Appendix~\ref{ap:windowlower}.

\begin{lemma}[Correlation required in paired markets]\label{lem:pair-corr}
For any $R_*\in[2,5]$, there are markets with common predictions and opposite signs $\varsigma_i$ within each pair ($0$ on a singleton), in which every acceptable bid plan with activation weights $y_i$ satisfies
\begin{equation}\label{eq:corr}
 Z=\sum_i\varsigma_i y_i\ge \lfloor n/2\rfloor-n/R_*.
\end{equation}
\end{lemma}

The correlation $Z$ sums the differences between favorable and unfavorable weights. For even $n$, \eqref{eq:corr} permits equal weights at $R_*=2$ but requires $Z\ge n/4$ at $R_*=4$. Since each pair contributes at most one, the latter requires favoring the better member in at least half the pairs.

\subsection{Information from Aggregate Feedback}\label{sec:necessary}
We bound the correlation attainable in $t$ trials for the paired markets in Appendix~\ref{ap:common} with $2\le R_*\le3$. A trial \emph{separates} a pair if it includes exactly one member. Otherwise, swapping signs leaves the feedback distribution unchanged. A trial of size $k$ separates at most $h_k=\min\{k,n-k\}$ pairs. Each contributes at most $O(u^2/k)$ information, giving $O(u^2h_k/k)=O(I)$ per trial.
\par\begin{samepage}
We choose the favorable member independently across pairs. Each member has probability $1/2$ of being chosen. Let $\sigma$ record the first member's sign in each pair. Let $H_t$ record the policy's random seed, panels, bids and aggregate feedback up to trial $t$ or earlier stopping. The \emph{mutual information} $\mathrm{MI}(\sigma;H_t)$ measures how much observing $H_t$ reduces uncertainty about $\sigma$ on average. Set $Z=0$ if the policy has not stopped by $t$. The expectation $\E$ averages over signs, outcomes and policy randomness. In Appendix~\ref{ap:common}, we derive Lemma~\ref{lem:separated} from the information each separated pair reveals.

\begin{lemma}[Information from separated pairs]\label{lem:separated}
For any adaptive policy, the mutual information and the expected absolute correlation satisfy
\[
 \mathrm{MI}(\sigma;H_t)\lesssim tI,\qquad
 \E|Z|\lesssim\sqrt n+\sqrt{ntI}.
\]
\end{lemma}
\end{samepage}

For fixed $2<R_*\le\min\{3,\eta\}$, the markets lie in $\cG_\eta$. A reliable policy $\pi$ succeeds by trial $t$ with probability at least $1-\delta-\beta$ whenever $t\ge q_\pi(\eta,\beta)$. Thus \eqref{eq:corr} requires $\E|Z|=\Omega(n)$, so Lemma~\ref{lem:separated} gives $tI=\Omega(n)$. For $l=n-1$, this requires $\Omega(n^2/u^2)$ trials.

At $R_*=2$, \eqref{eq:corr} allows equal weights. Why might we still need trials? A plan that succeeds on an input in $\cG_\eta$ may fail in another market with the same predictions but larger errors. The policy must stop on time with probability at least $1-\beta$ in the first market and avoid failure with probability at least $1-\delta$ in the second. It needs evidence to decide whether to return the plan or keep testing.

\begin{samepage}
Write $a=\max(0,\eta-2)$ for the excess above the threshold. Appendix~\ref{sec:coef} defines $\signcost(a)$ even for $a>1$. Recall $d=\min\{1/4,\max(0,2-\eta)\}$. Set $L_\beta=\log(1/\beta)$, with $L_\beta=\infty$ at $\beta=0$. A trial separates at most $h_+=h_{k_+}$ pairs. Write $y=\log(1/\delta)+s_\eta$ for the combined risk costs and $H_m(\varrho)$ for the cost of checking bid levels at margin $\varrho$. Lemma~\ref{lem:lower} bounds the costs of learning signs and checking the plan.
\begin{lemma}[Necessary information]\label{lem:lower}
For any reliable policy $\pi$ and $t\ge q_\pi(\eta,\beta)$, the normalized cost $z=tI$ satisfies
\begin{align}
 z&\gtrsim D+s_\eta+\min(n,\signcost(a)),\label{eq:baseLB}\\
 z&\gtrsim \min\{\signcost(\varrho),\,y/\varrho+y/(h_+\varrho^2)\},\label{eq:commLB}\\
 z&\gtrsim \min\{\signcost(\varrho),H_m(\varrho)\}\label{eq:otherLB}
\end{align}
The last two bounds hold for every $0<\varrho\le1$ with $\varrho\ge d$, provided $\eta\ge2^{-10}$, $L_\beta<n$ and either $m=1$ or $l\ge n/2$.
\end{lemma}
\end{samepage}

We prove Lemma~\ref{lem:lower} in Appendix~\ref{ap:necessary}. For \eqref{eq:baseLB}, we combine bid search costs with the bound on rare large errors in Appendix~\ref{ap:smalldual}. In \eqref{eq:commLB}, both fractions reflect the two risks. The second also depends on how many pairs a trial can separate. For \eqref{eq:otherLB} with $m=1$, we bound likelihood derivatives in Appendix~\ref{ap:projection}, compare Gaussian experiments in Appendix~\ref{ap:quadratic} and extend the comparison to bounded observations in Appendix~\ref{ap:transfer}. For $m\ge2$, we hide a profitable bid among higher levels in Appendix~\ref{ap:interpolation}.

\subsection{Proof of the Lower Bound}\label{sec:lower-proof}
We combine Lemma~\ref{lem:lower} with the crossing in Lemma~\ref{lem:balance}. A trial can help both tasks, so adding their costs could count it twice. The minima in \eqref{eq:commLB} and \eqref{eq:otherLB} share the term $\signcost(\varrho)$. If $z$ is less than a sufficiently small constant times this cost, both verification terms are $O(z)$. Their sum is $\cost(\varrho)$ by \eqref{eq:read}. Either way, $z\gtrsim\min\{\signcost(\varrho),\cost(\varrho)\}$.

To match the upper bound, we need both costs to be at least of order $\signcost(x_*)$ from Lemma~\ref{lem:balance}. By Appendix~\ref{sec:coef}, doubling the argument of $\signcost$ increases it by at most a factor of four. If $x_*\le2a$, \eqref{eq:baseLB} already suffices since $\signcost(x_*)\le\min\{n,4\signcost(a)\}$. Otherwise, when \eqref{eq:commLB} and \eqref{eq:otherLB} apply, choose the verification margin at $x_*$, namely $\varrho=\min\{1,2-\eta+x_*\}$. Below the threshold, $\varrho\ge x_*$. At or above it, $\varrho=x_*-a>x_*/2$. Thus $\varrho\ge d$ in either case and $\signcost(\varrho)\ge\signcost(x_*)/4$. At the crossing, $\signcost(x_*)=\min\{n,\cost(\varrho)\}$, so verification also costs at least $\signcost(x_*)$.

When \eqref{eq:commLB} and \eqref{eq:otherLB} do not apply, \eqref{eq:baseLB} suffices by Appendix~\ref{ap:general}. For $\eta<2^{-10}$, verification at full margin costs $O(D+s_\eta)$. Otherwise, $L_\beta\ge n$ implies $s_\eta\asymp n$, and $m\ge2$ with $l<n/2$ implies $D\gtrsim n$. Since \eqref{eq:baseLB} also gives $z\gtrsim D$, we have $z\gtrsim D+\signcost(x_*)$ in all cases. Taking $t=q_\pi(\eta,\beta)$ and dividing by $I$, we obtain
\[
 q_\pi(\eta,\beta)\gtrsim\frac{D+\signcost(x_*)}{I}.
\]
Since this holds for every reliable policy, taking the infimum over $\pi$ gives the same lower bound on $Q_\eta(\beta)$. Algorithm~\ref{alg:point} attains it up to a constant factor by Section~\ref{sec:recover}, completing the proof of Theorem~\ref{thm:full}.

\section{Conclusion}\label{sec:end}
When a trial covers almost all platforms, opposite prediction errors can cancel in the totals. We determine how many trials predictions can save by balancing the cost of learning which platforms to favor against the savings in verification. With multiple nonzero bids, we achieve the optimal order at the minimum size. With one nonzero bid, screening small groups and measuring larger groups can save a polynomial factor over any fixed size.

Theorem~\ref{thm:general} gives the same order throughout the critical window. Can moving from its upper edge to its lower edge still save a fixed fraction of trials? Fix $m=2$, $l=r=n-1$ and admissible positive constants $u,\delta,\beta$. For fixed $c$ with $|c|\le1$, does $u^2 Q_{2+c n^{-1/4}}(\beta)/n^{3/2}$ converge as $n$ grows? If so, how does the limit vary with $c$?

\clearpage
\section*{Impact Statement}
This work advances the theoretical understanding of trial complexity in multi-platform autobidding with predictions and aggregate feedback. Our results may help advertisers assess how many trials more accurate predictions could save and decide how many platforms to test at once. The practical effects of these decisions on advertising costs, the distribution of ad exposure and the privacy of platform data remain open questions.

\section*{AI Disclosure Statement}
The ChatGPT-6.2-Astra model assisted us in developing and checking the trial algorithms, the lower-bound constructions, and the analysis of trial sizes. It also assisted with literature searches, drafting, revision, the figure, references, and consistency checks. The authors are responsible for the correctness and originality of the results, the accuracy of the references, and the final manuscript.

\bibliography{references}
\bibliographystyle{icml2027}
\clearpage
\appendix
\onecolumn

\section{The Optimal Trial Limit}\label{app:scale}
We need to vary the prediction error bound and the trial size separately to prove the two results in Section~\ref{sec:rate}. We establish a single bound that makes both dependencies explicit. Throughout, $C,c$ denote positive absolute constants that may vary unless fixed by subscripts or stated dependencies.

\subsection{General Bounds}\label{ap:general}
For the proof of Theorem~\ref{thm:general} in Section~\ref{sec:window}, we first derive a bound that allows the trial sizes, the number of bid levels and both risks to vary. We express the upper bound in Section~\ref{sec:recover} and the lower bound in Section~\ref{sec:lower-proof} in terms of the crossing in Lemma~\ref{lem:balance}. We use the normalization, margins and cost functions defined in Appendix~\ref{sec:coef}. To evaluate this cost in the original parameters, we balance $\signcost$ against each term of \eqref{eq:read} separately. We use $L(x)=\log(\ee/x)$ for $x>0$. The first two costs, $F_1$ and $F_2$, come from balancing sign estimation against two costs of checking the remaining errors at precision $\varrho$. The first checking cost, $y/\varrho$, depends on the risk requirements. The second, $y/(h_+\varrho^2)$, also depends on how many platform pairs a single trial can separate. For $j=1,2$ put $a_j=y/h_+^{j-1}$ and define
\begin{equation}\label{eq:fj}
 F_j=\min\left\{\frac{a_j}{d^j},
 \max\left((n^ja_j^2)^{\frac1{j+2}},
 ((nv)^ja_j)^{\frac1{j+1}}\right)\right\}.
\end{equation}
The third cost $F_3$ depends on whether the advertiser can raise a positive bid to a higher level, which we call an \emph{upgrade}. With $\rho=(h/n)^{1/4}$, set
\begin{equation}\label{eq:f3}
 F_3=\begin{cases}
 h\log\!\left(1+\dfrac{\min(y/d^2,\sqrt{ny})}{h}\right),&m=1,\\[2mm]
 \min\!\left\{\dfrac{h\fr_m(L(d))}{d^2},
 \sqrt{nh\fr_m(L(\rho))}\right\},&m\ge2 .
 \end{cases}
\end{equation}
At $d=0$ all terms divided by $d$ or $d^2$ are interpreted as their infinite limits. In Theorem~\ref{thm:full}, we compare using predictions with learning the first bids from scratch.

\begin{theorem}[General Characterization of the Optimal Trial Limit]\label{thm:full}
Let $n\ge2$, $m\ge1$, $1\le l\le r\le n$, $l<n$, $0<u\le1/16$ and $0<\delta\le1/3$. For all $\eta\ge0$ and $0\le\beta\le1/3$,
\begin{equation}\label{eq:general}
 Q_\eta^{[l,r]}(\beta)\asymp
 \frac{D+\min\{n,\signcost(a)+\max_{j\le3} F_j\}}{I}.
\end{equation}
All comparison constants are absolute. Given $\eta,\beta$, Algorithm~\ref{alg:point} defines a reliable policy $\pi$ with $q_\pi(\eta,\beta)\lesssim Q_\eta(\beta)$ and uses at most $O((D+n)/I)$ trials on every run.
\end{theorem}
The cap $n$ in \eqref{eq:general} is the normalized cost of learning the first bids without predictions. If $\beta=0$, then $y\ge\psi=n$ and $F_1\ge n$, so this cost is unavoidable.

\begin{proof}[Proof of Theorem~\ref{thm:full}]
We proved the upper bound in Section~\ref{sec:recover}. By Lemma~\ref{lem:balance} and Lemma~\ref{lem:closed-cost}, it remains to show that every reliable policy satisfies $z\gtrsim D+\signcost(x_*)$. Equation~\eqref{eq:baseLB} covers $D$ and suffices in three cases. For $\eta\le2^{-10}$, evaluating at $x=0$ gives $\signcost(x_*)\le\cost(1)\lesssim D+s_\eta$. For $\eta>2^{-10}$ and $L_\beta\ge n$, Appendix~\ref{sec:coef} gives $s_\eta\asymp n$. Thus if $L_\beta\ge n$ in this range of $\eta$, or if $D\gtrsim n$, the bound $\signcost(x_*)\le n$ suffices. For $x_*\le2a$, use $\signcost(x_*)\le\min\{n,4\signcost(a)\}$.

In the remaining case, $\eta>2^{-10}$, $L_\beta<n$, $x_*>2a$, and the baseline does not absorb $n$. In particular, if $m\ge2$ then $l>n/2$, since otherwise $D\ge n\log 2$. Thus the last two bounds in Lemma~\ref{lem:lower} apply at the margin chosen in Section~\ref{sec:lower-proof}. Combining the two bounds as in that section, we obtain $z\gtrsim\signcost(x_*)$, which together with $z\gtrsim D$ proves the lower bound.
\end{proof}

\subsection{The Critical Window}\label{ap:critical}
In Section~\ref{sec:window}, we prove Theorem~\ref{thm:general} by specializing the critical window in Theorem~\ref{thm:window-full} to $l=n-1$. Here we derive that window for any admissible $[l,r]$. In Theorem~\ref{thm:fixed-eta}, we first fix $\eta\ne2$ and $\beta>0$ but allow $m$ and $\delta$ to vary with $n$.

\begin{theorem}[Fixed prediction error multiplier]\label{thm:fixed-eta}
Under the assumptions of Theorem~\ref{thm:full}, for fixed $\beta>0$ and fixed $\eta\ne2$,
\begin{equation}\label{eq:fixed-eta}
 Q_\eta(\beta)\asymp \frac{1}{u^2}\left[n\log m+
 \frac{l}{\min\{l,n-l\}}\Bigl(\log(1/\delta)+n\ind_{\{\eta>2\}}\Bigr)\right].
\end{equation}
Here $\ind_{\{\eta>2\}}$ equals one if $\eta>2$ and zero otherwise. The constants in \eqref{eq:fixed-eta} depend only on $\eta,\beta$. For all $\eta>2$, the upper bound holds with the same absolute constant.
\end{theorem}

\begin{proof}[Proof of Theorem~\ref{thm:fixed-eta}]
By Theorem~\ref{thm:full}, we can bound $Q_\eta(\beta)$ from above by an absolute constant times $(D+n)/I$ for every $\eta$. Fix $\beta>0$. Since $s_\eta\le L_\beta$ and $L_\delta\ge\log 3$, we have $y\asymp L_\delta$.

For fixed $\eta<2$, $a=0$ and $d$ is bounded away from zero. Thus \eqref{eq:fj} gives $F_1,F_2=O(L_\delta)$. If $m=1$, then $\log(1+t)\le t$ gives $F_3\le y/d^2$. If $m\ge2$, then $\fr_m(L(d))=O(1+\log m)$ by \eqref{eq:fn}, so $F_3=O(h\log m)=O(D)$. Hence \eqref{eq:general} gives $Q_\eta(\beta)\asymp D/I$.

For fixed $\eta>2$, we have $a=\eta-2>0$ and $\signcost(a)\ge na^2$. The capped term in \eqref{eq:general} is therefore of order $n$, giving $Q_\eta(\beta)\asymp(D+n)/I$. Substituting $D$ and $I$ in the two cases proves \eqref{eq:fixed-eta}.
\end{proof}

The constants in \eqref{eq:fixed-eta} can depend on $\eta$, so that equation alone cannot locate the transition as $\eta$ approaches $2$. To track the transition, we now fix $m\ge2$ and both risks. In Theorem~\ref{thm:window-full}, we extend Theorem~\ref{thm:general} to every admissible $[l,r]$. Its window half-width $w$ depends on $n-l$, the largest number of platforms a trial can omit. For $0<t\le1$, define
\[
 M(t)=\min\{n-l,\log^{3/2}(\ee/t)\},\qquad
 w=\frac{((n-l)/n)^{1/4}}{\sqrt{M((n-l)/n)}}.
\]

\begin{theorem}[Critical window for arbitrary trial sizes]\label{thm:window-full}
Let $n\ge2$, $1\le l\le r\le n$, $l<n$ and $0<u\le1/16$. Fix $m\ge2$ and $0<\delta,\beta\le1/3$. For any $\eta\ge0$, set $g=\min\{1,|\eta-2|\}$. Then
\begin{equation}\label{eq:window-full}
 Q_\eta^{[l,r]}(\beta)\asymp
 \frac{1}{u^2}
 \begin{cases}
 \dfrac{n^2g^2}{n-l}, & \eta>2+w,\\[6pt]
 \dfrac{n^{3/2}}{\sqrt{n-l}\,M((n-l)/n)}, & |\eta-2|\le w,\\[6pt]
 \dfrac{n}{g^2M(g)^2}, & \eta<2-w .
 \end{cases}
\end{equation}
The comparison constants depend only on $m,\delta,\beta$. Given $\eta$ and $\beta$, the algorithm in Theorem~\ref{thm:full} satisfies $q_\pi(\eta,\beta)\le C Q_\eta^{[l,r]}(\beta)$ for an absolute constant $C$.
\end{theorem}
For $l=n-1$, $M$ is identically one and we recover the window in Figure~\ref{fig:transition}. If instead $n-l$ is a fixed positive fraction of $n$, the trial limit is of order $n/u^2$ for every $\eta$. Thus improving predictions can change the order only when the fraction of platforms that may be omitted becomes small.
\begin{proof}[Proof of Theorem~\ref{thm:window-full}]
We obtain the algorithm guarantee from Theorem~\ref{thm:full}. To evaluate the trial limit, write $x=n/(n-l)$. If $n-l>n/2$, then $D\asymp n$, $I=u^2$ and $x,w\asymp1$. Equation~\eqref{eq:general} then gives order $n/u^2$, as claimed in \eqref{eq:window-full}. Otherwise $h=h_+=n-l$, $v=0$, $I\asymp u^2/x$, $D\asymp n-l$ and $y\asymp1$.

For fixed $m\ge2$, \eqref{eq:fn} gives $\widetilde{\fr}_m(L)\asymp_m L^{-3}$. Thus $\signcost(p)/(n-l)=xp^2$ and, by \eqref{eq:read},
\[
 \frac{\cost(p)}{n-l}\asymp
 \frac1{(n-l)p}+\frac1{((n-l)p)^2}+\frac1{p^2L(p)^3}
 \asymp\frac1{[pM(p)]^2},
\]
since $p^2L(p)^3=O(1)$ and $1/((n-l) p)\le1+1/((n-l) p)^2$. We define $W$ and apply Theorem~\ref{thm:full}, Lemma~\ref{lem:balance} and \eqref{eq:master} to obtain
\[
 W:=\sup_{0<p\le1,\,p\ge d}\min\{\signcost(p),\cost(p)\},\qquad
 \frac{u^2 Q_\eta(\beta)}n\asymp 1+\min\{x,xa^2+W/(n-l)\}.
\]
For $\eta<2$, imposing $p\ge g$ changes this bound by at most a constant factor, since any removed terms have $p\ge1/4$ and $\cost(p)/(n-l)=O(1)$.

Since $L(w)=1+\tfrac14\log x+\tfrac12\log M(1/x)\asymp L(1/x)$, we have $M(w)\asymp M(1/x)$. Hence
\[
 \frac{\cost(w)}{n-l}\asymp\frac{\signcost(w)}{n-l}
 =xw^2=\frac{\sqrt x}{M(1/x)}\gtrsim1.
\]
As $\cost$ decreases and $\signcost$ increases, $p=w$ attains $W$ up to constants whenever $\eta\ge2-w$. Above the window, $g>w$ and the resulting rate for $u^2 Q_\eta(\beta)/n$ is $xg^2$. Inside the window, $a\le w$ gives $xw^2$. Below the window, $a=0$ and $p\ge g>w$. Since $\signcost(g)\gtrsim\cost(g)$, taking $p=g$ gives the rate $[gM(g)]^{-2}$, which is bounded below by a positive constant and at most a constant times $xw^2$. Substituting $x=n/(n-l)$ and $nxw^2=n^{3/2}/(\sqrt{n-l}\,M((n-l)/n))$ proves \eqref{eq:window-full}.
\end{proof}

How fast do the two outer rates approach the middle rate? For two nonzero bids per platform, we answer this question in Theorem~\ref{thm:window} by placing the two multipliers at the same distance $n^{-s}$ from $2$, as in Figure~\ref{fig:transition}.

\begin{theorem}[Critical window]\label{thm:window}
Let $m=2$ and $l=n-1$. For fixed positive $\delta,\beta$ and any $s>0$,
\begin{equation}\label{eq:window}
 Q_{2\pm n^{-s}}(\beta)\asymp
 \frac{n^{\tfrac{3}{2}\,\pm\,\max\bigl\{\tfrac{1}{2}-2s,\,0\bigr\}}}{u^2},
\end{equation}
where the same sign is used on both sides.
Throughout $|\eta-2|\le n^{-1/4}$, including $\eta=2$, we have $Q_\eta(\beta)\asymp n^{3/2}/u^2$. The comparison constants depend only on $\delta,\beta$.
\end{theorem}

\begin{proof}[Proof of Theorem~\ref{thm:window}]
We set $m=2$ and $l=n-1$ in Theorem~\ref{thm:general}. Then $w=n^{-1/4}$. Throughout $|\eta-2|\le w$, the middle branch of \eqref{eq:mainrates} gives $Q_\eta(\beta)\asymp n^{3/2}/u^2$. This covers both signs in $\eta=2\pm n^{-s}$ when $s\ge1/4$. For $0<s<1/4$, $g=n^{-s}>w$. Substituting into the first and third branches gives $n^2g^2=n^{2-2s}$ above the window and $n/g^2=n^{1+2s}$ below it, proving \eqref{eq:window}.
\end{proof}

Theorem~\ref{thm:window} shows that as the prediction error bound falls from above $2u$ to below it, the order of the trial limit does not change abruptly at the threshold. For example, reducing $\eta$ from $2+n^{-1/8}$ to $2-n^{-1/8}$ lowers the limit from $\Theta(n^{7/4}/u^2)$ to $\Theta(n^{5/4}/u^2)$. The two error bounds are equally far from $2u$, but the trial limits differ by a factor of order $\sqrt n$.

\subsection{Trial Costs}\label{sec:coef}
To compare the trial allocations in Section~\ref{sec:scale}, we express the costs of estimating error signs, verifying a plan and learning from scratch in the same units. We then give the cost functions in Lemma~\ref{lem:balance}.

\para{Normalization.} Between two trials of size $k$, we can replace at most $h_k=\min\{k,n-k\}$ platforms. Each replacement requires one platform inside the panel and one outside. Write $h=h_l$. The size $k_+=\max\{l,\min(r,\lceil n/2\rceil)\}$ maximizes $h_k$ over $[l,r]$. Write $h_+=h_{k_+}$. In the markets of Section~\ref{sec:necessary}, a trial provides at most $O(u^2h_k/k)$ information. Since $h_k/k\le h/l$, we use $I=u^2h/l$ as a common scale and write $z=tI$ for the normalized cost of $t$ trials. To recover the trial count, divide by $I$.

\para{Baseline Cost.} We use natural logarithms and write $L_\delta=\log(1/\delta)$. The baseline cost is $D=L_\delta+(nh/l)\log m$. Dividing by $I$ gives $lL_\delta/(u^2h)$ trials to control failure risk and $n\log m/u^2$ trials to compare nonzero bids.

\para{Limited Exposure.} For $x\ge0$, the cost of estimating error signs is $\signcost(x)=nx(x+v)$. We use $x\in[0,1]$ for the allocation and the same formula for larger arguments in the bounds. Set $J_l=\min\{l,\lceil\log(\ee/u)/\log(\ee l)\rceil\}$. The coefficient $v$ adds the term $nvx$ to $\signcost(x)$ when only small panels are available.
\[
 v=\begin{cases}
 (u/k_+)\max\{\sqrt{k_+},\sqrt{lJ_l}\},& k_+<n/2,\\
 0,&k_+\ge n/2.
 \end{cases}
\]

We write $[t]_0^1=\min\{1,\max\{0,t\}\}$ and $t_+=\max\{0,t\}$. The verification margin at preference $x$ is $\varrho=[2-\eta+x]_0^1$. At $x=0$, capping this margin at $1/4$ gives $d=\min\{1/4,(2-\eta)_+\}$. Write $a=(\eta-2)_+$. For $\eta>2$, a positive margin requires $x>a$.

\para{Verification.} Let $L_\beta=\log(1/\beta)$, with $L_\beta=\infty$ if $\beta=0$, and $\bar L_\beta=\min(L_\beta,n)$. Set
\[
 \psi=\min\{n,\max(\sqrt{L_\beta},L_\beta/h_+)\},\qquad s_0=\psi.
\]
The verification cost $s_\eta$ lies in $[\psi,\bar L_\beta]$ and is comparable to $\bar L_\beta$ for $\eta\ge2^{-10}$. For $\eta>0$ let $R=\min(1,\eta^2)$, $\omega(x)=\log(1+x)/x$, $W=h_+\min(1,\bar L_\beta/h)$ and
\[
 G_0=\sqrt{\log(\ee/R)+\log\log(\ee^{\ee}W)},\quad
 G_1=\frac{\omega(1/(u\sqrt{h_+} R^{3/2}))^{2/3}}R,\quad
 G_2=\frac{\omega(n/(\bar L_\beta h_+ R^2))^{1/3}}R .
\]
With $\Gamma=\min\{1/R,\max(G_0,G_1,G_2)\}$, set $s_\eta=\max\{\psi,\min(nR,\bar L_\beta/\Gamma)\}$. Only $\psi$ uses uncapped $L_\beta$. We combine the two risk terms as $y=L_\delta+s_\eta$.

\para{Menu Search.} For $m\ge2$ write $N=\log m$. Given $L\ge1$, set $A=1+\lom(L/(2+|L-N|))$, $E=\log(\ee A)$, where $\lom x=\max(0,\log x)$. Use
\begin{equation}\label{eq:fn}
 \fr_m(L)=\frac{E+(N-L)_+}{A}
 \left(1+\frac{(L-N)_+}{E}\right)^{-3}.
\end{equation}
This is of order $L^{-3}$ for $N<L/2$ and $N$ for $N>2L$. Doubling $E$ only in the last factor of \eqref{eq:fn} gives the monotone cost adjustment $\fr_m\le\widetilde{\fr}_m\le8\fr_m$. With $L(\varrho)=\log(\ee/\varrho)$, the cost of checking bid levels is
\[
 H_m(\varrho)=\begin{cases}
 h\log(1+y/(h\varrho^2)),&m=1,\\
 h\widetilde{\fr}_m(L(\varrho))/\varrho^2,&m\ge2.
 \end{cases}
\]

\para{Verification and Learning from Scratch.} At margin $0<\varrho\le1$, the normalized cost of verification is
\begin{equation}\label{eq:read}
 \cost(\varrho)=\frac{y}{\varrho}+\frac{y}{h_+\varrho^2}+H_m(\varrho).
\end{equation}
A larger margin reduces both fractions, and the second decreases as $h_+$ increases. Learning the first bids from scratch costs $n$ beyond the baseline. With $\cost(0)=\infty$, we take the cheaper option and define
\[
 \mathcal T_\eta(x)=\min\{n,\cost([2-\eta+x]_0^1)\}.
\]
The cap makes it possible to use the same allocation rule even when the margin vanishes.

\subsection{Proof of Lemma~\ref{lem:balance}}\label{ap:balance}
To justify the allocation in Section~\ref{sec:scale}, we show that the cost of verification decreases as the margin grows. We use this property to prove Lemma~\ref{lem:balance} and to justify the budget test in Phase I of Algorithm~\ref{alg:point}.

\para{Change in Cost with Precision.} For $0<\varrho\le q\le1$ we claim
\begin{equation}\label{eq:elastic}
 1\le\cost(\varrho)/\cost(q)\le(q/\varrho)^{5/2}.
\end{equation}
The powers in \eqref{eq:read} satisfy this directly, as does $H_1$ by concavity of $\log(1+x)$. For $m\ge2$ differentiate in $L=\log(\ee/\varrho)$ on each smooth piece. Write $g=\log\widetilde{\fr}_m$ and use $A,E,N$ from Appendix~\ref{sec:coef}. If $L<N$, then $0\le A'\le1$ since the logarithm is active only for $L>2+N-L$. With $w=1/(E+N-L)$, $g'=-w-(1-w)A'/A\in[-1,0]$. For $L>N$ put $w=3/(2E+L-N)$. Then $-1/2\le A'\le0$ and $g'=-w+(A'/A)(4/E-1-2w)$. The parenthesis belongs to $[-1,3/E-2w]$, with nonnegative right endpoint. Thus $-3/(2E)\le g'\le1/2$. Adding $2$ for $\varrho^{-2}$, integrating across the continuous joins and summing the terms proves \eqref{eq:elastic}.

\begin{proof}[Proof of Lemma~\ref{lem:balance}]
By \eqref{eq:elastic}, $\cost$ is continuous and nonincreasing on $(0,1]$. Since $\cost(\varrho)\ge y/\varrho$, the cap at $n$ makes $\mathcal T_\eta$ continuous even where the margin vanishes. Thus $\mathcal T_\eta$ is continuous and nonincreasing, with $\mathcal T_\eta(0)>0$ and $\mathcal T_\eta(1)\le n$. The continuous function $\signcost$ increases strictly from zero to at least $n$, so \eqref{eq:crossing} has a unique solution $x_*\in(0,1]$. For $x\le x_*$ we have $\mathcal T_\eta(x)\ge\signcost(x_*)$, and for $x\ge x_*$ we have $\signcost(x)\ge\signcost(x_*)$. This proves the lower bound in \eqref{eq:allocation}. Taking $x=x_*$ gives the upper bound.
\end{proof}

\para{The Budget Test.} In Phase I of Algorithm~\ref{alg:point}, we need a budget large enough to cover either cost at the same preference. For $0\le z\le n$, let $x(z)=(\sqrt{v^2+4z/n}-v)/2$, so that $\signcost(x(z))=z$. Lemma~\ref{lem:budget} shows how to test whether $z$ also covers the remaining cost and how much we lose by rounding up.

\begin{lemma}[Budget Test]\label{lem:budget}
For every normalized budget $0\le z\le n$,
\begin{equation}\label{eq:budgettest}
 \signcost(x_*)\le z\quad\Longleftrightarrow\quad\mathcal T_\eta(x(z))\le z.
\end{equation}
Among $n$ and the powers of two from $1$ to $n$, let $z_g$ be the smallest budget passing \eqref{eq:budgettest}. Then $x_g=x(z_g)$ satisfies
\[
 \signcost(x_*)\le z_g=\signcost(x_g)\le2\signcost(x_*).
\]
\end{lemma}
\begin{proof}
By Lemma~\ref{lem:balance} and monotonicity, $\mathcal T_\eta(x(z))\le\signcost(x(z))$ holds exactly when $x(z)\ge x_*$. This proves \eqref{eq:budgettest} and permits bisection over the ordered budgets. Since $y\ge\log 3$ and $n\ge2$, the crossing cost lies in $[\min(n,y),n]\subseteq[1,n]$. Rounding it up to the next available budget increases it by at most a factor of two.
\end{proof}

\subsection{Cost at the Crossing}\label{ap:closed}
In Section~\ref{sec:scale}, we express the optimal trial limit in terms of the crossing $x_*$ in Lemma~\ref{lem:balance}. We now evaluate $\signcost(x_*)$ in the model parameters to obtain the formula in Theorem~\ref{thm:full}.

\begin{lemma}[Cost at the crossing]\label{lem:closed-cost}
With $F_1,F_2,F_3$ as in \eqref{eq:fj} and \eqref{eq:f3}, the crossing cost satisfies
\[
 D+\signcost(x_*)\asymp D+\min\{n,\signcost(a)+\max_{j\le3}F_j\}.
\]
\end{lemma}
\begin{proof}

We first separate the cost of obtaining a positive margin when $\eta>2$ from the cost of verification. Set $W=\sup_{0<\varrho\le1,\ \varrho\ge d}\min\{\signcost(\varrho),\cost(\varrho)\}$. We claim
\begin{equation}\label{eq:master}
 \signcost(x_*)\asymp\min\{n,\signcost(a)+W\}.
\end{equation}
At the crossing, the smaller of $\signcost(x)$ and $\mathcal T_\eta(x)$ attains its maximum. For $a>0$, taking $x=\min(a,1)$ gives $\min(n,\signcost(a))$ because the margin vanishes. For $0<\varrho\le1$ with $\varrho\ge d$, take $x=\varrho$. The margin is at most $\min(1,5\varrho)$, so \eqref{eq:elastic} gives $\mathcal T_\eta(x)\gtrsim\min(n,\cost(\varrho))$. Taking the supremum gives the lower bound.

Conversely, $\signcost(x_*)\le n$. If $x_*\le2a$, then $\signcost(x_*)\le4\signcost(a)$. Otherwise $\varrho=[2-\eta+x_*]_0^1\ge\max(d,x_*/2)$ gives $\min(\signcost(\varrho),\cost(\varrho))\ge\signcost(x_*)/4$.

\para{Power Laws.} Replacing the sum in \eqref{eq:read} by its largest term changes $W$ by at most a factor three. For $y\ge n$, $\varrho=1$ saturates the cap through $F_1$, proving the claim in this case. Henceforth assume $y<n$. Intersect $a_j/\varrho^j$ with $n\varrho^2$ and $nv\varrho$ separately, at $(a_j/n)^{1/(j+2)}$ and $(a_j/(nv))^{1/(j+1)}$. Clip below at $d$. Ignore the linear branch if $v=0$ or its crossing exceeds one, as then the quadratic branch covers $a_j$. This gives \eqref{eq:fj}.

\para{One Positive Bid.} Let $T_0=\min(y/d^2,\sqrt{ny})$ and $H=h\log(1+T_0/h)$. For one level choose $\varrho=\max(d,(y/n)^{1/4})$. Then $\signcost(\varrho)\ge T_0\ge H$ and $H_1(\varrho)=H$. The matching upper bound is immediate if $T_0=y/d^2$. Otherwise put $x=\sqrt{ny}/h$ and $L_x=\log(1+x)$. When $\signcost(\varrho)>H$, $\varrho^{-1}\lesssim \sqrt{n/H}+nv/H,\quad \frac{y}{h\varrho^2}\lesssim\frac{x^2}{L_x}+\frac{x^4}{yL_x^2}$.
Here $hv^2\lesssim1$ follows from $u^2\log(\ee/u)\lesssim1$. The last expression is $O(x)$ for $x\le1$ and $O(x^4)$ for $x>1$. Taking the logarithm proves the asserted upper bound.

\para{Search Among Positive Bids.} It remains to evaluate the menu term in \eqref{eq:general}. Since $\fr_m\le\widetilde{\fr}_m\le8\fr_m$, we may now use the original coefficient.

For $m\ge2$ and $l<n/2$ the baseline absorbs the cap, so suppose $v=0$. Write $F(\varrho)=h\fr_m(L(\varrho))/\varrho^2$. The proof of \eqref{eq:elastic} applies to the summand $H_m$ itself. Thus for $0<\varrho\le \varrho'\le1$, $1/8\le F(\varrho)/F(\varrho')\le8(\varrho'/\varrho)^{5/2}$. For $t=|L'-L|$ both $L$ and $2+|L-N|$ change by factors at most $1+t$ in either direction, so $|A'-A|\le2\log(1+t)$.

Write $L=L(\rho)$, $f=\fr_m(L)$, and $\varrho_*=\rho f^{1/4}$. If $\varrho_*\le1$, put $p=|L-N|$ and $L'=L(\varrho_*)$. The definition and $1\le E\le A$ imply $|L'-L|=\tfrac14|\log f| \le (E-1)/4+(3/4)\log(1+p/E)$.
For $p\le E$ the shift is at most $E$. Since $E=1+\log A$, the bound on $|A'-A|$ gives $A'\asymp A$ and $E'\asymp E$. Both coefficients have order $E/A$. For $p\ge E$, the shift is at most $(1+3\log 2)p/4<0.78p$, so $L'$ stays on the same side of $N$ and $|L'-N|\asymp p$. If $L\ge p$, then $L'\asymp L$ and $A'-A=O(1)$. Otherwise both $A$ and $A'$ are bounded. Again $\fr_m(L')\asymp f$. Consequently $F(\varrho_*)\asymp n\varrho_*^2=\sqrt{nh f}$.

If $\varrho_*>1$, then $hf>n$ and $\fr_m(1)\gtrsim1+N\ge f$. Take $\varrho=1$. If $d\le \varrho_*\le1$, take $\varrho_*$ and use $n\varrho^2$ on the left and $CF(\varrho_*)$ on the right. If $\varrho_*<d$, then $F(d)\lesssim n\varrho_*^2\le nd^2$, so $d$ achieves the bound within constants. This proves \eqref{eq:f3} after capping at $n$.

Combining the three terms gives $\min\{n,W\}\asymp\min\{n,\max_{j\le3}F_j\}$ when $m=1$ or $l\ge n/2$. In the remaining case $D\gtrsim n$ absorbs both capped terms. Substituting into \eqref{eq:master} proves the claim.
\end{proof}

\subsection{Proof of Lemma~\ref{lem:fixedsize}}\label{ap:sizes}
For the comparison of fixed and variable trial sizes in Section~\ref{sec:window-sizes}, we first rule out size $n$. We then choose one size that balances the costs of screening and estimation, as required by Lemma~\ref{lem:fixedsize}.

To exclude size $n$, we use the deterministic markets from the proof of Lemma~\ref{lem:pair-corr} with $R_*=5$ and opposite signs on every pair. They have the same predictions and give identical totals for every full panel, since changing the signs leaves the sum of first-bid outcomes unchanged and the higher-bid increments are the same in both markets. Equation~\eqref{eq:corr} requires opposite signs of $Z$ for an acceptable bid plan, since $\lfloor n/2\rfloor-n/5>0$. With $\delta<1/2$, no policy using only full panels can be reliable. Since the fixed size is chosen from the public parameters before the forecasts are observed,
\[
 Q_{\rm fix}=\min_{\substack{l\le k\le r\\ k<n}}Q_\eta^{[k,k]}(\beta).
\]

\begin{proof}[Proof of Lemma~\ref{lem:fixedsize}]
Here $k_+=\min(r,\lceil n/2\rceil)$ and $h_+=h_{k_+}$. For $0\le\eta\le7/4$, $a=0$ and $d=1/4$, so $F_1,F_2,F_3=O(y)$ and $F_1\gtrsim\min(n,y)$ by \eqref{eq:fj}. Thus $u^2 Q_\eta(\beta)\asymp L_\delta+s_\eta$. Fixing size $k_+$ preserves $h_+$ and $\psi$ and changes $I$ by at most a factor of two. At $\eta=0$ this suffices. Otherwise only $W$ in Appendix~\ref{sec:coef} changes in the formula for $s_\eta$. If $u\sqrt{h_+} R^{3/2}\ge1$, then $G_1\gtrsim 1/R$ for both rules. Otherwise $h_+<u^{-2}R^{-3}$ and $1\le W\le h_+$ for both, so $G_0\asymp_u\sqrt{\log(\ee/R)}$. In either case the two values of $\Gamma$ agree up to factors depending only on $u$. Hence $Q_\eta^{[k_+,k_+]}(\beta)\lesssim_u Q_\eta(\beta)$.

For $\eta>7/4$, we may replace $y$ by $Y=L_\delta+\bar L_\beta$ up to absolute factors. Set $T_0=\min(Y/d^2,\sqrt{nY})$ and define
\[
 M(c)=c\log(1+T_0/c),\qquad
 P(c,w)=na(a+w)+\max_{j=1,2}F_j\big|_{h_+=c,\,v=w,\,y=Y},
 \qquad C(x)=L_\delta+\min(n,x).
\]
Put $v_k=u\sqrt{J_k/k}$ for $k<n/2$ and zero otherwise. For $k\le\lceil n/2\rceil$, $k/h_k\le2$, so by \eqref{eq:general},
\[
 u^2 Q_\eta^{[k,k]}(\beta)\asymp C\big(\max\{M(h_k),P(h_k,v_k)\}\big),\qquad
 u^2 Q_\eta(\beta)\asymp C\big(\max\{M(l),P(h_+,v)\}\big).
\]
Up to the upper midpoint $M(h_k)$ is nondecreasing and $P(h_k,v_k)$ is nonincreasing since $h_k$ is nondecreasing and $J_k/k$ is nonincreasing. Beyond the midpoint, $v_k=0$ and $k/h_k$ increases. After multiplication by $k/h_k$, the increasing cost is $k\log(1+T_0/h_k)$, and the baseline, cap and $P(h_k,0)$ terms are also nondecreasing. Thus a minimizer $k_*$ of the displayed fixed-size expression up to the upper midpoint achieves $Q_{\rm best}$ within absolute factors.

To meet the interval restriction, we take $k=\min\{k_+,\max(l,k_*)\}$. If $k_*<l$, only $M$ can increase, to $M(l)$. If $k_*>k_+$, only $P$ can increase, to $P(h_+,v_{k_+})$. For $k_+\ge n/2$ both $v_{k_+}$ and $v$ vanish. Otherwise $v_{k_+}\le\sqrt{J_{k_+}}\,v\lesssim_u v$, so \eqref{eq:fj} gives $P(h_+,v_{k_+})\lesssim_u P(h_+,v)$. The interval cost therefore covers either increase, which proves the claimed bound.
\end{proof}

\para{Separation with One Bid.} Fix $m=1$, $\eta=2$ and positive $u,\delta,\beta$. For $[1,\lfloor n/2\rfloor]$, $h=1$, $h_+=\lfloor n/2\rfloor$ and $D,y\asymp1$. Here $v=0$ for even $n$ and $v=u/\sqrt{h_+}$ for odd $n$. Thus $v=O(n^{-1/2})$ in both cases and the three costs in \eqref{eq:fj}--\eqref{eq:f3} are $\Theta(n^{1/3})$, $\Theta(1)$ and $\Theta(\log n)$.
For a prescribed size $k\le n/2$, the constants depend only on $u,\delta,\beta$, and
\[
 Q_2^{[k,k]}(\beta)\asymp
 \max\{n^{1/3},\sqrt n\,k^{-1/4}, (n/k)^{2/3}, k\log(1+\sqrt n/k)\}.
\]
Indeed $J_k=O_u(1)$ and $v\asymp_u k^{-1/2}$ below $n/2$. At equality the last term absorbs both terms involving $v$. Taking $k=1$ gives $Q_2^{[1,1]}(\beta)\asymp n^{2/3}$. At $k=\lfloor n/2\rfloor$, the last term is $\Theta(\sqrt n)$ and dominates the others.

Let $k_0=\lceil n^{2/5}/\log^{3/5}(\ee n)\rceil$. At $k_0$ the last two terms are both of order $P=(n\log(\ee n))^{2/5}$ and dominate the others. Smaller sizes pay at least the third term at $k_0$, larger ones at least the fourth, since $k\log(1+c/k)$ increases in $k$. Thus for all sufficiently large $n$,
\[
 \underbrace{Q_2^{[1,1]}(\beta)}_{\Theta(n^{2/3})}
 >
 \underbrace{Q_{\rm fix}}_{\Theta((n\log n)^{2/5})}
 >
 \underbrace{Q_2^{[1,\lfloor n/2\rfloor]}(\beta)}_{\Theta(n^{1/3})}.
\]
The second gap shows why optimizing a single fixed size cannot recover the full benefit of varying the size.

\section{Proofs for Algorithm~\ref{alg:point}}\label{app:design}
We prove the four lemmas used in Section~\ref{sec:alg} to bound the number of trials in Algorithm~\ref{alg:point}. We first analyze learning from scratch and testing accurate predictions. We then bound the loss from using predictions, show how to verify the plan and check that Phase II fits the budget chosen in Phase I. We use the estimates in Appendix~\ref{app:first} throughout.

Here and in Appendix~\ref{app:first}, we use panels of size $k$ (default $l$). In local measurement bounds, $h$ denotes $h_k=\min\{k,n-k\}$. For $l\le k\le n/2$ the normalization stays $I=u^2$. We work in the rescaled units specified in Appendix~\ref{ap:phasecost}.

\subsection{Proof of Lemma~\ref{lem:basic}}\label{ap:search}
We prove the two cost bounds in Lemma~\ref{lem:basic} of Section~\ref{sec:panel}. In Phase III we estimate the first bids from scratch. In Phase II with $\eta\le2^{-10}$, we can use the predicted first bids after testing their accuracy. Both procedures use the same search for higher bids.

\para{Learning from Scratch.} If $B=0$ or $\tau=0$, use zero. Let $E_i$ bound the absolute errors in both first-bid estimates on platform $i$ as in Appendix~\ref{ap:panels}. For $m=1$, we use these estimates and maximize estimated value under the two constraints relaxed by $\eps/2$ and $(1+\tau)\eps/2$, respectively. The bound $\sum_i E_i\le\eps/64$ makes the true optimum feasible for this program and bounds the error of its output in each column by $\eps/64$. For $m\ge2$ write $v^+,p^+$ for the increments from level one, $z^+=v^++p^+$. Both curves are 1-Lipschitz in $z^+$, and $g=v^+-(1-w)z^+$ is concave. Its range has length at most one.

We apply the bracketing procedure of Lemma~\ref{lem:bracket} in Appendix~\ref{ap:batch} to locate a bid on either side of a target. At failure price $p$ and accuracy $e$, use $T=C'(\log(1+m)+\log(1/p))$ and $O(e^{-2})$ simultaneous steps per reading. For coordinate search set $s=e/4$ and interpolate validated endpoints or use a validated near hit. For an unknown right endpoint first estimate it to $e/8$ and cap the target at its lower confidence bound. Total error is at most $e$. Outward loss from a center is convex and starts at zero, so positive sublevels are prefixes. Search both sides at $(1+6\xi)t$ to accuracy $\xi t$, $\xi=1/128$. The inner integer endpoints (physical if no crossing) enclose all bids losing at most $t$ and lose at most $(1+12\xi)t$.

\para{Noisy Maximization.} Extend the score with slope $-1$ on the right. For successive differences $\Delta_1,\Delta_2$ at the three quartiles put $\Delta=\max(\Delta_1,-\Delta_2)$. Extrapolating the inner secants by concavity bounds midpoint loss by $2\Delta$. Halve precision $b$ from above the range to $b_*\le e/32$, measuring values within $b/2$. If estimated $\Delta_1$ or $-\Delta_2$ exceeds $3b$, discard the corresponding outer quarter and restart coarse. Otherwise refine or return the finest midpoint. At the first left cut at $b$, the preceding comparison gives $\Delta\le12b$. The new endpoint is within $3\Delta$ of optimal and never decreases in score. Each such cut gains $2b$ or more, allowing at most 19 per side and scale. At $b=2^jb_*$ cap visits at $38(j+1)+1$ (only cuts here or finer end these visits), returning a default on overflow. Price each visit at $cp\,2^{-j}/(j+1)$. Geometric summation gives the location cost. Comparing adjacent integer endpoints at the returned interpolation gives error at most $e$.

\para{Local Tables.} Given total error budget $d_0$ and risk $\omega$, put $b_*=d_0/(32n)$, $t_a=b_*(1+\xi)^a$ up to the first level at least one and $\Lambda=2(n\log(1+C_0)+\log(1/\omega))/d_0$. At each level search for a positive maximizer to error $t_a$, at price $\exp[-M(1+a+\Lambda t_a)]$. Use new validation with $\lceil C_M(1+a+\Lambda t_a)/(\xi t_a)^2\rceil$ steps. Pick the center maximizing validated score minus $\xi t_a$, then find the two drop endpoints at each scale around it and validate them likewise. Include the actual first, last and zero levels. For every $x\ge0$, except at price $C_0\exp(-32\Lambda x)$ all searches at scales $t_a\ge x$ succeed and all validation errors are at most $\xi t_a+x$. This follows by summing over $a$ and using $(1+a+\Lambda t_a)(1+x/(\xi t_a))^2\ge1+a+\Lambda x$. The center loses at most $2b_*+4x$ by comparison to the first scale above $x$.

For a target positive integer bid of loss $r_+$ from the best positive level choose the first scale at least $r_+$ above every failed boundary scale. It is at most $(1+\xi)\max(b_*,r_+,x)$, with the outer endpoints always valid at the top. Mix the two covering endpoints to match the true $z^+$. Loss in value and excess payment both equal score loss there. Subtract $\xi t_a$ from estimated values and add it to payments before restoring the first bid. Since $(1+14\xi)(1+\xi)<5/4$, the adverse error for forward coverage is bounded by $r_+/4+4b_*+7x+E_i$. Conversely the true value and payment of each table bid suffer adverse error at most $x+E_i$. Both inequalities extend to mixtures by linearity of the score loss, including mixtures with zero. Replace $r_+$ by the larger unrestricted local score loss.

For the residual $D_i$ beyond first-level and score terms, \eqref{eq:joint} gives $\Prob(D_i>8b_*+16x_i\ \forall i\in J\mid\mathcal F_{\rm start})\le\prod_{i\in J}C_0e^{-32\Lambda x_i}$. We also use this integration rule in Appendix~\ref{ap:hull}. For nonnegative $U_i$, expand $\prod_i(1+\int_0^{U_i}\lambda e^{\lambda t}\,\dd t)$ and integrate each joint tail against the product kernel. With $U_i=(D_i-8b_*)_+$ and $\lambda=\Lambda$ this bounds $\E \exp(\Lambda\sum_i D_i)$ by $e^{8\Lambda n b_*}(1+C_0)^n$. Thus $\sum_i D_i\le d_0$ except at risk $\omega$. Summing $(\log(1+m)+1+a+\Lambda t_a)/t_a^2$ over scales gives $O((n^2\log(1+m)+n\log(1/\omega))/d_0^2)$ simultaneous steps.

When the current table yields too little value, we update the weight $w$ using Lemma~\ref{lem:update-weight} in Appendix~\ref{ap:windowgain}. We use $R_w(X)$ from that lemma for the loss in weighted score of plan $X$ relative to the best unconstrained plan.

\begin{proof}[Proof of Lemma~\ref{lem:basic} for Phase III]

For $m\ge2$, start at $w_0=1/2$ with loss at most $n$. Put $J=\lceil\log_2(n/\eps)\rceil$, $L_s=n2^{-s}$, $d_s=L_s/16$. At stage $s$ use $d_s/2$ as local budget and $\omega_s=\delta2^{s-J}/16$, so $\sum_i E_i\le\eps/64\le d_s/2$. For the sum $\mathcal K_s$ of local table hulls, set $Q_s=\operatorname{conv}(\{0\}\cup(\mathcal K_s+(-d_s,d_s)))$. True mixtures dominate $Q_s$, giving $V_s\le V^*$ at $\Delta=0$. The table witness for $X$ loses at most $2d_s+R_{w_s}(X)/4$ per column, so $e_s=2d_s$. Thus for $s<J$ the update in Lemma~\ref{lem:update-weight} preserves $R_{w_{s+1}}(X^*)\le L_s/2$.

\para{Final Recovery.} Optimize on $\mathcal K_J$ at $\Delta=\eps/2$. Since every table includes zero, undoing the adverse shift of the witness for $X^*$ in $Q_J$ gives a witness losing at most $2d_J+L_J/4=3L_J/8$ per column. Apply Appendix~\ref{ap:windowgain}'s payment-preserving moves to leave one mixture at most. Reverse table error is at most $d_J$ per column.

For a remaining mixture $\mu$ on platform $i$, bracket zero in $A_j=z_j-\sum_{j'}\mu_{j'}z_{j'}$, $z_j=v_{ij}+p_{ij}$, including level zero. Subtract an independent reading at a level drawn from $\mu$ from a singleton reading at $j$. Appendix~\ref{ap:panels} gives proxy $O(k)$ including bounded mixture noise. For $0<e\le2$ apply Lemma~\ref{lem:bracket} with $s=e/4$, validate endpoints within $s$ and interpolate to minimize absolute validated difference. The true interval meets $[-s,s]$, giving error at most $3s$ (take the physical endpoint at a sentinel since $A_0\le0\le A_m$). For $e>2$ any bid works. Unit Lipschitz continuity and concavity of value and convexity of payment in $z$ bound adverse error by $e$ per column. At exponent $Y\ge1$ this costs $O(k(\log(1+m)+Y)/e^2)$ trials, averaging $O(k/e^2)$ samples per comparison and $O(kY/e^2)$ per validation.

Take $e=\eps/4$ and risk $\delta/8$. Then $d_J+e\le5\eps/16$, $\sum_s\omega_s<\delta/8$ and \eqref{eq:reliable} follows. Including recovery, at most $8n$ trials per table step give $O(u^{-2}\sum_{i\ge0}4^{-i}[n\log(1+m)+L_\delta+1+i])=O(D/I)$ trials. Enforce caps on every path.
\end{proof}

\para{Testing Predictions.}
In the small-error branch of Section~\ref{sec:panel}, we rely on the predictions for the first bids. To justify this choice, we test each column for mean absolute error above $u/128$. We use the pooled test in Appendix~\ref{ap:windowtest} or look for a direction in which large errors add up, then check that direction on fresh data to control the risk of rejecting accurate predictions.

\begin{proof}[Proof of Lemma~\ref{lem:basic} for $\eta\le2^{-10}$]

For $x_i=\xi_i^{(j)}$ put $v_0=1/128$, $R=\eta^2\le2^{-20}$, $\Phi_R(x)=\log(1+x/R)/x$, $h_l=\min(l,n-l)$ and $H=h_+$. Use $M$ units, $g$ per block and $p$ platforms per group, with $g\mid M$, $gp\le H$ and $ch_l\le Mp\le n/2$. For $l\le n/2$ take $k=\max(l,gp)$, otherwise $k=l$. Thus $gp\le h\lesssim Mp$ and normalization stays $I$. At cost $O(M)$ we target false acceptance $Ce^{-cM}$ for $\overline{|x|}>v_0$ and false rejection $Ce^{-cMg}$ for $\overline{x^2}\le R$.

For bounded $g$, use a majority of $O(M)$ copies of Lemma~\ref{lem:pooled} at normalization $uv_0/2$ and threshold $3/2$. Indeed $F_J\le1+R/v_0^2\le1+1/64$ on good inputs and $F_J\ge 2\overline{|x|}/v_0>2$ on bad ones.

\para{Finding and Checking a Direction.} Choose one permutation $\sigma$ with all permutations equally likely. Use it to form the following candidates, each consisting of $M$ units.
\begin{itemize}
\item[$\bullet$] Divide the first $Mp$ positions into $M$ groups of size $p$. A unit is a group sum with independent fair signs on its members. Its scale is $L_b=\sqrt p$. Measure the sums in batches of $\lfloor h/p\rfloor$ groups with Walsh columns and $Ck/(pu^2)$ rows per batch.
\item[$\bullet$] Take $K=2^j$ from one through the first $K_J$ with $K_J^{3/2}\ge n/M$, skipping $Kv_0/16>1/u$. For each $K^{3/2}\ge p$ consider the first $N_K=\min(n,\lceil MK^{3/2}\rceil)$ positions. Measure each position only at its first such scale $K(t)$, using $Ck(j+1)/(uK)^2$ rows in batches of at most $h$. The $M$ positions with largest absolute readings in this prefix are the units, with $L_b=K$.
\end{itemize}
Round row counts up to legal Walsh orders. Earlier readings meet the later precision requirement because $(j+1)4^{-j}$ decreases. Since $Kv_0/16\le1/u$, rounding multiplies costs by at most a constant. The group measurements cost $O(M)$ and the prefix measurements cost $O\left(\sum_{K^{3/2}\ge p}(N_K+h)(j+1)/K^2\right) \lesssim M\sum_{j\ge0}(j+1)2^{-j/2}=O(M)$.

Orient each unit by its estimated sign and partition the units in permutation order into blocks of $g$. For the vector of oriented block sums $y$ use
\begin{equation*}
 \mathcal D(y)=\frac1M\sum_B\min\{g,(y_B)_+/L_b\}
                   +\frac1n\sum_B(y_B)_+ .
\end{equation*}
The terms detect dispersed and concentrated errors, respectively. Maximize the initial estimate of $\mathcal D$, fix the selected orientation and remeasure its block sums on fresh trials. Reject if the new statistic exceeds a small fixed constant.

Since $ML_b\le2n$, the change from errors $e_B$ is at most $3\sum_B|e_B|/(ML_b)$. A union over $2^M$ group signs bounds initial absolute error by $\epsilon M\sqrt p$ except at risk $e^{-\Omega(M)}$. For each prefix the proxy $O(K^2/(C(j+1)))$ and $\exp(O(M(j+1)))$ signed supports of size at most $M$ give error $\epsilon MK$ except at risk $e^{-\Omega(M(j+1))}$ even after selection. Choose $C$ large for any fixed $\epsilon>0$.

Confirm in batches of $\lfloor h/(gp)\rfloor$ whole blocks using $Ck/(pu^2)$ Walsh rows, costing $O(M)$ with directional proxy $O(p/C)$. Conditional on the initial data, union over $2^{M/g}$ signs gives total error at most $\epsilon ML_b$ except at risk $\exp(-\Omega(MgL_b^2/p))\le\exp(-\Omega(Mg))$.

\para{Detection of a Large Absolute Error.} Mark positions with $|x_i|\ge Kv_0/16$. Suppose some scale before $K_J$ has marked fraction $f\ge K^{-3/2}/4$. If $K^{3/2}\ge p$, the prefix contains at least $M/8$ marks except with probability $e^{-\Omega(M)}$ by sampling without replacement. If $K^{3/2}<p$, then $pf\ge1/4$. The first $Mp$ positions contain at most $3nf/4$ marks except with the same probability. Until this many marks are used, the next group's conditional mark count has mean $\mu\ge pf/4$ and second moment at most $\mu+\mu^2$. The count reaches $\mu/2$ with probability at least $1/68$. Given this, the fourth moment bound for the signed sum gives magnitude at least $\sqrt p\,v_0/128$ with probability at least $1/12$. The exponential bound for sequential Bernoulli successes up to this limit gives a constant fraction of such groups.

In either case a constant fraction of the estimated magnitudes exceed $c L_b$ on the initial accuracy event. Indeed, errors on any $M$ positions cost at most $\epsilon M L_b$, and selecting the largest readings can only increase their count above threshold. A block with $b'$ such units contributes at least $\min(1,c)b'$ before division by $M$ in $\mathcal D(y)$. If no earlier scale qualifies, the earlier shells and initial segment have total mass at most $nv_0(1/16+\sum_{j\ge0}2^{-j/2}/32)$. Thus for $\overline{|x|}>v_0$ the last marked set has mass above $nv_0/2$ and its scale cannot have been skipped. Here $N_{K_J}=n$. If there are fewer than $M$ marks the second term detects this mass, since $MK_J\le2n$. Otherwise use the first term. The best candidate therefore has a true statistic bounded below by a positive constant, except with probability $e^{-\Omega(M)}$.

\para{Protection of Accurate Forecasts.} Assume $\overline{x^2}\le R$. The second term is at most $\sqrt R$. If $nR\le c_0M$, the first is at most $\sqrt{Mp\,nR}/(ML_b)$, proving the energy guarantee for every admissible block size. Otherwise $g\le1/R$ and we bound the first term simultaneously over all candidates. We need no accuracy event for the first measurements on this side.

Use a common truncation height $X$ with $g\lesssim\Phi_R(X)$. For a group, clip each $x_i/\sqrt p$ at $\pm X$. Fix any of the $3^M$ choices to orient or omit groups. The sum $U$ of their truncated signed contributions satisfies $\E e^{\lambda U} \le\left(1+\frac{R}{pX^2}(\cosh(\lambda X)-1)\right)^{Mp} \le\exp\!\left(\frac{MR}{X^2}(e^{\lambda X}-1-\lambda X)\right).$ Indeed, first average the fair signs using the series for $\cosh$, then use the product bound for sampling without replacement. Taking $\lambda=X^{-1}\log(1+cX/R)$ at threshold $cM$ gives exponent $\Omega(M\Phi_R(X))$, covering the union when $g$ is large.

For the individual units, the truncated sum of any $M$ selected magnitudes divided by their scale is at most $c'M+V$, where $V=\sum_{t:\,K(t)\ {\rm defined}} \min(X,|x_{\sigma_t}|/K(t))\ind_{\{|x_{\sigma_t}|\ge c'K(t)\}}$.
This uses $K(t)\le K$ at every later prefix. Summing over the first appearances gives $\E V\lesssim MR\sum_K K^{-1/2}\lesssim MR$. For different nonnegative increasing functions of the sampled magnitudes the expectation of their product is at most the product of expectations. To see this, integrate their upper level sets and reveal positions in order of decreasing required threshold. Earlier successes only reduce the conditional probability of the next success. Applying this to the exponential factors and using the secant bound on $[0,X]$ gives $\Pr(V\ge cM)\le\exp[-(c''M/X)\log(c''/R)]\le e^{-\Omega(Mg)}$.
The last inequality uses $\log(1+X/R)\le\log(1/R)+X$ and large $g$. Choose $c'$ small compared with $c$.

\para{The Omitted Mass.} If $g\lesssim\Phi_R(X)$ for $X=\min\{2/(u\sqrt p),C_0Rn/(Mp)\}$, the first cutoff removes nothing. When the second is smaller, any candidate loses at most $nR/(L_b^2X)\le M/C_0$ in normalized sum.

For the remaining cases take $X=1/g$, so $\Phi_R(X)\ge g\log 2$. Mark as exceptional the first $Mp$ positions exceeding $\sqrt p/g$ in magnitude and the positions with $|x_{\sigma_t}|>K(t)/g$ when $K(t)$ is defined. Count overlaps once. With $f(b)$ the population fraction above $b$, the expected count is at most $(M/g)\Lambda_p$, where $\Lambda_p=gp f(\sqrt p/g)+2g\sum_{K^{3/2}\ge p}K^{3/2}f(K/g)$.
If $\Lambda_p\le e^{-c g^2}$, the same product bound gives probability $e^{-\Omega(Mg)}$ of $c'M/g$ or more exceptions. Omitting blocks meeting exceptions changes the first term of $\mathcal D(y)$ by at most $g/M$ per exception. On the other blocks the truncated bounds apply.
We have $\sum_p\Lambda_p\lesssim g^3R$ over geometrically spaced $p$. Sum the first term as a geometric series at each position. In the second, each $K$ occurs at most $C(1+\log K)$ times and $f(K/g)\le Rg^2/K^2$. When $M=g$, a single exception can spoil a block. Its probability is bounded by $\E_p\Lambda_p$ if $p$ is randomized independently.

\para{Selecting the Groups.} We give the budget calculation using the coefficients in Appendix~\ref{sec:coef}. If the intended cost is a constant fraction of $n$, learn directly. For the energy bound choose $M$ of order $\max(\psi,nR)$ with a sufficiently large constant, $g\asymp\min(M,H)$, and $p=\lfloor\min(H/g,n/(2M))\rfloor$. Round $M$ to a multiple of $g$, decreasing $g$ if necessary. Then $Mg\gtrsim L_\beta$, $Mp\gtrsim h_l$ and $nR\le c_0M$. This covers $R=0$ and $L_\beta\ge n$ since $\bar L_\beta/\Gamma\ge nR$ in the latter case.

For $R>0$, $L_\beta<n$ set $G=\min(\sqrt{L_\beta},H,\Gamma)$, $g=\lfloor cG\rfloor$ with $c$ small and $S=L_\beta/g$. For bounded $G$, take $g=1$ and use the symmetric test with $M\asymp L_\beta$. Otherwise $S\ge g$. If $G\le G_1$ or $G\le G_2$, take $M\asymp S$ and $p$ as above. If $Mp\gtrsim n$, the second cutoff is $O(R)$. Otherwise $p\asymp H/g$ and the cutoffs are at most $C\sqrt{G/H}/u$ and $CRnG^2/(L_\beta H)$. For the corresponding argument $x$ of $\omega$ and $\nu=1/2,2$ respectively, $w=RG\le\omega(x)^{1/(1+\nu)}$. This implies $\log(1+xw^\nu)\ge xw^{1+\nu}/(1+\nu)$ by checking the largest $w$ using $\omega(x)\ge(1+x)^{-1}$ and then using monotonicity of $\Phi_R$. Thus $g\lesssim\Phi_R(X)$ for the smaller cutoff. When $g^2\le c_1\log(\ee/R)$ the same choice works by $\Lambda_p\lesssim g^3R$.

It remains to cover $g^2\le c_1\log\log(\ee^\ee W)$, where $W=H\min(1,\bar L_\beta/h_l)$. If $SH/g$ is a constant fraction of $n$ or larger use the second cutoff. Otherwise let $J=\lfloor c_2\log W\rfloor$ and $M=g\lceil S/(Jg)\rceil$. Choose $J$ distinct powers of two in $[\max(1,h_l/M),H/g]$. The endpoint ratio is at least $W/(g^2J)$ since $M\ge S/J$. For sufficiently small $c_1,c_2$ there are enough choices, $J\ge\exp(Cg^2)$, and $Mp\le n/2$ since $M\le2S$. If $S\ge Jg$, run once per choice. At least seven eighths of the choices have $\Lambda_p\lesssim g^3R/J\le e^{-c'g^2}$. Independent trials and majority vote give error exponents of order $JM$ and $JMg$. Otherwise $M=g$ and we draw a fresh equally likely choice per repetition. Now $\E_p\Lambda_p\lesssim g^3R/J$, so $\lceil S/g\rceil$ repetitions give exponents of order $S$ and $Sg$. Both plans cost $O(S)$.

We choose the cheaper of this test and the energy test. We then use independent majority votes to reach the required constants and cost $O(L_\delta+s_\eta)$, without increasing the size of an individual repetition. For $m\ge2$ the nontrivial regime has $l>n/2$ and all these measurements use size $l$. After certification we use the preceding table construction with the predicted first bids. For $m=1$ maximize forecast value with half the allowed slack in each constraint. On the accepted accuracy event, the error of either column for any activation vector is at most $\eps/128$, so the true optimum is feasible in this program and the output meets \eqref{eq:reliable}.
\end{proof}

\subsection{Proof of Lemma~\ref{lem:activation-loss}}\label{ap:candidate-details}
To prove the score bound in Lemma~\ref{lem:activation-loss} of Section~\ref{sec:choose}, we compare the proposed and optimal bids at the same weight. Bounding their scores separately would count the same prediction error twice and obscure the threshold at $E=2u$.

\begin{proof}[Proof of Lemma~\ref{lem:activation-loss}]
Fix $w\in[0,1]$ and write $\Phi_w(X)=wV(X)-(1-w)P(X)$. With exact gains, the error in the first bid's score shifts all positive scores equally. On platform $i$, let $\theta$ be the highest predicted positive-bid score in units of $u$. Its true counterpart is $\theta+x_i$, where $x_i=w\xi_i^{(1)}+(1-w)\xi_i^{(2)}$. Thus the best positive bid is known and only the decision to bid can incur a loss. Write $x=x_i$ and denote the activation weight by $\varphi(\theta)=[1/2+\theta/4]_{[0,1]}$. For $|\theta|\le2$ we have
\[
 \frac12+\frac{x^2}{8}-\big[(\theta+x)_+-\varphi(\theta)(\theta+x)\big]
 =\frac{\theta^2+(|\theta+x|-2)^2}{8}.
\]
For $|\theta|>2$, clipping gives a loss of at most $(|x|-2)_+\le 1/2+x^2/8$ in the same units. In both cases the loss on platform $i$ is at most $u(1/2+x_i^2/8)$. By convexity and the two error bounds defining $\cG_\eta$,
\[
 \frac1n\sum_i x_i^2\le \frac1n\sum_i\bigl(w(\xi_i^{(1)})^2+(1-w)(\xi_i^{(2)})^2\bigr)\le\eta^2 .
\]
Averaging the loss bound proves the claim.
\end{proof}

For $\eta<2$ and exact gains, the average loss is strictly below $u$. The sum of squares in the proof identifies where this slack can vanish at the threshold. A small perturbation of the activation probability toward the observed sign helps precisely when $\theta$ is close to zero and $|x|$ is close to two.

\subsection{Proof of Lemma~\ref{lem:response}}\label{ap:hull}
For Lemma~\ref{lem:response} in Section~\ref{sec:choose}, we must verify value and payment separately because a weighted score alone cannot certify both constraints. We first bound both estimation errors for all weights. We then show how estimating error signs helps when the test leaves too little slack.

We need this tradeoff only when $\eta>2^{-10}$, $L_\beta<n$, and either $m=1$ or $l\ge n/2$. For larger menus the search cost includes identifying a favorable upgrade. Lemma~\ref{lem:response} quantifies when testing alone suffices and how much extra it costs to estimate signs at precision $\varrho$.

At $\varrho=d$ we use the first bound. Otherwise $\varrho=K_*x_g$ and the second bound pays for learning signs. We justify this choice in Appendix~\ref{ap:phasecost}.

Write $q=\varrho$, use bars for population means and set $Y=L_\delta+L_\beta+O(1)\asymp y$ to control both risks. We use the loss functions $R,H,F_-$ in Appendix~\ref{ap:resid}, the tests in Appendices~\ref{ap:resid} and~\ref{ap:fine}, and the scores $A_i$, weights $f_i$ and sign estimates $Z_i^a$ in Appendix~\ref{ap:weak}. For one bid the calibration panels have size $k=k_+$ with $h=h_k$ in the local variance bounds (or $k=l$ for direct tests). For multiple bids we use $k=l$.

\begin{proof}[Proof of Lemma~\ref{lem:response}]
We start with the first bids and then account for gains from higher bids. We give the cost of using different panel sizes for a single bid level after the proof.

\para{Monotone Weights.} For ordinary calibration Lemma~\ref{lem:weighted} with $R=1$ gives error $\varrho$ at cost $O(Y/\varrho^2)$. The same conclusion holds for bounded variation weights on a finite mesh by taking the initial value and the cumulative positive and negative variations separately.

For the sharper calibration of $\varphi(A)$ put $D_\varphi=\overline{(\varphi(A)-1/2)^2}$. Measure the constant half once using panels drawn with equal probability from all $k$-subsets (before the sparse updates when used) to accuracy $\alpha q$ at cost $O_\alpha(1+Yh/(k^2q^2))$. Treat the positive and negative parts of $\varphi(A)-1/2$ separately, reversing the order for the negative part. We show how to use one call to Lemma~\ref{lem:weighted} per part, even when the allowed error varies across directions.

Let $0=a_0\le a_1\le\cdots\le a_J\le1$ be the vectors of one part in increasing order. Write $D_d=\overline{a_d^2}$, $c_d=q/(q+D_d)$ and $c_{J+1}=0$. Measure the increasing weights $b_d=\sum_{j=1}^dc_j(a_j-a_{j-1})$. They are bounded by $b_J\le1$. Summation by parts and the triangle inequality give $\sqrt{\overline{b_J^2}} \le\sum_{j=1}^J(c_j-c_{j+1})\sqrt{D_j} \le\sqrt q\int_0^1 t^{-1/2}\,\dd t=2\sqrt q ,$ since $D_j\le q/c_j$. Use $R=\min(1,4q)$ and accuracy $\alpha q$ in Lemma~\ref{lem:weighted}. From its estimates of $\overline{b_jX}$ recover $\overline{a_d X}$ by the identity $a_d=b_d/c_d-\sum_{j=1}^{d-1}(1/c_{j+1}-1/c_j)b_j$. The absolute coefficients sum to at most $2/c_d$. Thus a single simultaneous event gives error $2\alpha(q+D_d)$ at every direction. The two parts together give error $O(\alpha(q+D_\varphi))$ at total cost $O_\alpha(1+Y/(hq^2)+Y/q)$, with failure probability $O(e^{-Y})$. For a bounded variation term supported after an increasing indicator turns on, the cumulative variations are bounded by a constant times that indicator. Use its average in place of $D_\varphi$.

\para{Gain and Conservative Coordinates.} Write $\omega=(w,1-w)$, $x=\sum\omega_j\xi^{(j)}$ and
$S=\sum\omega_j F_-(\xi^{(j)})/2-R(A,x)$. Then $S\gtrsim (\varphi(A)-1/2)^2+\sum\omega_j H(\xi^{(j)})+w(1-w)\ind_{\{\sgn\xi^{(1)}\ne\sgn\xi^{(2)}\}}$.
The bounds on $2R(\theta,x)$ in Appendix~\ref{ap:resid} control the $H$ terms. On $|A|\le2$ the square identity pays $A^2/8-O(H)$ on bounded errors. Outside use $R\le(|x|-2)_+$ columnwise and the strict margin near magnitude two. For opposite signs, if $|A|\le1$ and both magnitudes are within $1/4$ of two, the convexity gap of the positive part is at least $3\min(w,1-w)/4$. Otherwise a preceding term pays.

Use $\varphi(A)$ and, on the second branch, $\varphi(A)+\lambda f Z^a$ for $a=1,2$. Report both columns in value and negative payment, subtracting the stated calibration errors. In the direct test read all totals by monotone calibration. There the same slack bounds follow from $F_J\ge\overline{J(X)}$ and the square identity, using $J(X)-|X|$ in place of $H(X)$ up to constants.

\para{Calibrating the Gain with One Sign Comparison.} For the two tests that supply $U_j^H$, estimate the disagreement rate $D_{12}$ of \eqref{eq:differ}. For $m\ge2$ its estimate is already available. For $m=1$ constant accuracy suffices. Share the sampled positions in the initial readings of Appendix~\ref{ap:resid} or the first screen of Appendix~\ref{ap:fine}. Let $v$ be the fraction of observed sign disagreements. A sphere net for the directional noise bounds the average squared reading error by $\alpha$ with the existing choices of sampling constants. If both true magnitudes are at least one, a sign error costs at least one in squared error. The remaining population fraction is at most $\overline H_1+\overline H_2$. Bernstein's inequality for the $C_\alpha Y$ or more sampled positions therefore gives
$|v-D_{12}|\le C\alpha+\overline H_1+\overline H_2$ except with probability $O(e^{-2Y})$.
Use $U_{12}=\min(1,v+C\alpha+U_1^H+U_2^H)$ in this case.

Write $s^j=\sgn\xi^{(j)}$ and clip at eight as before. Replacing each clipped factor by twice its sign costs at most $8\big||\tilde\xi^{(a)}|-2\big|+2\big||\tilde\xi^{(j)}|-2\big|$ in the product. Each squared deviation is bounded by the corresponding $H$. Hence simultaneously for all directions, $\overline{f\tilde\xi^{(a)}\tilde\xi^{(j)}}\ge L_{aj}:=4\bar f-8\ind_{\{a\ne j\}}U_{12}-8\sqrt{U_a^H}-2\sqrt{U_j^H}$.
By Lemma~\ref{lem:weak-preference} we can report $\gamma q(L_{aj}-\alpha-CU_a^H)-CU_j^H$ as a lower bound on $\overline{fZ^a\xi^{(j)}}$. Indeed the last penalty pays for unclipping. Since $1-f_i\le4|\varphi(A_i)-1/2|$, the slack bound gives
\[
 1-\bar f\lesssim\sqrt{\overline S},\qquad
 \sum_j\omega_j\sqrt{U_j^H}\lesssim\sqrt{\overline S+\alpha q},\qquad
 w(1-w)U_{12}\lesssim\overline S+q+\alpha .
\]
Thus $\sum_{a,j}\omega_a\omega_jL_{aj}\ge4-C(\sqrt{\overline S}+\sqrt q+\alpha)$ and
$|\overline{f A\tilde x}|\le8(1-\bar f)$ for $\tilde x=\sum_j\omega_j\tilde\xi^{(j)}$. In the direct test we calibrate the original weights. The same replacement by twice the signs bounds $\overline{f\tilde x^2}$ directly, using the true disagreement rate and the clipped deviations controlled by $J(X)-|X|$.

For sufficiently small fixed slack, averaging the improvements with weights $\omega_a$ and applying \eqref{eq:weak} therefore gives at least $\lambda\gamma q(1-C\alpha)-C\lambda\sum_j\omega_j\overline H_j-O(\lambda\alpha q)$, with the preceding substitution in the direct test. Choose $\lambda$ small to pay the second term from $\overline S$, then $\alpha,c_1$ small. Large slack needs only the base response. In the direct test, this proves the stronger bound $\sum_j\omega_j F_{J,j}/2-c_2 q$ on the gain branch and $\sum_j\omega_j F_{J,j}/2$ on the first branch, before calibration, with $F_{J,j}$ the pooled mean in column $j$. Only the monotonicity of $A_i$ and the additive shift $x_i$ were used. Thus the same argument applies conditionally to a fixed table of positive-bid increments. Including calibration gives loss at most $1-cq$ in units of $\eps$. On the first branch this follows from the test alone. For $m=1$ use a direction mesh of spacing $o(qu)$, optimize the conservative hull and mix directly, as in Section~\ref{sec:choose}.

\para{Higher Bid Levels.} Use Appendices~\ref{ap:batch} and~\ref{ap:combine} with $\varpi$ a sufficiently small multiple of $q$. For rounding replace $H$ by its quadratic continuation to $d_x=K_0$ and tangent thereafter, for a large fixed $K_0$. All scalar proofs apply with fixed cutoffs increased above $2+K_0$ and tail slope $2K_0$. The slack bound increases by a fixed multiple of the difference. For $q$ bounded below on the first branch we can use a fixed smaller precision at constant-factor cost.

Use the updates of Lemma~\ref{lem:update-weight} as in Appendix~\ref{ap:search}, starting from $w_0=1/2$ with $L_j=n2^{-j}$. On passage $\sum_i E_i\le6\eps\le L_j/32$ while $L_j>256\eps$, so forecasts replace first-level measurements without calibration, giving loss at most $L_j$ at the first fine layer.

Continue through the first $L_j\le\kappa\eps$, $\kappa=cq/100$. Use relative tables with base $uT_j$, $T_j=T_e\sqrt{L_j/(q\eps)}\le1$ since $T_e=o(\sqrt q)$, and tail parameter $a/(uT_j)$, $a=KL(\varpi)$. Clip increments to $[0,1]$ and shift each nonzero entry adversely by $10uT_j$ per column. For $e_i=(D_i/u-9T_j)_+$, joint tails at $t_i\ge0$ are bounded by products of $C_0e^{-2a(1+t_i/T_j)}$. Appendix~\ref{ap:search}'s integration rule for $U_i=\ind_{\{e_i>0\}}+e_i$ gives $\E \exp(a\sum_iU_i)\le(1+2C_0e^{-a})^n$. Thus $\sum_iU_i=O(n\varpi)$ except at risk $Ce^{-cn\varpi L(\varpi)}$. In units of $u$, coverage costs $20T_j+e_i$ plus a quarter of local loss, reading at most $e_i$.

Let $H_i^+$ be the maximum corrected upgrade score including zero. Force full activation at its maximizer if $D_i^*=\ind_{\{H_i^+>\nu(-A_i-4)_+\}}=1$. Otherwise activate level one with probability
$\varphi(A_i)+f_i(\lambda Z_i^a+B_i+\lambda_1 E_i)$,
also allowing the version without $Z$. Choose small coefficients so these are probabilities. Here $B_i,E_i$ are the small and large span responses of Appendix~\ref{ap:combine}. For the unforced formula read $\varphi$ and $Z$ as above. Read the terms with $E$ and the entire correction multiplied by $D^*$ using cumulative variation, since these indicators are increasing. For $B$ use the lower estimate, $a'\ne j$, $\overline{f B\xi^{(j)}}\ge\tfrac32\overline{fB}-C\varpi- C\lambda_*(U_j^H+\omega_{a'}U_{a'}^H+\omega_{a'} U_{12})$
where $\lambda_*$ bounds the amplitude. On the support of $B$ we have $|A_i|\le a_0\le1/8$ and $w(\hat v_i+u)\ge u/4$. Put $t_i=A_i+x_i$ and write $P_j=H(\xi^{(j)})+\omega_{a'}(H(\xi^{(a')})+\ind_{\{s^1\ne s^2\}})$ pointwise.

If $\hat v_i<u$, then $w>1/8$, $\xi_i^{(1)}>-1$ and $B_i$ is a fixed positive response. For $\xi_i^{(j)}<3/2$, $P_j$ is bounded below by a positive constant. Indeed $H$ pays for magnitudes below $3/2$, and if $\xi_i^{(2)}\le-3/2$ either the signs disagree or $H(\xi_i^{(1)})\ge1$. Thus $fB\xi^{(j)}\ge(3/2)fB-C\lambda_*P_j$, with the linear tail of $H$ covering large errors.

For $\hat v_i\ge u$, clip at eight and use the ideal mean of $B$. If $P_j$ is small, $x_i$ and $\xi_i^{(j)}$ are close to the same signed two and $w|\xi_i^{(1)}|\le4$. For the positive sign $wv_{i1}\ge u$ and $w(\hat v_i+u)\le6wv_{i1}$, so \eqref{eq:upresponse} applies with $\xi_i^{(j)}\ge3/2$. For the negative sign $v_{i1}\le17(\hat v_i+u)$ and the slope in the bid coordinate $z_{j'}$ is at most $-1/34$, giving $|\E B_i|\le C\varpi$. Larger penalties pay for the bounded terms. Apply Appendix~\ref{ap:combine} to the clipped weights and charge the tail to $H$. By \eqref{eq:differ} the weighted penalty is $O(\lambda_*(\overline S+q)+\varpi)$.

\para{Charging the Upgrades.} After subtracting a quarter of the comparator's local loss at $w_j$, its extra score above $(t_i)_+$ is at most $\min(G_i,H_i^++20T_j+e_i)$ by coverage. Apply concentration to $f_i(A_i+3/2)B_i$ on all positions before charging the forced corrections. The weight is nonnegative wherever $B_i$ is used.

For $t_i\ge0$, forcing gains $(1-\varphi(A_i))t_i+H_i^+$ over the base response. Without forcing, $H_i^+\le\nu(-A_i-4)_+\lesssim\nu S_i$. For $t_i<0$ all upgrades have nonpositive score by the marginal ratios. Forcing then requires $e_i>0$ and the entire loss is at most $|x_i|+4+e_i/\nu$. This costs $O(\varpi)$ on average for $|x_i|\le64$. Above 64 the linear tail of $F_-/2$ covers this loss except $e_i/\nu$ with a fixed fraction of slack to spare.

Where $S_i$ exceeds a fixed small constant it pays $20T_j$ and small perturbations. Else $A_i$ is small and $|t_i|$ is close to two. On the negative side the low-forecast response cannot occur at small slack. Indeed, on its support $x_i\le-7/8$ and $w>1/8$. If $\xi_i^{(1)}<3/2$ the first column pays a constant. Otherwise $\xi_i^{(2)}<0$, and either $1-w\ge1/8$ pays via opposite signs or $(1-w)|\xi_i^{(2)}|\ge7/8$ pays via the tail. The crossing test rejects except on $O(n\varpi)$ positions. On the positive side $w(\hat v_i+u)\ge u/4$ necessarily, since otherwise $(1-w)\xi_i^{(2)}\le(1-w)\hat p_i/u\le1/4+a_0$ and $w\xi_i^{(1)}\le1/2+o(1)$. Forcing gains a constant on the first bid. Without forcing, half the large-span perturbation covers $20T_j$ on detection. For $z_{j_*}\le2T_e$ the small response pays $G_i$ by \eqref{eq:upresponse} with large $C_*$ when $\hat v_i\ge u$. For $\hat v_i<u$ the positive score implies $v_{i1}\ge u$ and hence $G_i\lesssim z_{j_*}=O(T_e)$ by the marginal ratios, so the fixed response suffices. These gains absorb the lost perturbations on forced positions and leave a fixed multiple of $\overline S+\overline{D^*}+\overline E$ for calibration. Take $\nu,\lambda_1,\lambda_*$ successively small, then $\varpi/q$ small.

\para{Optimization and Recovery.} Prepay $O(\varpi)\eps$ for tables and $(U_j^H/K_0)\eps$ per column for rounding tails even at the origin. Large $K_0$ fits the latter in the slack. On a sufficiently fine finite mesh, the conservative hull $Q_j$ meets the support bound in Lemma~\ref{lem:update-weight} with $e_j=L_j/16+(1-10\kappa)\eps$. Here $L_j/32$ covers table approximation and $L_j/32$ covers monotone calibration at $q_j=\min(1,q+L_j/\eps)$, taking its constant small and paying $O(\alpha q)$ from the gain. Common estimates keep precision $q$.

Optimize at $\Delta=(1-5\kappa)\eps$ with relaxations $\Delta,(1+\tau)\Delta$. Reject infeasibility, excluded on passage by the shifted origin since both $U_j^H$ are bounded. If all fine optima were below $V^*-\Delta$, Lemma~\ref{lem:update-weight} would give $R_{w_{j+1}}(X^*)\le(R_{w_j}(X^*)/4+L_j/16-5\kappa\eps)/(1+1/4)$. This preserves the bound $L_{j+1}$ and becomes negative at the last layer. Use the best fine solution.

We apply Lemma~\ref{lem:rounding} on the forecast-plus-increment table with $e_i=u[\xi_i^{(j)}]_{[-K_0-2,K_0+2]}$. The deterministic last change in the clipped errors costs at most $2(K_0+2)u\le\kappa\eps/2$ for sufficiently large $K$. The concentration exponent at total clipped loss $\kappa\eps$ is $\Omega(nq^2/K_0^2)$, sufficient by Appendix~\ref{ap:weak}. The excess is prepaid since $(|x|-K_0-2)_+\le H(x)/K_0$. Apply the final comparison in Appendix~\ref{ap:search} to the sole remaining mixture, if any, at error $\kappa\eps$ and confidence exponent $Y$. The combined $2\kappa\eps$ per column fits the $5\kappa\eps$ margin in \eqref{eq:reliable}.

Allocate $Y+C(1+j_{\rm end}-j)$ to layer $j$. The calibration costs sum geometrically since $q_j$ grows as $2^{j_{\rm end}-j}q$ up to a constant cap. The total costs are $O(D+Y+L(q))$ for coarse menus, $O(h(L(\varpi)+\log m)/T_e^2)$ for fine tables, $O(Y/q+Y/(hq^2))$ for fine directional calibration, and $O(1+h(\log m+Y)/(n^2q^2))$ for final recovery. These fit the lemma by the bound on $hX/S^2$ in Appendix~\ref{ap:batch} and the outer menu bounds. These are deterministic caps. The conditional layer errors sum geometrically. Together with the common measurements and the final comparison the failure probability is $O(e^{-Y})\le\min(\delta/2,\beta)$ by choice of the additive constant. On the complementary event every returned bid plan is acceptable, and inputs in the forecast class pass all checks. Rejection invokes fresh full learning.
\end{proof}

\para{Using Different Trial Sizes.}
With one nonzero bid, we can screen and measure at different sizes in Section~\ref{sec:choose}. This lets us pay the logarithmic screening cost at $h=h_l$ and the quadratic measurement cost at $H=h_+$. Put $Y=L_\delta+L_\beta+O(1)\asymp y$ near the threshold. For $h=H$ use the fixed-size construction. Otherwise $h=l<n/2$ and sizes through $H$ have $I=u^2$.

For $Y\le hq^2$ the logarithmic term covers direct testing and calibration at $O(Y/q^2)$, also covered by $O(Y/q)$ for $q$ bounded below. For $hq^2<Y<hq$ use intermediate confidence at $l$, since $Y/(hq^2)\le1/q$. Share positions across columns and match each noise reference to its reading size.

For $Y\ge hq$, take $H'=\min(H,\lfloor Y/q\rfloor)$ and $N=\lceil C_0Y/q\rceil\le n$ distinct positions by $\signcost(q)\ge C_*\cost(q)$ with $C_*$ chosen last. At $l$ screen, remeasure exceptions and estimate tails using Lemma~\ref{lem:screen} and the tail estimates in Appendix~\ref{ap:fine}. This costs $O(N+h\log(\ee/q))$ within budget since $Y/(hq^2)\ge1/q$. Reshuffle all original positions once. At $H'$ use fresh paired readings, mirror references, signs and four residue classes across resolutions. Since $H'\le N$ and $Y\ge H'q$, the reading cost is $O((N+H')/\min(1,H'q))=O(Y/q+Y/(Hq^2))$ as $H'q\ge Y-q>1$ if $H'<H$. Calibrate at $k_+$ with $H/k_+\asymp h/l$ for $O(1+Y/q+Y/(Hq^2))$, sharing positions for the sign comparison. These measurements satisfy \eqref{eq:weak}, so the preceding recovery argument applies with the same fallback.

\subsection{Proof of Lemma~\ref{lem:candidate}}\label{ap:phasecost}
To prove Lemma~\ref{lem:candidate} in Section~\ref{sec:choose}, we show that the budget chosen in Phase I covers both branches of Phase II. We rescale the inputs to handle the full range of tolerances and then recover a single bid plan from the verified scores.

\para{Normalization Before Phase I.} We run the procedure in Section~\ref{sec:alg} on the following rescaled inputs. Multiply both observed totals, both forecasts, $B$ and $u$ by $c_s=1/64$, and use $\delta'=\min(\delta,1/16)$ and $\beta'=\min(\beta,1/8)$. Leave $\eta,\tau$ and the allowed sizes unchanged. The algorithm uses the same bids and returns the same mixture weights in the original units. Scaling preserves the prediction class, ordering of marginal slopes and all three inequalities in \eqref{eq:reliable}. The construction in Appendices~\ref{app:design} and~\ref{app:first} thus only needs $u'\le1/1024$ and the smaller risks. It controls failure even for arbitrary forecasts.

To compare costs, $I'=c_s^2 I$ while $L_\delta$, $D$ and $J_l$ change by at most absolute factors. The two values of $v$ vanish together or are comparable. For $\beta>0$, both $L_\beta$ and its truncation change by bounded factors. Since $\bar L_\beta\ge\log 3$ and $h_+\ge h\ge1$, we have $W\ge1$ and $\psi\le\bar L_\beta$. The double logarithm in $G_0$ stays comparable, as does $\omega$ under constant rescaling of its argument. Thus $G_1,G_2,\Gamma$ and $s_\eta$ are comparable for $\eta>0$, and $s_0=\psi$. For $\beta=0$ both experiments have $s_\eta=n$ and the same zero overrun risk. In \eqref{eq:fj}--\eqref{eq:f3}, $d,a,\rho$ and the search coefficient are unchanged. The powers and the concavity of $\log(1+x)$ give comparable costs, including at $d=0$. This proves the transfer for \eqref{eq:general} and the cap $O((D+n)/I)$.

\para{Precision in the Rescaled Experiment.} For Section~\ref{sec:choose}, choose $K_*\ge\max(32K,1/c_*)$, then the cutoff small enough that $K_*x_g\le\varrho_*$ in Phase II. With $q=[2-\eta+x_g]_0^1$, the budget test gives $\cost(q)\le\signcost(x_g)<n$, so $q>0$ and $a<x_g$. For $\varrho=\max(d,K_*x_g)$, $q\le4\varrho$. Hence \eqref{eq:elastic} gives $\cost(\varrho)\le32\cost(q)\le\signcost(\varrho)/K$. Use Lemma~\ref{lem:response}'s first case if $\varrho=d$, otherwise its second since $a\le c_*\varrho$. The remaining cases use Lemma~\ref{lem:basic} since $\signcost(x_*)\ge s_\eta$ for small errors and $L_\beta\ge n$ or $D\gtrsim n$ forces full learning outside the response range.

\para{Recovery from Weighted Scores.}
Different weights may favor different bid plans. To find one bid plan that meets both constraints without knowing the optimal value, we estimate the value and payment of each response. Because the responses have bounded variation in $w$, we can use the same fresh trials for all responses.

We form the convex hull of the calibrated pairs and the origin. Suppose its support in every direction $(w,-(1-w))$ is at least the score of the true optimum minus $s$. A separating line then shows that the hull contains a point with value at least $V^*-s$ and payment at most $P^*+s$, where $P^*$ is the payment of an optimal bid plan. Indeed, the normal to a separator from this quadrant must have the stated signs. Maximize value in the hull under the two constraints relaxed by $s$ and $(1+\tau)s$. The remaining tolerance pays for estimation and recovery. Along a true curve parameterized by $v+p$, value is concave and payment is convex. An adjacent mixture at the same parameter therefore dominates an arbitrary mixture. We use the check in Appendix~\ref{ap:windowgain} to guard against errors in the estimated curve during conversion.

\begin{proof}[Proof of Lemma~\ref{lem:candidate}]
With this precision, we bound verification cost by $O(\signcost(x_g))$. When sign estimation is used, its cost is at most $\signcost(K_*x_g)\le K_*^2\signcost(x_g)$. The small-error branch costs $O(D+s_\eta)$ by Lemma~\ref{lem:basic}. Since $\signcost(x_g)\le 2\signcost(x_*)$ by Lemma~\ref{lem:budget}, both branches fit the stated cost. We control both risks using the test in Appendix~\ref{ap:search} for small errors and the verification argument in Appendix~\ref{ap:hull} with the recovery procedure above for larger errors.
\end{proof}

\section{Estimation from Aggregate Feedback}\label{app:first}
In Section~\ref{sec:alg}, we use aggregate feedback to estimate individual bid outcomes and check a proposed plan. We first give the measurements used in both Phases II and III. We then analyze the tests near $E=2u$ and the search for higher bids. We combine these estimates in the proofs in Appendix~\ref{app:design}.

\subsection{Estimating Bid Outcomes}\label{ap:panels}
For the comparisons in Section~\ref{sec:panel}, we must recover individual bid outcomes from two panel totals. Subtracting the totals cancels the expected contributions of the platforms common to both panels, but their random fluctuations remain. We use orthogonal measurements to control the resulting errors.

At size $k<n$, we can replace up to $h=h_k$ platforms or change the bids on all $k$ platforms while holding the panel fixed. We call an increase from the first nonzero bid an upgrade. Decoding $N$ orthogonal measurements gives a variance proxy of $O(k/N)$ in every unit direction \citep{hoeffding}.

We sample $k$ platforms without replacement, giving every panel the same probability. We estimate the population mean by the panel average. Sampling without replacement and conditional independence give a variance proxy of $C/k$. Equal disjoint sets of size $s\le h$ admit common padding, giving their contrast with proxy $Ck$. Compare one set to an equally likely $s$-subset of its complement. Multiplying by $(n-s)/n$ and adding $s$ times an independent population estimate recovers its sum with proxy $O(k)$ as $s\le k$. Two such sums implement signs on at most $h$ positions. For weights in $[-1,1]$, include each position independently with probability its absolute weight and its prescribed sign, adding proxy $O(h)$. Subtracting forecasts and dividing by $u$ gives conditional proxy $O(k/u^2)$.

\para{Orthogonal Measurements.} We use blocks of at most $h$ first bids or $k$ upgrades. Assign distinct columns of an order-$N$ Walsh matrix $U$ within each block. Fix requests beforehand, drawing mixtures independently once per platform. For each row use the signed sums above or, for upgrades, swap requested bids and first bids according to the signs on two otherwise identical panels. Conditional on requests, independent row errors $\nu$ have proxy $Ck$. Since $U^\top U=N\,\mathrm{Id}$ on assigned columns, $t^\top U^\top\nu/N$ has proxy $Ck\|t\|^2/N$. Proxies add across blocks and combine across columns by Cauchy--Schwarz.

For the first levels we choose the next power of two above $Ck(n+L_\delta)/(n(u/128)^2)$. A half-net of size at most $5^n$ gives Euclidean error at most $u\sqrt n/128$ per column except with probability $\delta/8$. Clipping decreases the error, so the sum of the larger absolute error $E_i$ at each platform is at most $\eps/64$. The cost is $O(nN/h)$ trials. For upgrades take $k\le N<2k$. This costs at most $2N\lceil n/k\rceil\le8n$ trials per simultaneous step. The independent mixture draws add only bounded noise. For any bounded linear combination $Z_{is}$ of the centered errors at platform $i$ in step $s$, with coefficients known before sampling, we obtain
\begin{equation}\label{eq:joint}
 \E\left[\exp\!\left(\sum_i t_iZ_{is}\right)\mid\mathcal F_{s-1}\right]\le\exp(C\|t\|^2).
\end{equation}

For predictable $t_{is}$, products of $\exp\sum_s(t_{is}Z_{is}-Ct_{is}^2)$ over specified platforms have expectation at most one by \eqref{eq:joint}. Preassign slots with unused coefficients zero. Multiply factors for disjoint successive tests and mix alternatives (including signs) proportionally to their error budgets. On failure the mixture is at least the reciprocal of the total budget. Markov on products thus multiplies the assigned probabilities for specified simultaneous failures without independence.

\para{Calibration.} Lemma~\ref{lem:weighted} handles every direction using one Walsh design per batch by grouping coordinates of comparable size.

\begin{lemma}[Calibration with a common sample]\label{lem:weighted}
Let $X$ be one column of first-bid errors. On a finite ordered set of directions let $0\le a_i(w)\le e_i\le1$ be increasing, with $\overline{e^2}\le R$. For known $|c_i|\le1$, $0<\varrho\le R\le1$ and $Y\ge1$, one can estimate $\overline{c a(w) X}$ simultaneously to error $\varrho$ with failure probability $O(e^{-Y})$ at normalized cost $O(YR/\varrho^2)$. Weights may be fixed by earlier measurements.
\end{lemma}

\begin{proof}
Work in raw units $\theta_i=uX_i$, so $|\theta_i|\le1$. Take $N=\lceil C Y R/(u\varrho)^2\rceil,\quad N'=h\lceil N/h\rceil,\quad d=\lceil h/N\rceil$.
We draw $N'/h$ independent simple random samples of $h$ positions without replacement. Round each $e_i>0$ up to dyadic $\alpha_i<2e_i$. For each occurrence independently draw $U$ with density one on $[0,1]$. Enter $\alpha_i\sgn(c_i)\theta_i$ at the first $w$ with $\alpha_i U\le |c_i|a_i(w)$, giving mean $c_i a_i(w)\theta_i$ at each $w$.

\para{Sampling.} For $B=\sum\alpha_i^2$ over occurrences, Bernstein and the without-replacement comparison \citep{hoeffding} give $\|B\|_j\lesssim N'R+j$ for $j\ge1$. Conditional on positions, symmetrize marks against independent copies. In each copy order by entry, so the exponential maximal inequality bounds the supremum of signed partial sums in $L^j$ by $C\sqrt{j B}$. For conditional means apply the same comparison to the direction vectors with convex function $\|\cdot\|_\infty^j$, insert independent marks by Jensen and repeat. Thus the centered supremum has norm $O(\sqrt{jN'R}+j)$. Markov at $j=\lceil Y\rceil$ gives error $O(\sqrt{YN'R})$ and $B\lesssim N'R$ except with probability $O(e^{-Y})$.

\para{Measurement.} Within each batch and dyadic size $\alpha$, order occurrences by entry (nonentries last). Assign each complete group of $d$ a distinct Walsh column, using a power of two $M\asymp k/d$ at least $k/d$. Include its decoded sum with signs $\sgn(c_i)$ and weight $\alpha$ at the last entry. At $d=1$ grouping is exact. Otherwise $N'=h$ and at most one partial group per size is missing at any direction, costing at most $d\sum_\alpha\alpha/h\le2d/h\lesssim1/N$ on average.

For the weighted decoded noises in order of last entry, every linear combination has directional proxy given by the diagonal weights $C d\alpha^2$ by Walsh orthogonality. Their sum $V$ is at most $C B$. The maximum absolute prefix sum is $O(\sqrt{VY})$ except at probability $O(e^{-Y})$. To see this, divide the cumulative proxy interval into $2^j$ equal bins at level $j$, linking the first prefix of each occupied bin to that of its parent. Bound the at most $2^j$ increments by $C\sqrt{V2^{-j}(Y+j+1)}$ and sum over $j$ starting from the empty prefix.

After division by $N'$ both random errors and the deterministic grouping error fit $u\varrho$ by the choice of $C$. The normalized cost is $O(I N' k/(hd))=O(u^2 N)=O(YR/\varrho^2)$.
\end{proof}

\subsection{Testing Prediction Errors}\label{ap:windowtest}
For the test in Section~\ref{sec:panel}, we need to detect large prediction errors even when opposite errors cancel in a panel total. We give the entries random signs before pooling them and sample blocks in proportion to their sizes. We also use this test to verify a plan in Section~\ref{sec:choose}.

Define $J_s(x)=1+x^2/4-(|x|-s)_+^2/4,\qquad J=J_8$. Both $J_8$ and $J_{20}$ lie between $|x|$ and $1+x^2/4$ and have linear tails. Lemma~\ref{lem:pooled} estimates both functions of the same data with a fixed trial cap.
\begin{lemma}[A finite test of pooled errors]\label{lem:pooled}
For general $h$, partition the platforms into blocks of size between $h/2$ and $h$. Draw $U$ with probability $|U|/n$. For one column $X_i=\xi_i^{(j)}$ set $z_U^2=|U|^{-1}\sum_{i\in U} X_i^2,\quad F_J=\E_U J(z_U)$.
For $0<\varrho\le1$, $1\le t\le3$ and fixed $c>0$, we can distinguish $F_J\le t-c\varrho$ from $F_J\ge t+c\varrho$ with any prescribed constant error probability at deterministic normalized cost $O(\varrho^{-2})$. The same trials handle both columns and both $J_8,J_{20}$. When the mean being estimated is at most six, the absolute error can be made at most any fixed multiple of $\varrho$ with the same guarantee.
\end{lemma}
\begin{proof}
For either $J$, use a smooth cutoff $\chi$ equal to one below one and zero above four. For dyadic $A$ from one through the first power at least $1/u$ put $f_A(v)=J(A\sqrt v)[\chi(v)-\ind_{\{A>1\}}\chi(4v)]/A$. Extend to $v<0$ by zero for $A>1$ and by a bounded extension with Lipschitz derivative for $A=1$. Both the functions and derivative Lipschitz constants are bounded independently of $A$ since $A>40$ uses only linear tails. Telescoping gives $J(z_U)=\sum_A A f_A(z_U^2/A^2)$.

For a sampled block $U$, independently read $\sum_{i\in U}\epsilon_i X_i/(A\sqrt{|U|})$ twice with the same independent fair signs. With $\lceil CA^{-3/2}/I\rceil$ repetitions, Appendix~\ref{ap:panels} gives proxy $O(A^{-1/2})$ at normalized cost $O(A^{-3/2})$ since $A\le2/u$ and $I\le u^2$. In each column the product $W$ has mean $v=z_U^2/A^2$ over signs and noise. The signal has proxy $v$, so $\E[|W-v|^4\mid U]\lesssim(v+A^{-1/2})^4$ by Cauchy--Schwarz.

\para{Coupled Differences.} For a fixed $U$, we generate independent copies of $W$ with fresh signs, and let $\bar W_j$ be the average of the first $2^j$. Use the following telescoping differences (cf.\ \citealp{rhee}), with $\bar W',\bar W''$ the two half averages: $D_0=f_A(W),\quad D_j=f_A(\bar W_j)-\tfrac12(f_A(\bar W')+f_A(\bar W''))\quad(j\ge1)$.
Writing $B_U=\min(1,(1+z_U)/A)$, we claim
\begin{equation*}
 \mathbb E[D_j^2\mid U]\lesssim 2^{-2j}B_U .
\end{equation*}
Indeed $\bar W_j-v$ gains a factor $O(2^{-2j})$ in fourth moment by independence. For $v\le8$, cancellation of the linear term bounds $|D_j|$ by $C|\bar W'-\bar W''|^2$, and $(v+A^{-1/2})^4\lesssim B_U$. At $j=0$ use $|f_A(W)|\lesssim |W|^2$ for $A>1$ and boundedness otherwise. If $v>8$, a nonzero difference requires some mean at most four. The fourth moment bound again suffices since $B_U=1$.

\para{Allocation.} Set $N_A=\lceil KA^{5/4}/\varrho^2\rceil$, $L_A=\lceil\log_2 N_A\rceil$ and $m_j=\lceil N_A2^{-3j/2}\rceil$. Draw $N_A$ independent blocks with replacement. At each $j\le L_A$ extend the first $m_j$ blocks to $2^j$ readings. Sum their level averages of $D_j$ to form $\widehat f_A$. Expectations telescope to $\E f_A(\bar W_{L_A})$, with bias $O(2^{-L_A})$ by the second-moment bound on $D_j$. Since $\E B_U\le(1+F_J)/A$, the $L^2$ triangle inequality bounds the centered norm of $A\widehat f_A$ by $C\sqrt{A(1+F_J)}\sum_j2^{-j}/\sqrt{m_j}\lesssim \varrho\sqrt{(1+F_J)/K}A^{-1/8}$. Cost is $O(A^{-3/2}\sum_j2^jm_j)=O(K\varrho^{-2}A^{-1/4})$. Summing dyadically gives bias $O(\varrho^2/K)$ and variance $O((1+F_J)\varrho^2/K)$ at cost $O(K/\varrho^2)$. Take $K$ large, apply Chebyshev at gap $c\varrho$ for $F_J\le6$ and $F_J/2$ otherwise, and union bound over columns and cutoffs using the same readings.
\end{proof}

\subsection{Weighted Estimates and Rounding}\label{ap:windowgain}
In Section~\ref{sec:choose}, we select a mixture after observing the data. A bound for a weight fixed before sampling need not hold for the selected mixture. We therefore control all weights together, bound the effect of rounding the mixture and show how to update the weight when the estimated value is too low.

\para{Ordered Weights.} For independent centered $U_i$ and deterministic functions $b_i$ of sup norm plus total variation at most $K$,
\begin{equation*}
 \E\sup_w\left|\sum_i b_i(w)U_i\right|
 \le CK\left(\sum_i\E U_i^2\right)^{1/2}.
\end{equation*}
Decompose into a constant and two monotone functions, represent the latter as integrals of threshold indicators and apply the $L^2$ maximal inequality to partial sums in entrance order at each threshold. This includes both one-sided limits.

\para{Rounding.} We first expand the hull point into bid probabilities. With more than $n+2$ positive entries, three independent within-platform transfers admit a nonzero combination preserving both totals. Move to a random endpoint of this feasible line preserving conditional means. Each step deletes an entry and touches at most three platforms. At $n+2$ use two transfers preserving payment, taking the endpoint that does not decrease value. At most one platform now mixes two bids. Lemma~\ref{lem:rounding} controls first-bid errors through both steps.

\begin{lemma}[Rounding a bid plan]\label{lem:rounding}
Condition on the initial table and bid plan. The rule preserves table payment and never decreases table value. For the initial and final activation weights $y,y'$ and any fixed real $e_i,t$, $\E\exp\!\left(t\sum_i e_i(y'_i-y_i)\right) \le\exp\!\left(\tfrac38 t^2\sum_i e_i^2+2|t|\|e\|_\infty\right)$.
\end{lemma}
\begin{proof}
Use $\prod_i(1-z_i+z_i e^{3te_i})^{1/3}$ at current weights $z_i$. Conditional H\"older on the at most three changing factors (pad with ones) makes this a supermartingale during random steps. Hoeffding bounds its initial value by $\exp(t\sum_i e_i y_i+3t^2\sum_i e_i^2/8)$. Jensen bounds its terminal value below by $\exp(t\sum_i e_i y'_i-2|t|\|e\|_\infty)$ since the deterministic step changes at most two activations.
\end{proof}

\para{Updating the Weight.} We use the same update when learning from scratch in Appendix~\ref{ap:search} and verifying a candidate in Appendix~\ref{ap:hull}. If the current table gives too little value, its dual multipliers indicate which direction to examine next.

\begin{lemma}[Updating the score weight]\label{lem:update-weight}
Write $\Phi_w(X)=wV(X)-(1-w)P(X)$, $H(w)=\max_X\Phi_w(X)$ over unconstrained plans and $R_w(X)=H(w)-\Phi_w(X)$. Let $Q_s$ be a polytope of value and payment pairs with support $H_{Q_s}(w)$ in direction $(w,-(1-w))$. For $w_s\in[0,1]$, suppose
\[
 H_{Q_s}(w)\ge\Phi_w(X)-R_{w_s}(X)/4-e_s
 \qquad\text{for every plan } X \text{ and } w\in[0,1].
\]
Maximize value on $Q_s$ subject to $P\le B+\Delta$ and $P-\tau V\le(1+\tau)\Delta$. Suppose the program is feasible with optimum $V_s\le V^*-\Delta$ and optimal dual multipliers $\alpha,\zeta$, respectively. For $w=(1+\tau\zeta)/(1+\alpha+(1+\tau)\zeta)$ and $w_{s+1}=(4w+w_s)/5$, every optimal feasible plan for the original market $X^*$ satisfies
\[
 R_{w_{s+1}}(X^*)\le \frac{R_{w_s}(X^*)/4+e_s-\Delta}{1+1/4}.
\]
\end{lemma}
\begin{proof}
Put $D'=1+\alpha+(1+\tau)\zeta$. By duality and feasibility of $X^*$,
\[
 D'H_{Q_s}(w)=V_s-\alpha B-(D'-1)\Delta\le D'(\Phi_w(X^*)-\Delta).
\]
The support hypothesis therefore gives $\Phi_w(X)+\Phi_{w_s}(X)/4\le\Phi_w(X^*)+H(w_s)/4+e_s-\Delta$ for every $X$. The left side equals $(1+1/4)\Phi_{w_{s+1}}(X)$. Maximizing over $X$ and subtracting $(1+1/4)\Phi_{w_{s+1}}(X^*)$ gives the result.
\end{proof}

\subsection{Estimation Near the Threshold}\label{ap:resid}
To verify a plan in Section~\ref{sec:choose}, we estimate how much of the allowed loss remains after choosing the bids. The loss identity in Lemma~\ref{lem:activation-loss} leaves no slack when the predicted score is zero and the normalized score error is $2$ or $-2$. Away from these values, we can use the slack to cover estimation error.

Here and in Appendices~\ref{ap:fine} and~\ref{ap:weak}, write $q=\varrho$ for the precision and use bars for population means. We normalize trial counts by $I$ and take $Y=L_\delta+L_\beta+O(1)\asymp y$ to cover finitely many $O(e^{-Y})$ events under both risks. We use size $l$ except in the single-bid construction with $k_+>l$ in Appendix~\ref{ap:hull}.

For either column $X=\xi^{(j)}$ set $d_x=||x|-2|$, $H(x)=d_x^2-(d_x-8)_+^2$ and $F_\rho(x)=|x|+\rho H(x)$. Both $F_-=F_{5/32}$ and $F=F_{3/16}$ are convex. For $R(\theta,x)=(\theta+x)_+-\varphi(\theta)(\theta+x)$, $2\sup_\theta R$ equals $|x|+d_x^2/8$ up to $|x|=6$ and $2|x|-4$ thereafter. Hence
\begin{equation*}
 2R(\theta,x)\le |x|+H(x)/8,\quad
 2R(\theta,x)+H(x)/32\le F_-(x),\quad
 F(x)+H(x)/32\le1+x^2/4 .
\end{equation*}
Let $A_0=\overline{H(X)}$. When $Y>hq^2$, we use the procedures here and in Appendix~\ref{ap:fine} to estimate both $\overline{|X|}$ and $A_0$ to error $\alpha(A_0+q)$, for any fixed small $\alpha>0$, without a moment assumption. The cost is
\begin{equation}\label{eq:scalarcost}
 O_\alpha\left(h\log(1+Y/(hq^2))+Y/q+Y/(hq^2)\right).
\end{equation}
Thus the plug-in estimate of $\overline F$ lies between $\overline{F_-}-2\alpha q$ and $1+\overline{X^2}/4+2\alpha q$. Inflating the second estimate gives $A_0\le U^H\le 2A_0+4\alpha q$. For $m\ge2$ we may always use those constructions with $Y$ increased to at least $hq^2$, since $\fr_m(L)\gtrsim L^{-3}$ and $h\log(\ee/q)\lesssim h/(q^2L^3)$ for $L=L(q)$. When $Y>hq$ we assume $hL+Y/q\le c n$ for sufficiently small $c$. Otherwise full learning costs $O(D+\cost(q))$.

\para{Direct Test for One Positive Level.} When $Y\le hq^2$ or $q$ is bounded below, the logarithm or $Y/q$ in \eqref{eq:scalarcost} covers $O(Y/q^2)$. A majority of $O(Y)$ independent capped runs of Lemma~\ref{lem:pooled} at precision $q$ and small fixed separation tests both columns by a binomial tail bound. Concavity of $J(\sqrt{\cdot})$ and the envelope of $J$ give $\overline{J(X)}\le F_J\le1+\overline{X^2}/4$.

\para{Decision.} The acceptance limits for $\overline{F_-}$ or $F_J$ are $2-q/2$ on the branch $\eta\le2-q$ and $2+c_1q$ otherwise. Test each column at the midpoint between its limit and $1+\eta^2/4$ evaluated at the branch's largest allowed $\eta$. Taking $c_*$ and then test errors small relative to $c_1$ ensures passage for the forecast class and these limits for every accepted input on the good events. Pair direct testing with direct calibration.

\para{Noise Reference.} In a Walsh block of order $M$ duplicate each row with the same targets and signs but independent padding, samples and observations. The decoded half-sum $T_i=X_i+\nu_i$ and half-difference $Z_i$ have noise proxy $Cv$ in every unit direction, $v=k/(Mu^2)$, by Appendix~\ref{ap:panels}. Row differences are symmetric, so all $Z_i$ share a symmetric marginal $Z$. For smooth $b$,
\begin{equation}\label{eq:mirror}
 \left|\E b(T_i)-\E b(X_i+Z)\right|
 \le C\|b'''\|_\infty\,uv^2/\sqrt k .
\end{equation}
Indeed, reverse the signs of the centered contributions of the second copy one row at a time. Constant, linear and quadratic Taylor terms agree in expectation, and the third moments sum to $O(M(\sqrt k/(Mu))^3)$.

Each raw row uses $O(k)$ independent seeds of bounded influence. Indeed, independent swaps with a random remaining index generate a partial permutation, and changing one swap moves at most three entries. Use independent $[0,1]$ draws of density one at list positions. For $U=\sum_i g_i(X_i+\nu_i)$ let $V_U$ sum the squared maximal changes under single-seed replacements at the current point. Then
\begin{equation}\label{eq:seeds}
 V_U\le C\left\{\frac{k}{Mu^2}\sum_i |g_i'|^2+
 \frac{k}{M^3u^4}\left(\sum_i\|g_i''\|_\infty\right)^2\right\}.
\end{equation}
Taylor expansion gives \eqref{eq:seeds} by Walsh orthogonality for linear terms and the triangle inequality for remainders. For $W=e^{tU}$, tensorize $\operatorname{Ent}(W)=\E W\log W-\E W\log\E W$ by convexity of $x\log(x/y)$. Bound each conditional entropy by half the conditional mean of $(W-W')(\log W-\log W')$ for independent replacement $W'$. Symmetry and $1-e^{-x}\le x$ for $x\ge0$ give $\operatorname{Ent}(W)\le t^2\E[WV_U]$. For deterministic upper bounds on $V_U$, integrating the derivative of $t^{-1}\log\E W$ gives sub-Gaussian tails.

\para{Calibration Near the Two Extremal Errors.} In the middle confidence range of Lemma~\ref{lem:response}, the two hard errors are $2$ and $-2$. Factoring out $X^2-4$ makes the target of the final projections exact at both errors for every realization of the pilot data. We need just one normalization for the slope.

Suppose $hq^2\le Y\le hq$. Set $r_0=Y/(hq),\quad p=q/r_0,\quad \gamma=K\log(\ee/p),\quad T_0=32/\sqrt{r_0}$.
Then $q\le p\le1$, $hq\ge Y$ and $hq^2/p=Y$. Take $B_0$ independent batches of $h$ distinct positions, each ordered sample equally likely. Set $N=B_0h$ for a large constant $B_0$. Clip the argument of $|x|$ and $|x|+H(x)/4$ at $\pm T_0$ and call either target $f$. Four times the difference recovers the clipped $H$. We have $|f(x)-2|\lesssim T_0$ and $|f(x)-2|^2\lesssim T_0H(x)$. Bernstein's inequality for sampling without replacement \citep{hoeffding} gives error $\alpha'(A_0+q)$ in both sample averages with failure probability $O(e^{-c_{\alpha'}Nq/T_0})$. Here $Nq/T_0\gtrsim B_0Y$, $\alpha'$ may be arbitrarily small and the sampled clipped $H$ sum is at most $CN(A_0+q)$ on the same event.

\para{A Normalized Weight.} The even nonnegative function $b_0(x)=(f(x)-2)/(x^2-4)$ extends smoothly across both roots with $b_0(\pm2)=1/4$. Take a nonnegative even smoothing $b$ equal to $b_0$ within $1/4$ of the roots and satisfying $|b(x)-b_0(x)|\le\alpha_0/(1+x^2),\quad 0\le b(x)\lesssim \min\{1,(1+|x|)^{-1},T_0/(1+x^2)\}$.
Indeed $|b_0'|\lesssim(1+x^2)^{-1}$ off its corners. Convolve at sufficiently small fixed width and interpolate smoothly to the original function near the roots. Derivatives through order three are bounded independently of $T_0$.

Use duplicated singleton columns with $M\asymp\gamma k/u^2$, hence $v\lesssim1/\gamma$. In each batch set $\widehat\mu=\max\{1/8,h^{-1}\textstyle\sum_i b(2+Z_i)\},\quad c_i=b(T_i)/(4\widehat\mu)$.
Our target for the fresh measurements is $2+c_i(X_i^2-4)$. Put $\mu=\E b(2+Z)=1/4+O(\gamma^{-1/2})$. On $|x|\le16$, the function $\E b(x+Z)/(4\mu)$ and its derivative differ from $b$ and its derivative by $O_{\alpha_0}(\gamma^{-1/2})$. The values agree exactly at both roots by symmetry. With $\mu$ in place of $\widehat\mu$, the resulting bias is at most $C\alpha_0(H(x)+q)$ for large $K$. Indeed near either root the two vanishing factors give $O_{\alpha_0}(\gamma^{-1/2}d_x^2)$, away from them $H$ is bounded below, and \eqref{eq:mirror} costs $O_{\alpha_0}(u d_x/(\gamma^2\sqrt k))$ with $1/k\le q$.

For fixed weights $a_i$, \eqref{eq:seeds} gives proxy $C_{\alpha_0}\sum a_i^2/\gamma$ for sums of $a_i b(T_i)$ or $a_i b(2+Z_i)$, using $h\le k$ for the second derivative term. Thus $|\widehat\mu-\mu|\le\alpha_0\sqrt q$ in all batches except with probability $O(e^{-2Y})$. Take $a_i=(X_i^2-4)\ind_{\{|X_i|\le16\}}$. Their total square sum is $O(N(A_0+q))$, so both the fluctuation and the substitution of $\widehat\mu$ cost at most $C\alpha_0 N(A_0+q)$ at the same confidence by Cauchy--Schwarz and $Nq\ge Y$.

The $m_*$ larger entries have $\sum_{|X_i|>16}\min(|X_i|,T_0)\lesssim N(A_0+q)$ and $\sum_{|X_i|>16}\nu_i^2\lesssim(m_*+Y)/\gamma$ by a sphere net. For these entries, $|X_i^2-4|\,|b(T_i)-b_0(X_i)|\lesssim \alpha_0+|\nu_i|+\nu_i^2$.
Use the derivative bound when $|\nu_i|\le|X_i|/2$ and boundedness otherwise. Thus these entries obey the same total error bound. Take $\alpha_0$ small and then $K$ large.

\para{Reading the Weighted Polynomial.} Write $\varsigma_i=\sgn T_i$. A wrong sign near a root requires $|\nu_i|\ge1$. For any specified $D$ positions this costs at most $2^De^{-c\gamma D}$ by the directional proxy. Thus at most $O(Np)$ such errors occur at the required confidence since $Np\ge Y$. Elsewhere use the clipped $H$ and the large-entry bound just proved. For any fixed number of batches, with the same constants, this gives
\begin{equation*}
 S_1=\sum_i c_i(X_i-2\varsigma_i)^2\lesssim N(A_0+q+p).
\end{equation*}
The correction to the constant two in each batch sums to $S_1+4L_1$, since $X_i^2-4=(X_i-2\varsigma_i)^2+4(\varsigma_iX_i-2)$. Here $L_1=\sum_i c_i(\varsigma_iX_i-2)$ and ties use $\varsigma_i=1$. After rescaling the bounded $c_i$ to $[0,1]$, read projections of $\sqrt{c_i}(X_i-2\varsigma_i)$ by Appendix~\ref{ap:panels}, using $\lceil C_2 k/(u^2hp)\rceil$ rows per projection for noise proxy $O(hp/C_2)$. The direction $\varsigma_i\sqrt{c_i}$ reads $L_1$ to error $\alpha'hq$ since $hq^2/p=Y$.

For $S_1$ draw $\lceil C_1hp\rceil$ fresh fair-sign projections and multiply two independent readings of each. The product has mean $S_1$ and sub-exponential scale $O(S_1+hp)$ by the sign bound and $2|ab|\le a^2+b^2$. The bound on $S_1$ gives an exponent at least $c_{\alpha',B_0} C_1 hp(A_0+q)^2/(A_0+q+p)^2\gtrsim c_{\alpha',B_0} C_1 Y$ for error $\alpha'h(A_0+q)$. The extra cost is $O(h)$ as $1\le hp\le k$. The shared tail procedure in Appendix~\ref{ap:fine} completes the estimates.

\subsection{Screening Large Errors}\label{ap:fine}
To verify the plan in Section~\ref{sec:choose} at high confidence, we screen for large errors before measuring the remaining sums. When $Y\ge hq$, measuring every position precisely could inflate the $Y/q$ term in Lemma~\ref{lem:response} by a logarithmic factor. We avoid this cost by screening with cumulative averages and recovering the remaining sums modulo four.

We need to detect almost all large deviations without knowing how many there are. We also need a deterministic bound on the work spent on positions that we discard.

\begin{lemma}[Screening exceptional positions]\label{lem:screen}
Let $X_i$ denote a normalized residual measured by the Walsh design in Appendix~\ref{ap:panels}. Take $N$ positions in $b_*$ segments without repetition within each segment. Let $d$ be nonnegative and $1$-Lipschitz, $1\le T\le1/u$, $a_*>0$ fixed, $1\le M_0\le N$. Define $K_*=\#\{d(X_i)\ge a_*T/4\}$ and $M_*=K_*+M_0$, unknown to the procedure. For $\epsilon',C'>0$, we can select a set $S$ and obtain estimates $\widetilde X_i$ of $X_i$ on $S$ with the following guarantees. The error and size bounds hold except with probability at most $Ce^{-C'M_0}$, and the normalized cost bound holds on every path.
\begin{align}
 |S|&\lesssim M_*,\qquad
 \#\{i\notin S:d(X_i)\ge a_* T\}\le\epsilon'M_*,
 &\sum_{i\in S}|\widetilde X_i-X_i|&\le\epsilon'M_*T,\label{eq:screen}\\
 z&\lesssim_{a_*,C'}(1+1/\epsilon')^2
 [N+h b_*\log(\ee N/M_0)]/T^2 .\nonumber
\end{align}
\end{lemma}
\begin{proof}
Set $K=C_{a_*,C'}(1+1/\epsilon')^2$ with a sufficiently large constant. Starting with all positions, at step $j\ge1$ measure the survivors in Walsh batches of at most $h$ within each segment with directional proxy $T^2/K$. Discard a position if $d$ of its cumulative mean is less than $a_*T/2$. Put $D_j=\lceil N2^{-j}\rceil$. Stop when the survivor count exceeds $2D_j$ or $D_j\le 2M_0$. Remeasure the final set $S$ independently at the same precision.

The total active population measured is $O(N)$ plus one partial batch per segment per step. For specified $D$ truly large positions discarded at times $j_i$, apply conditional directional moment bounds to the sum of their errors through the specified times, assigning zero after removal. Summing over signs gives probability at most $2^D\exp(-cKa_*^2\sum j_i)$. Sum first over the times, then over $\binom{K_*}{D}$ choices with $D=\lceil\epsilon'M_*\rceil$. For $D_j$ specified positions with $d<a_*T/4$ to survive until $j$ costs at most $2^{D_j}e^{-cKa_*^2jD_j}$. There are at most $\exp(CjD_j)$ choices. Sum over $j$ using $D_j\gtrsim M_0$ until the last step. Thus there are at most $K_*+D_j$ survivors at each step, giving the size bound at either stopping rule. A sphere net for the final independent reading and Cauchy's inequality give the last error bound.
\end{proof}

\para{Two Moments from One Set of Signs.} Clip $X$ at $\pm32$ to get $X^c$. Write $A_c=\overline{H(X^c)}$ and $\Delta=A_c+q$. Draw $N=\lceil C_0Y/q\rceil$ distinct positions, each ordered sample equally likely. Our size assumption permits $h\le N\le n$. The ideal clipped averages have error at most $\alpha'\Delta$ and $\sum(|X_i^c|-2)^2\le C_2N\Delta$ by Bernstein. Apply \eqref{eq:screen} to $d_x$, $T=1$, $M_0=\lceil Nq\rceil$ and a small fixed $a_*=a$. Then $M_*\lesssim_a N\Delta$. Evaluate the two clipped targets on $S$ from the fresh measurements. By choosing $\epsilon'$ small, both the total error there and the number of missed positions with $d_x>a$ are below any prescribed small multiple of $N\Delta$. Call the latter positions exceptions. For analysis set $\varsigma_i=\sgn X_i,\quad D_i^0=(X_i-2\varsigma_i)\ind_{\{i\notin S,\,d_{X_i}\le a\}}$.
Their square sum is at most $C_2N\Delta$. The clipped targets have bounded contributions on the exceptions.

Use one frequency $t=\pi/4$. With $\zeta=\min(1,hq)$ take the two copies in \eqref{eq:mirror} on batches $B$ of size $h$ except possibly the last, with $M\asymp Kk/(u^2\zeta)$ rows. Write $a_B=\E\cos(tZ)\ge3/4$ and $\widehat a_B=\max\{1/2,|B|^{-1}\sum_{i\in B}\cos(tZ_i)\}$. By \eqref{eq:seeds} the untruncated average has proxy $C\zeta/(K|B|)$. Exponential moments of the squared errors over independent batches give $\sum_B |B|(\widehat a_B-a_B)^2\le C(\zeta/K)(Y+N/h)\le CNq/K$
except with probability $O(e^{-2Y})$. Set $w_i=0$ on $S$. Elsewhere draw independent signs conditional on the readings, of means $\sin(tT_i)/(2\widehat a_B)$. For analysis put $d_i=w_iD_i^0,\quad b=N^{-1}\sum_i d_i,\quad n_2=N^{-1}\sum_i d_i^2$.
These signs encode both moments. With the stated confidence,
\begin{equation*}
 \left|2b-N^{-1}\sum_i \varsigma_iD_i^0\right|\le C\alpha'\Delta,\qquad
 n_2=N^{-1}\sum_i(D_i^0)^2 .
\end{equation*}
The second identity holds since $w_i^2=1$ whenever $D_i^0\ne0$. For the first, replacing $\widehat a_B$ by $a_B$ costs $O(\sqrt{q\Delta/K})$ by Cauchy--Schwarz. Symmetry gives $\E\sin(t(X_i+Z))=a_B\sin(tX_i)$, and \eqref{eq:mirror} costs $O(u\zeta^2/(K^2\sqrt k))=O(K^{-2}\sqrt q)$ per sine since $\zeta^4\le hq$. The fluctuation of the weighted sum has proxy $C\sum_i(D_i^0)^2$ by \eqref{eq:seeds} and the conditional sign bound. Finally $\sin(tX_i)=\varsigma_i\cos(tD_i^0)$ on nonzero residuals, giving Taylor error at most $Ca\sum_i(D_i^0)^2$. Take $a$ small and the sampling constants large. Up to the exceptions, the contributions outside $S$ to the two clipped means are $2|S^c|/N+2b$ and $n_2$.

\para{Disjoint Groups at All Resolutions.} Group means estimate $b$. Their variance recovers $n_2-b^2$. Choose small $\gamma_0>0$. Let $G$ be the largest power of two at most $\max(1,\min(h,\gamma_0/q))$. For $g=1,2,4,\ldots,G$ set
\[
 r_g=\begin{cases}\gamma_0/g,&g<G,\\q,&g=G,\end{cases}
 \qquad p_g=Y+1+\log(G/g),\qquad
 N_g=g\left\lceil C_3p_g/(gr_g)\right\rceil .
\]
Since $\sum_{g<G}g(1+\log(G/g))=O(G)$, $\sum_gN_g=O_{\gamma_0,C_3}(Y/q)\le N/2$ by choosing $C_0$ last. After fixing the signs, draw one permutation of the $N$ positions, each with probability $1/N!$. Assign disjoint segments of sizes $N_g$ and partition each into groups $J$ of size $g$.

Measure $\sum_{i\in J} w_iX_i$ with a Walsh column for each group. Pack whole groups of any sizes together in batches of at most $h$ positions. Consecutive full batches together use more than $h$ positions, giving $O(1+N/h)$ batches. Each uses the same order $M\asymp Kk/(u^2\zeta)$. Thus the group noises $\nu_J$ have directional proxy $C\zeta/K$ per squared unit of length. This is an arbitrarily small multiple of $gr_g$ since $gr_g\gtrsim_{\gamma_0}\zeta$. The reference and group measurements together cost $O((N+h)/\zeta)=O(Y/q+Y/(hq^2))$, in addition to the screening cost $O(N+h\log(\ee/q))$.

\para{Decoding the Group Sums.} Subtract $2\#\{i\in J:w_i\ne0\}$ from each reading. Among representatives modulo four choose $U_J$ closest to $g\widehat b_{\rm prev}$, using zero as the first center. Indeed $2w_i \varsigma_i\equiv2\bmod 4$ on nonzero signs. Put $\widehat b_g=N_g^{-1}\sum_J U_J,\quad \widehat n_{2,g}=\widehat b_g^2+ \frac{N-1}{N-g}\frac1{N_g}\sum_J(U_J-g\widehat b_g)^2 .$ Use the two moment formulas for $b,n_2$ and the estimates on $S$ to form the two clipped estimates. Stop at the first $g$ with the resulting $\widehat A_g\ge r_g$ or at $G$. Only decoding depends on earlier resolutions.

We prove simultaneous bounds over deterministic scales satisfying $g=1$ or $g\Delta\le6\gamma_0$. Condition on screening and the signs, leaving the entire permutation random. Write $\tau_g=\Delta+r_g$, $L_g=N_g/g$, $Y_J=\sum_{i\in J}(d_i-b)$ and $\sigma_d^2=n_2-b^2$. Sampling without replacement gives $\E Y_J=0,\quad \E Y_J^2=g\frac{N-g}{N-1}\sigma_d^2,\quad \E Y_J^4\le C g\sigma_d^2(a^2+g\sigma_d^2)$.
The second moment explains the finite population correction. For the fourth, compare to sampling with replacement by convexity and expand the independent sum. At $g=1$ use $4a^2\sigma_d^2$ directly. As $\sigma_d^2\lesssim\Delta$, the fourth moment is an arbitrarily small multiple of $g\Delta$ for small $a,\gamma_0$.

For fixed bounded Lipschitz $P$, the sum $\sum_J P(Y_J)$ deviates from its mean by more than $\epsilon N_g\tau_g$ with probability at most $2e^{-c_\epsilon N_g\tau_g}$. Reveal the segment in order. Couple two choices $i,i'$ at a step by swapping their locations in the remaining permutation. At most two groups change, so the conditional means differ by at most $2\operatorname{Lip}(P)|d_i-d_{i'}|$. The remaining second moment is at most $2n_2$ since $N_g\le N/2$. The exposure martingale thus has bounded increments and conditional variance sum $O(N_g\Delta)$. The martingale Bernstein bound gives the claim.

Use $P(y)=[y]_{[-1/2,1/2]}$, its square, and $\min(1,16y^4)$. The errors of the first two relative to $y,y^2$, and the third function itself, are bounded by $Cy^4$. Hence the first two sums differ from zero and $L_g\E Y_J^2$ by at most $O(\epsilon N_g\tau_g)$, and only $O(\epsilon N_g\tau_g)$ groups have $|Y_J|>1/2$. The same count covers groups meeting exceptions by the hypergeometric upper tail. A sphere net and the all-ones direction give $\sum_J\nu_J^2\le\epsilon^2 N_g\tau_g,\quad \left|\sum_J\nu_J\right|\le\epsilon N_g\tau_g$.
Here $N_gr_g\ge C_3p_g$, $gr_g\le1$ and the noise proxy can be made arbitrarily small relative to $gr_g$. Taking a union over the eligible scales costs $O(e^{-Y})$, with no conditioning on the earlier segments.

Whenever $|g(\widehat b_{\rm prev}-b)|\le1/4$, $W_J=U_J-gb$ satisfies $|W_J|\le9/4$. On groups without exceptions and with $|Y_J|,|\nu_J|\le1/2$ we have $W_J=Y_J+\nu_J$. On the other $O(\epsilon N_g\tau_g)$ groups both $W_J$ and $P(Y_J)$ are bounded. Cauchy--Schwarz controls the omitted noise and the cross term using $\sum_J P(Y_J)^2=O(N_g\tau_g)$. Thus $\left|\sum_J W_J\right|+ \left|\sum_J W_J^2-L_g\E Y_J^2\right|\lesssim\epsilon N_g\tau_g$.
Centering at $g\widehat b_g$ subtracts $g(\widehat b_g-b)^2=O(\epsilon^2\tau_g)$ from the second sum divided by $N_g$, since $g\tau_g$ is bounded. The correction factor is at most two, so the two moment errors are $O(\epsilon\tau_g)$.

At $g=1$ the initial center zero is valid since $|b|\le a$. This is the only scale if $h=1$ or $q\ge\gamma_0$, and the variance correction is then one. If the procedure continues, $\widehat A_g<r_g$ and error at most $(\Delta+r_g)/20$ imply $A_c\le2r_g$ since $q\le r_g$. Then $2g\Delta\le6\gamma_0$ and the next center is within $1/4$. At a stop $r_g\le2\Delta$, including $r_G=q$. This proves the desired accuracy with any prescribed constant multiplying $\Delta$.

\para{One Tail Procedure for Both Confidence Ranges.} Start at $T_b=32/\sqrt{r_0}$ in the middle confidence range of Appendix~\ref{ap:resid} and $T_b=32$ in the present range. For $T=T_b2^j\le1/u$ put $W_T(x)=\min(T,(|x|-T)_+)$. The parts lost to clipping are $\sum_T W_T$ for absolute value and $16\sum_T W_T$ for $H$. If the breakpoint of $H$ is increased as in Appendix~\ref{ap:hull}, increase the base $32$ accordingly and use the new tail slope.

Take $N_T=\lceil C Y T^{3/2}/q\rceil$ positions, using full population passes followed by a sample without replacement for the remainder, each subset of that size equally likely. Since $W_T^2\lesssim TH$, Bernstein bounds the error of the ideal mean by $\alpha'(A_0+q)/(j+1)^2$ and the count above $T/4$ by $C'N_T(A_0+q)/T$, with exponent $\gtrsim C Y\sqrt T/(j+1)^4$ up to constants depending on $\alpha'$. Apply \eqref{eq:screen} with $d(x)=|x|$, $a_*=1$, $M_0=\lceil N_Tq/T\rceil$ and $\epsilon'=c\alpha'/(j+1)^2$. Estimate $W_T$ on $S$ only. Missed terms cost at most $T$ each and included terms are Lipschitz. Both types of errors are summable, as are the failure probabilities for large $C$. The cost is at most $C\sum_{j\ge0:T_b2^j\le1/u}\frac{(j+1)^4}{T^2} [N_T+h(1+N_T/n)\log(\ee T/q)]$.
At high confidence $h\log(\ee/q)\lesssim n$, giving $O(Y/q+h\log(\ee/q))$. In the middle range use $h\le n$ to get $O\!\left(\left(\frac h{T_b^2}+\frac Y{q\sqrt{T_b}}\right)\log(\ee T_b/q)\right) \lesssim h r_0\log(\ee/q)\lesssim h\log(\ee/p)$ since $p=q/r_0$ and $r_0\log(1/r_0)\le1$. This proves \eqref{eq:scalarcost} in both ranges.

\para{One Comparison of the Two Columns.} For menus let $D_{12}$ be the fraction of opposite signs, using a fixed sign at zero. We need a conservative estimate
\begin{equation}\label{eq:differ}
 D_{12}\le U_{12}\le C(D_{12}+q+\overline H_1+\overline H_2),
 \qquad \overline H_j=\overline{H(\xi^{(j)})} .
\end{equation}
Draw $N=\lceil C Y/q\rceil$ distinct positions, possible since $nq^2\ge K\cost(q)$ in the menu case. Screen $X_i=\xi_i^{(1)}-\xi_i^{(2)}$ once by Lemma~\ref{lem:screen} with $d(x)=|x|$, $a_*=T=1$ and $M_0=\lceil C Y\rceil$. The sum of the two reported totals after centering measures this difference because the payment residual has reversed sign. Let $v$ count positions in $S$ with $|\widetilde X_i|>2$, divided by $N$.

A position is exceptional if either magnitude is farther than $1/16$ from two. Its population frequency is $O(\overline H_1+\overline H_2)$. On regular positions disagreement gives distance above three and agreement gives at most $1/8$. Hence $K_*/N$ is bounded by the sampled disagreement and exceptional fractions together. With error probability $O(e^{-2Y})$, Bernstein bounds the first fraction within $D_{12}/4+C' q$ of $D_{12}$ and the second by $C'(\overline H_1+\overline H_2+q)$. Missed regular disagreements and erroneous classifications on $S$ number at most $2\epsilon'M_*$ by \eqref{eq:screen}. Taking $\epsilon'$ small gives $|v-D_{12}|\le D_{12}/2+C''(q+\overline H_1+\overline H_2)$.
Thus $U_{12}=\min\{1,2v+2C''(q+U_1^H+U_2^H)\}$ satisfies \eqref{eq:differ}. The cost $O(Y/q+hL(q))$ fits the menu allowance.

\subsection{Estimating Error Signs}\label{ap:weak}
In Section~\ref{sec:choose}, we favor platforms that outperform their predictions. Near the threshold, we need only a small gain from this preference. Clipping each platform's estimate separately can introduce a bias larger than this gain. On acceptance, the test gives $\overline{|X|}\le3$ for either normalized error column $X$. We construct bounded estimates whose correlation with the errors suffices for Lemma~\ref{lem:response}.

For $a\in\{1,2\}$ write $X=\xi^{(a)}$, $\tilde X=[X]_{[-8,8]}$ and $A_i=(w\hat v_i-(1-w)\hat p_i)/u$, $f_i=(1-|A_i|)_+$.

\begin{lemma}[Weak preference from aggregate feedback]\label{lem:weak-preference}
Under the conditions of the second case of Lemma~\ref{lem:response}, suppose $\overline{|X|}\le3$. At normalized cost $O(\signcost(q)+\cost(q))$ we can construct $|Z_i^a|\le1$ such that, except with probability $O(e^{-Y})$, both families $b_i=f_i A_i$ and $b_i=f_i\tilde\xi_i^{(j)}$ satisfy
\begin{equation}\label{eq:weak}
 |\overline{b(Z^a-\gamma q\tilde X)}|\le\gamma q(\alpha+C\overline H_a)
\end{equation}
for all $w\in[0,1]$ and $j\in\{1,2\}$, where $\alpha$ is arbitrarily small and $\gamma>0$ fixed. In the direct test replace $\overline H_a$ by $\overline{J(X)-|X|}$.
\end{lemma}
\begin{proof}
Both quantities control the absolute tail above eight. Each family has bounded variation per coordinate. Split at increments $c\alpha\gamma q$ of the average variation, including both sides of jumps. This gives $O(1/q)$ test points and bounds the interpolation error deterministically. We have $nq^2\gg Y+\log(\ee/q)$ since $\signcost(q)\ge K\cost(q)$ and
$(1+1/(h_+q))/(q+v)\gtrsim1/\sqrt q$.

\para{A Stopped Sum with Different Panel Sizes.} We need independent update vectors $U$, conditional on pilot measurements. One update uses a constant number of trials. For all $|c_i|\le1$, $p\ge1$, the required bounds are
\begin{equation}\label{eq:probe}
 \E U_i=(h_+/n)u\rho_i,\quad \overline{|\rho-X+\mu|}\le\alpha',\quad
 |U_i|\lesssim k_+(q+v)/u,\quad \|c^\top U\|_p\lesssim p\sqrt{h_+k_+},\quad
 \big\|\,\|U\|^2\,\big\|_p\lesssim ph_+k_+ .
\end{equation}
Here $\mu=0$ or $\overline X$, $|\widehat\mu-\mu|\le\alpha'$ and $|\widehat\mu|\le4$ on the pilot event. We can prescribe $\alpha'>0$ arbitrarily small. Take $L'=\lceil nk_+q(q+v)/(h_+u^2)\rceil,\quad N=L'h_+/n,\quad H_0=Nu/(2\gamma q).$ For $L'$ steps add $U_i$ to $S_i$ until $|S_i|\ge H_0$, freezing that coordinate without changing the sampling schedule. Set $Z_i=S_i/(2H_0)+\gamma q\widehat\mu$. Since $H_0\ge k_+(q+v)/(2\gamma u)$, small $\gamma$ bounds the overshoot by $H_0/2$, so $|Z_i|\le1$. These trials cost $O(\signcost(q))$ since $h_+/k_+\asymp h_l/l$.

\para{Ordinary Panels.} Let $J_0=\min(k_+,\log(\ee k_+/(h_+u)))$. When $u\sqrt{J_0/k_+}\le C_0(q+v)$, draw $h_+$ distinct positions at random and measure a signed raw residual sum $W$ by Appendix~\ref{ap:panels} with independent fair signs $\epsilon_a$. Clip it at $\pm C_1\sqrt{k_+J_0}$ to get $R$ and assign $U_{i_a}=\epsilon_a R$, zero elsewhere. Given positions, $\E\epsilon_a W=uX_{i_a}$ and $W$ has proxy $O(k_+)$. By sign orthogonality $\sum_a(\E\epsilon_a R-uX_{i_a})^2\le\E(W-R)^2\le(\alpha')^2h_+u^2$ for large $C_1$, using the deterministic bound if $J_0=k_+$. Averaging gives \eqref{eq:probe} with $\mu=\widehat\mu=0$. The moment bounds follow by Cauchy--Schwarz with the signed sum of coefficients. This covers $k_+\ge n/2$, since then $v=0$, $nq^3\gtrsim1$ and $u\sqrt{\log(\ee k_+/u)/k_+}\lesssim {k_+}^{-1/3}$.

\para{Small Panels and Low Exposure.} Otherwise $h_+=k_+<n/2$, $J_0=\min(k_+,\log(\ee/u))$. As $v\ge u/\sqrt{k_+}$, increasing $C_0$ makes $J_0$ large and $u$ small. From $\signcost(q)\gtrsim Y/(k_+q^2)$ and $q+v\lesssim u\sqrt{J_0/k_+}$ we obtain $k_+/n\lesssim u^4J_0^2/Y,\quad \cost(q)/u^2\gtrsim Y/(u^4J_0).$ For a trial size $k\in[l,k_+]$, sample $2k$ distinct positions in random order, paired as $(i_a,i'_a)$. Fair signs $\epsilon_a$ choose one member per pair, then the complementary panel is tested. Subtract the two forecast-adjusted totals, reversing payment signs. This observes $W_k=\sum_{a\le k}\epsilon_a(D_{i_a}-D_{i'_a})$, where $|D_i|\le1$ is a fresh residual of mean $uX_i$. Only the sum is needed.

Choose $J=\min(l,\lceil C_2\log(\ee/u)/\log(\ee l)\rceil)$ and $M=\max(\sqrt{k_+},\sqrt{lJ})$. Thus $J\asymp J_l$ and $uM/k_+\asymp v$. Use nodes $x_j=j-1/2$ for $1\le j\le J$ and two extra nodes $1/8,1/4$. Put $d_j=j$ for the original nodes and one for both extra nodes. With a small absolute $a_*$ set $t_j=a_*x_j/M,\quad c_j=\prod_{i\ne j}\frac{x_i^2}{x_i^2-x_j^2},\quad F(w)=\sum_j c_j\sin(t_jw)/t_j .$ The original absolute coefficients equal $2\prod_{i=1}^J(i-1/2)^2/[(j-1/2)(J-j)!(J+j-1)!]$. The ratio of successive coefficients is $(j-1/2)(J-j)/[(j+1/2)(J+j)]$. Each added node gives another factor $O(j^{-2})$ and its own weight is bounded since $\sum j^{-2}<\infty$. Hence $|c_j|\le C d_j^{-5}\exp(-c d_j^2/J)$. Interpolation at zero on the squared nodes cancels the nonlinear odd terms through degree $2J+3$. Taylor's bound and $(2J+5)!\ge ((2J+5)/\ee)^{2J+5}$ give $|w-F(w)|\le C|w|(C'a_*|w|/M)^{2J+4}.$ For $J<l$ the error on $[-2,2]$ is $O(u^2)$ by taking $C_2$ large and $a_*$ small. For $J=l$, $M\ge l$ and $k_+\le M^2$, so $(k_+/l)\sup_{|w|\le2l}|w-F(w)|\lesssim M^2(2C'a_*l/M)^{2l+4}\lesssim1$. In this case we measure the remainder as well.

\para{Choosing a Size for Each Frequency.} Sample node $j$ with probability $p_j$ proportional to $d_j^{-2}$, reserving half the probability for the remainder if $J=l$. Use $k_j=\max(l,\lceil k_+/d_j^2\rceil)$. Then $k_+/k_j\le d_j^2$ and $k_jt_j^2\lesssim a_*^2(1+d_j^2/J)$. Write $\phi(t)=\E\cos(t(D-D'))$ for independent residuals at two independently drawn population indices. With $T_0=1$ for $J<l$ and $T_0=l$ otherwise, use $\gamma_j=(\phi(t_j)^{k_j})^{T_0/k_j-1}.$ Since $\phi(t_j)\ge e^{-Ct_j^2}$, the bases are at least $\exp[-C a_*^2(1+d_j^2/J)]\gtrsim u^{1/8}$ by decreasing $a_*$ after choosing $C_2$.

For sampling without replacement the following two estimates replace independence:
\[
 |\E\cos(tW_k)-\phi(t)^k|\lesssim k^2t^2/n,\qquad
 |\E[\epsilon_1\sin(tW_k)/t\mid i_1=i]-\phi(t)^{k-1}\E[\sin(t(D_i-D'))/t]|\lesssim(1+k^2t^2)/n.
\]
Average the signs first, obtaining a product of cosines, with one factor replaced by a sine divided by $t$ in the second estimate. Generate indices with replacement and redraw each collision from unused indices. There are $O(k^2/n)$ expected replacements. Each changed cosine costs $O(t^2)$, and the first partner changes with probability at most $1/n$. These bounds are $O(u^4\log^3(\ee/u))$ at the chosen sizes because $k_j^2t_j^2\lesssim k_+(1+J)$. They hold also at $k=l$.

Use $C(Y+\log(2J))/u^3$ independent measurements per node to estimate the cosine expectation. Clip to half the displayed lower bound and one before taking the power. Hoeffding's bound and the derivative bound $O(u^{-1/4})$ give simultaneously $|\widehat\gamma_j-\gamma_j|\lesssim u^{5/4}$ and $\widehat\gamma_j\le 2\exp[C a_*^2(1+d_j^2/J)]$ except with probability $O(e^{-Y})$. The pilot cost fits $O(Y/(u^4J_0))$ since $J\lesssim\log(\ee/u)$. Estimate $\mu=\overline X$ independently by size-$k_+$ totals at cost $O(1+Y/(k_+u^2))$ in trials.

At a sampled node assign only to each first member the increment $U_{i_a}=\epsilon_a \frac{k_+}{p_jk_j}c_j\widehat\gamma_j \frac{\sin(t_j W_{k_j})}{t_j}.$ On the remainder draw use $2\epsilon_a(k_+/l)(W_l-F(W_l))$ at size $l$. With replacement and exact calibration the node contributions to the mean, divided by $k_+/n$, sum to
$\sum_j c_j\phi(t_j)^{T_0-1}\E[\sin(t_j(D_i-D'))/t_j]$.
When $J<l$ this equals $\E F(D_i-D')$. When $J=l$ it equals the conditional signed mean of $F(W_l)$, so the remainder restores the exact linear mean $u(X_i-\mu)$. The actual drift error in these units is $O(u^{5/4}+u^4\log^3(\ee/u)+u^2)=o(u)$ by the two sampling estimates. Indeed $(k_+/(p_jk_j))|c_j|\widehat\gamma_j\lesssim d_j^{-1}\exp(-c d_j^2/(2J))$. Thus each node increment is bounded by $C\min(M,|W_{k_j}|)$ and the remainder is bounded. Given positions, $\|W_k\|_p\lesssim\sqrt{kp}$ by the fair signs. Multiplying by a signed coefficient sum gives projection norm at most $Cpk$ and the squared norm has $p$-norm at most $Cpk^2$. This proves \eqref{eq:probe}.

\para{Controlling Stopped Positions.} For predictable $|a_i|\le1$ let $\Delta S$ be the vector of updates with frozen entries set to zero. Conditional on the past, \eqref{eq:probe} with the active mask gives $\|a^\top\Delta S\|_p\lesssim p\sqrt{h_+k_+},\quad \big\|\,\|\Delta S\|^2\,\big\|_p\lesssim ph_+k_+$ for $p\ge1$.
Thus $\sum_{\rm steps}\|\Delta S\|^2=O(nNk_+)$ except at probability $e^{-\Omega(L')}$. For the centered sum of $a^\top\Delta S$, conditional Bernstein at any fixed small multiple of $nNu$ gives exponent at least a constant times $\min\left\{\frac{(nNu)^2}{L'h_+k_+},\frac{nNu}{\sqrt{h_+k_+}}\right\} \gtrsim nq^2$
since $N\ge k_+q^2/u^2$ and $h_+\le k_+$.

First use $a_i=S_i/H_0$ on active entries and zero elsewhere. Absolute conditional drifts sum to $O(nNu)$ by \eqref{eq:probe} and $\overline{|X|}\le3$. Expanding the squared norm gives $\sum_i S_i^2\lesssim nNk_++H_0nNu$, so the frozen fraction is $O(\gamma^2+\gamma q)$. Now use the desired rescaled weights. Without freezing, the cumulative predictable drift at $i$ would be $Nu\rho_i$. In these units the average loss from freezing is at most $(8+|\mu|)O(\gamma^2+\gamma q)+\overline{(|X|-8)_+}+\alpha'$.
Choose $\gamma,\alpha'$ small. Divide the sum by $2nH_0$, restore the estimated mean and charge the tail to the slack in \eqref{eq:weak}. The same probability bound covers the whole direction grid.
\end{proof}

\subsection{Searching Higher Bids}\label{ap:batch}
For the higher bids in Section~\ref{sec:choose}, we need to locate profitable bid increases for many weights on value and payment. A separate search for each weight would repeat the same comparisons. We first show how to locate a bid using noisy comparisons, then change coordinates so that one set of measurements serves all weights.

\para{Locating a Bid.} We use Lemma~\ref{lem:bracket} both in the search from scratch in Appendix~\ref{ap:search} and to control simultaneous failures in Appendix~\ref{ap:combine}.

\begin{lemma}[Noisy bracketing]\label{lem:bracket}
Let $A_1,\ldots,A_b$ have prefix sublevel sets at every height in $[t-s,t+s]$, with sentinels $A_0=-\infty,A_{b+1}=+\infty$. For $T\ge C\log(1+b)$, a search using $O(T)$ noisy comparisons returns adjacent indices $(j,j+1)$ with $A_j\le t+s,\quad A_{j+1}\ge t-s$.
With fresh centered sub-Gaussian errors of proxy at most $c s^2$, the failure probability is at most $e^{-K T}$. We may specify any fixed $K$ by decreasing $c$. For simultaneous searches with the same directional proxy after division by their respective $s$, as in \eqref{eq:joint}, failure on $p$ specified platforms has probability at most $e^{-K T p}$. The cost cap holds for every input.
\end{lemma}

\begin{proof}
We walk for $T$ visits on a balanced cut tree with length-$T$ leaf chains. Check both boundaries, backtrack on inconsistency and otherwise follow the split or chain. Sort all queried indices with repetitions. Independently validate every $\max(1,\lfloor T/16\rfloor)$-th rank and the final cut endpoints (default cut if unfinished), using $T$ readings each.

If a validation lies within $s/2$ of $t$, return that index and its predecessor, valid by the prefix property at $t+s$ when validation errors are at most $s/8$. Otherwise, on the same validation event, the contiguous band $[t-s/4,t+s/4]$ accounts for fewer than $T/8$ visits. With fewer than $T/8$ other erroneous visits, the depth of the last common ancestor with the correct path minus distance from that path gains at least $T/2$, exceeding the tree depth, since each good step adds one and any other loses at most one. Return the resulting cut. By \eqref{eq:joint} a specified bad validation or $T/8$ specified errors outside the band costs $e^{-\Omega(T/c)}$. Multiply over $p$ platforms and sum over $\exp(O(Tp))$ choices.
\end{proof}

\para{Search Parameters.} In Appendices~\ref{ap:batch} and~\ref{ap:combine} take $m\ge2$, $k\ge n/2$, $h=n-k$, $Y=L_\delta+L_\beta$ and $\varpi$ a small constant times the requested precision. Write $L=\log(\ee/\varpi)$, $N=\log m$, $A=1+(L-N)_+$, $R=1+(N-L)_+$, $D_1=1+\lom(L/(A+R))$ and $E_1=\log(\ee D_1)$.
First suppose $D_1$ is sufficiently large, implying $L/2\le N\le2L$, and $n\varpi^2\ge C(Y+L)$. Define $J=\max(1,c_0 A/E_1),\quad S=\varpi J^2,\quad \rho=R+JE_1,\quad X=K_0\rho/D_1, \quad {D_2}=\lfloor L/4\rfloor,\quad M=\sqrt{{D_2}/X},\quad H=M^{1/40}.$ Choose $c_0$ small, $K_0$ large and then the lower bound on $D_1$ large. Since ${D_2}=XM^2$, $\rho\gtrsim E_1$ and $c(A+R)\le\rho\le C(A+R)E_1$, we have $\log M\asymp D_1,\quad R+J\sqrt H E_1+\log H=o(XH^2), \quad XH^2=o(L)$.
The normalized cost to be achieved is
\begin{equation*}
 hX/S^2\asymp \frac h{\varpi^2}\,
 \frac{R+\max(1,A/E_1)E_1}{D_1\max(1,A/E_1)^4} .
\end{equation*}

Fix platform $i$ and omit its index in $v_{ij},p_{ij},\hat v_i,\hat p_i$. Set $v_j^+=v_j-v_1$, $p_j^+=p_j-p_1$ for $j\ge1$ and $z_j=v_j^+/(\hat v+u),\quad g_j(w)=(w v_j^+-(1-w)p_j^+)/u,\quad G=\max_j g_j(w)=g_{j_*}(w).$ Use the small response only for $|A_w|\le a_0$, $A_w=(w\hat v-(1-w)\hat p)/u$ and $w(\hat v+u)\ge u/4$ with $a_0$ small. Extension by zero adds at most two jumps. Appendix~\ref{ap:hull} covers $\hat v<u$ by a fixed positive response. For $\hat v\ge u$ use
\begin{equation}\label{eq:coordinate}
 \bar w=\frac{\hat p}{\hat v+\hat p},\quad
 a_j=C_0 z_j-g_j(\bar w),\quad
 \lambda_w=1-A_wu/\hat v,\quad \theta_w=C_0\lambda_w+A_w(1+u/\hat v),
 \qquad g_j(w)=\theta_w z_j-\lambda_w a_j .
\end{equation}
Here $a_j,z_j$ are independent of $w$. In Appendix~\ref{ap:hull}'s positive case $v_1\gtrsim\hat v+u$ and the first score in units of $u$ lies in $[1,3]$. In the negative case $v_1\lesssim\hat v+u$ and the score is at most $-1$. Since marginal ratios exceed or equal $p_1/v_1$, $t=\Delta g/\Delta z\le C$ (at most $-c$ in the negative case). Thus for large $C_0$, $\Delta a\ge\Delta z>0$ and $\Delta g/\Delta a=\lambda_w t/(\theta_w-t)$ is bounded and nonincreasing. Negative-case slopes are at most $-c_1$. In the positive case slopes through $j_*$ are nonnegative, $a_{j_*}\asymp z_{j_*}$ and $G\lesssim z_{j_*}$.

Set $T_e=C_e SM$. We construct a real function $B(w)$ of arbitrarily small fixed sup norm and total variation and an indicator $E(w)$ for larger spans. For these two cases with $\hat v\ge u$, under the ideal measurement law and for any specified constant $C_*$,
\begin{equation}\label{eq:upresponse}
 \begin{array}{ll}
 \text{negative case}&|\E B|\le C\varpi,\\
 \text{positive case}&\E B\ge-C\varpi,\qquad
 \E B\ge C_*G-C\varpi\quad(z_{j_*}\le2T_e).
 \end{array}
\end{equation}
The rule does not observe the case, $G$ or the maximizing index. Outside these cases only the amplitude and variation bounds are used.

\para{From Physical Trials to Gaussian Readings.} Within each batch specify levels before sampling, with dummy requests as needed. The ideal observations are increments divided by $u$ with independent Gaussian noise of prescribed standard deviations $\sigma$. When the batch count and both $\sigma/\varpi,\varpi/\sigma$ are at most polynomial in $L$, we can use normalized cost $O(h\sum\sigma^{-2})$ and obtain, for any event,
\begin{equation}\label{eq:simulation}
 \Pr_{\rm real}(E)\le \sqrt{\Pr_{\rm ideal}(E)}\,\exp(o(n\varpi^2)).
\end{equation}
In a Walsh comparison of order $p_0\in[k,2k)$ a row difference $Y'$ sums at most $2k$ independent bounded terms. Put $Z=(Y'-\E Y')/\sqrt k$ and $\nu=\E Z^2$. Then $Z$ is sub-Gaussian with an absolute variance proxy and $|\E Z^3|\lesssim k^{-1/2}$. Take $s=2R_0$ independent readings of the row. Use all of them for both the mean and the noise correction. For each consecutive pair define $A_j=(Z_{2j-1}+Z_{2j})/\sqrt2,\quad B_j=(Z_{2j-1}-Z_{2j})^2/2,\quad U=R_0^{-1/2}\sum_j A_j,\quad V=R_0^{-1}\sum_j B_j .$ The differences make $V$ observable. Add independent Gaussian noise of variance $(C-c(V))k/s$ to the row mean, using large $C$ and a smooth bounded $c$ with four bounded derivatives, nonnegative on $[0,\infty)$ and equal to the identity near all possible $\nu$. After centering and scaling by $\sqrt{s/k}$ the density is $\E f(U,V)$ with $f(t,v)=\varphi_{C-c(v)}(\cdot-t)$ for centered Gaussian density $\varphi$ indexed by variance.

In the norm $\|f\|_*^2=\int f^2/\varphi_C$, completing the square bounds derivatives through order four by $C'\exp(C't^2/C)$ for $C'$ independent of large $C$. Starting at $(0,\nu)$ replace each summand $(A_j/\sqrt{R_0},(B_j-\nu)/R_0)$ by $(\sqrt{\nu/R_0}\,G_j,0)$ with independent standard normals \citep{chatterjee}. In the conditional cubic Taylor expansion the linear and first-coordinate quadratic terms match. The mixed quadratic and first-coordinate cubic terms cost $O(R_0^{-3/2}/\sqrt k)$ per pair since $\E[A_j(B_j-\nu)]=\E A_j^3=\E Z^3/\sqrt2$. Sub-Gaussian intermediate first coordinates and bounded pair moments bound the rest, including the fourth-order remainder, by $O(R_0^{-2})$. The final variance is $\nu+C-c(\nu)=C$, so $\chi^2(\E f(U,V),\varphi_C)=\|\E f(U,V)-\varphi_C\|_*^2\lesssim(ks)^{-1}+s^{-2}$.

Round $Ck/(p_0u^2\sigma^2)$ up to the next even $s$. In the ideal law orthogonal decoding and division by $u$ give variance at most $\sigma^2$, which we pad with fresh noise. At most two groups suffice. Each batch takes $O(k/(u^2\sigma^2))$ trials. The log second moment of the row density ratios is $O(1/s+k/s^2)$ per batch. Conditional Jensen preserves the bound after decoding. Iterating gives $L^{O(1)}(\varpi^2+k\varpi^4)=o(n\varpi^2)$, proving \eqref{eq:simulation} by Cauchy--Schwarz. For a bounded linear transformation of a fixed number of readings, form the entire vector first. If its ideal covariance is $\Sigma$, add independent Gaussian noise with covariance $c'I-\Sigma\succeq0$ for $c'$ of the same variance order. This also handles repeated endpoints and linearly dependent differences.

\para{Randomized Search Along a Single Path.} We sample one root-to-leaf path. Truncating along the vector of turns and its orthogonal complement gives each leaf a common factor across scales.

\para{The Weight of a Fixed Leaf.} Write $D_2=XM^2$, $K=XM$, and fix $b=1/4096$. Given $|s|\le XH$, at node $a$ observe $Y_a$ with mean $a_{j_a}/(MS)$ and independent standard Gaussian noise. Take a left turn $\omega_a=1$ or a right turn $\omega_a=-1$ with probability $\exp(\omega_a sY_a/K)/(2\cosh(sY_a/K))$. On the resulting path put
\[
 d=\frac{\sum_a\omega_a a_{j_a}}{D_2S},\qquad R'=\omega^\top Y/K,\qquad P_\perp=I-\omega\omega^\top/D_2 .
\]
Use the events $\mathcal A_\perp=\{\|P_\perp Y\|^2\le D_2(1+C_8 H/M)\}$ and
$\mathcal A_\parallel=\{|R'-s/X|\le8(1-2b)H\}$. The observable weight is
\[
 W'_s=\frac{\ind_{\mathcal A_\perp}\ind_{\mathcal A_\parallel}}{\sqrt{1-2b}}
 \exp\!\left(-\frac{bX(R'-s/X)^2}{1-2b}-\frac{s^2}{2X}\right)
 \prod_a\cosh(sY_a/K).
\]
For a fixed leaf $\mathcal L$, multiply the Gaussian density on its path by the turn probabilities. The hyperbolic cosines cancel. The tilt $e^{sR'-s^2/(2X)}$ has mass $e^{sd}$ and sends $R'-s/X$ to $N(d,1/X)$ independently of the unchanged orthogonal projection. Completing the square in the remaining factor gives mass $e^{-bXd^2}$ and sends $(R'-s/X)/(1-2b)$ to $N(d,1/((1-2b)X))$. Consequently
\begin{equation}\label{eq:pathweight}
 2^{D_2}\E[W'_s\ind_{\{\text{reach }\mathcal L\}}]=Qe^{sd-bXd^2},
 \qquad Q=\Pr(\mathcal A_\perp)\Pr\{|N(d,1/((1-2b)X))|\le8H\}.
\end{equation}
The first probability uses the unconditional Gaussian law on the prescribed path. Thus $Q$ is independent of $s$ and scale. If all heights lie in $[0,2HS]$, then $|d|\le2H$ and Gaussian norm tails give $Q\ge1-Ce^{-cXH^2}$ for sufficiently large $C_8$. For arbitrary heights $0\le Q\le1$, and if $d>32H$, the longitudinal probability costs at least $(1-2b)X(3d/4)^2/2$ in the exponent and $sd\le Xd^2/32$, so $Qe^{sd-bXd^2}\le Ce^{-cXd^2}$.

On the two events $\|Y\|^2=\|P_\perp Y\|^2+X(R')^2\le D_2(1+C_9H/M)$. By $\cosh t\le e^{t^2/2}$ and $D_2/K^2=1/X$, the actual weight satisfies $|W'_s|\le C\mathcal B(s),\quad \mathcal B(s)=\exp(C_9Hs^2/(2MX))$.

\para{A Smooth Threshold.} Use dyadic scales $a=1,2,4,\ldots$ through the first scale at least $128H$. Define
\[
 \phi(z)=\int_1^H\frac{z^2}{t+z}\,dt,\qquad m_a=\epsilon X\phi(a),\qquad
 \ell=\lceil m_a\rceil,\qquad F_a(z)=U_\ell(\epsilon X(\phi(z)-\phi(a))),
\]
where $U_\ell(z)=\frac12+\frac1\pi\int_0^1 e^{-\ell t^2/2}\frac{\sin(tz)}{t}\,dt$.
Since $\phi(a)/a$ increases and $\phi(1)\asymp D_1$, $m_a\gtrsim\epsilon K_0\rho a$. Fix $\epsilon$ small, then $K_0$ large, and finally take the lower bound on $D_1$ large. Extending the integral to infinity gives the standard normal distribution function $\Phi_{\rm N}(z/\sqrt\ell)$ by differentiation and the value at zero. The deleted real tail is $O(e^{-\ell/2})$. On the complex plane, $|U_\ell(x+iy)|+|1-U_\ell(x+iy)|\le Ce^{C|y|}$ by integrating the derivative along a vertical segment. For $x\le-c_0'\ell$ the first term gains a factor $e^{-c\ell}$, and for $x\ge c_0'\ell$ the second does. Indeed for $|y|\le c'\ell$ with $c'$ sufficiently small, the full Gaussian derivative decays exponentially along the segment and the deleted tail costs at most $Ce^{-\ell/2+|y|}$. For larger $|y|$ increase the constant in the vertical exponent.

\para{Implementing the Threshold by a Real Weight.} Invert $V_a(z)=e^{bXz^2}F_a(z)$ on the imaginary axis. For the leaf in \eqref{eq:pathweight} set
\begin{equation*}
 p_a(s)=\frac1{2\pi}\int_{-\infty}^{\infty}V_a(iy)e^{-isy}\,dy,\qquad
 G_a=Q\int_{-XH}^{XH}p_a(s)e^{sd-bXd^2}\,ds .
\end{equation*}
The density $p_a$ is real by conjugate symmetry and may have either sign. We give the estimates that justify inversion, truncation and sampling. On $|x|\le1/D_1$, $|V_a(x+iy)|\le C\exp(-cm_a-bXy^2/2)$. Indeed $\Re\phi(iy)\le0$, $|\Im\phi(iy)|\le\pi y^2/2$ by integration, and $|\phi'(z)|\le CD_1|z|$ in this strip. The horizontal shift changes $\phi$ by $O(1+|y|)$. When this is below $\phi(a)/2$ the threshold supplies the exponential factor. Otherwise $1+|y|\gtrsim\phi(a)\gtrsim D_1$ and the Gaussian pays for it. In both cases small $\epsilon$ absorbs the vertical growth. In the right half-plane $|\phi'|\le2H$, hence $|V_a(100H+iy)|\le C\exp((10^4 b+C\epsilon^2/b)XH^2-bXy^2/2) \le C\exp(6XH^2-bXy^2/2)$.
The same Gaussian decay holds along each intervening vertical line with the latter prefactor. Shifting the contour to $\sgn(s)/D_1$ and, for positive $s$, also to $100H$, gives $|p_a(s)|\lesssim X^{-1/2}e^{-cm_a-|s|/D_1},\quad |p_a(s)|\lesssim X^{-1/2}e^{6XH^2-100Hs}\quad(s>0).$ Thus the full inverse integral equals $V_a(d)$ for $0\le d\le32H$ by Fourier inversion and analytic continuation. The positive tail beyond $XH$ costs $O(e^{-cXH^2})$ since $100-32>6$. The negative tail costs $O(e^{-cm_a})$ since $\log_+(D_1/\sqrt X)=O(E_1)$. As $m_a\lesssim\epsilon XH^2$, this gives
$G_a=Q(F_a(d)+O(e^{-cm_a}))$. The expression in parentheses is bounded, is $O(e^{-cm_a})$ for $d\le a/2$, and equals $1+O(e^{-cm_a})$ for $d\ge2a$ in this range by monotonicity of $\phi(d)/d$.

For the constant term let $p_\circ$ be the $N(0,2bX)$ density and define $G_\circ$ by replacing $p_a$ with $p_\circ$ in the integral for $G_a$. Its full integral before multiplying by $Q$ is one. It is nonnegative after truncation and equals $Q(1+O(e^{-cXH^2}))$ for $0\le d\le32H$ since the tilted mean is $2bXd\le64bXH$.

Index the scales by $\zeta_\nu=2^\nu$ for $0\le \nu\le \nu_*$, with $\zeta_{-1}=1$. Thus $\zeta_\nu$ indexes a scale and $a_j$ denotes the height of bid level $j$. The scale coefficients are $W_{-1}=G_\circ-G_1,\quad W_\nu=G_{\zeta_\nu}-G_{\zeta_{\nu+1}}\ (0\le \nu<\nu_*),\quad W_{\nu_*}=G_{\zeta_{\nu_*}}$.
Omit $W_{-1}$ for $J=1$. For a chosen coefficient use the corresponding difference $p$ of densities (just $p_{\zeta_{\nu_*}}$ at the end). Let $Z_p=\int_{-XH}^{XH}\mathcal B(t)|p(t)|\,dt$. If $Z_p=0$, return zero. Otherwise draw $s$ with density $\mathcal B(s)|p(s)|/Z_p$ on this interval and multiply $W'_s$ by $\sgn(p(s)) Z_p/\mathcal B(s)$. Equation~\eqref{eq:pathweight} yields the specified coefficient times $2^{-D_2}$ per leaf. We have $\int\mathcal Bp_\circ=O(1)$ and $\int\mathcal B|p_a|\lesssim e^{-cm_a}$ because $\log\mathcal B\lesssim XH^3/M=o(X)$. The sampled weights therefore have magnitude $O(1)$ at the base and $O(e^{-cm_{\zeta_\nu}})$ for $\nu\ge0$. The coefficients themselves satisfy $\sum_\nu|W_\nu|\lesssim1$ for $d\ge0$. Up to $32H$ this follows from the two threshold estimates, $m_{2a}\ge2m_a$, and the bounded number of scales near $d$. Above $32H$ use the longitudinal bound in \eqref{eq:pathweight} under each integral.

\subsection{Estimating Bid Gains}\label{ap:combine}
To estimate the gains from higher bids in Section~\ref{sec:choose}, we combine the comparisons from Appendix~\ref{ap:batch} across bid levels. Bounding each contribution separately would lose cancellations. We preserve these cancellations by keeping the chord numerator intact and charging each error to the drop in slope.

In a block $[j_0,j_1]$ and for $j_0<j\le j_1$ write $U=a_{j_1}-a_{j_0},\quad V'=g_{j_1}-g_{j_0},\quad a'=a_j-a_{j_0},\quad b'=g_j-g_{j_0},\quad D_j=b'U-a'V'$.
For the slope decrease $\Delta_{\rm sl}$ within this block, concavity gives $0\le D_j/(a'U)\le\Delta_{\rm sl},\quad \sum_{\rm blocks}\Delta_{\rm sl}\le2C$.
Let $\chi$ be a smooth function into $[0,1]$, zero below $-c_1/2$ and one above zero, including the endpoints. Use the same target and error envelope at all scales:
\begin{equation*}
 F_j=\Delta a_j\,\frac{D_j}{a'U}\chi(b'/a'),\qquad
 \mathcal E_j=\Delta a_j\,\Delta_{\rm sl}\min(1,(\varpi/a')^2).
\end{equation*}
The negative case has zero target. If the positive maximizer belongs to this block and $g_{j_1}<-c_1a_{j_1}/4$, then $V'/U\le-c_1/4$ and the sum of targets is at least $c_1(a_{j_*}-a_{j_0})/4$. The error sum in the block is at most $2\varpi\Delta_{\rm sl}$ by the right-endpoint integral bound for a decreasing function. Hence all blocks together cost $O(\varpi)$ in error.

\para{Polynomial Approximation.} Fix $T\ge \varpi$, $p_T=\lceil\sqrt{T/\varpi}\rceil$. For $0<a'\le U\le T$, $|b'|\le Ca'$ there is a polynomial $P_T(a'/T,b'/T,U/T)$ of degree $O(p_T)$ with absolute coefficient sum at most $\exp(Cp_T)$ satisfying
\begin{equation*}
 \left|(a'U/T^2)P_T-\chi(b'/a')\right|\lesssim\min(1,(\varpi/a')^2).
\end{equation*}
With $p=p_T$ use for both reciprocal factors $D_p(x)=\left(\frac{1-T_p(1-2x)}{2p^2x}\right)^2,\quad R_p(x)=\frac{1-D_p(x)}x$. The half-angle identity gives $D_p(0)=1$ and $0\le D_p(x)\le\min(1,(p^2x)^{-2})$ on $[0,1]$, so $R_p$ is polynomial and $xR_p$ approximates one.

For the angular factor set $x,y=(a'\pm b'/C')/(2T)$ with $C'>C$. Define $\chi(C'(x-y)/(x+y))$ on the unit square with any bounded value at zero. Substitute $x=(1-\cos s)/2$, $y=(1-\cos t)/2$ for an even periodic function $f$. Distance to the periodic origin is comparable to $\sqrt{x+y}$, and fourth derivatives are at most $C/(x+y)^2$. Use the product of two normalized kernels $[\sin(ps/2)/\sin(s/2)]^{10}$. The unnormalized integral in one dimension is $\Theta(p^9)$, and normalized second and fourth moments are $O(p^{-2})$ and $O(p^{-4})$ by integrating the bound $\min(p,C/|s|)$ in two regions. With $v$ distributed according to this kernel take the expectation of $(4f(\cdot+v)-f(\cdot+2v))/3$. The result is an even trigonometric polynomial of degree $O(p)$ by the finite Fourier support of the kernel. Symmetry cancels odd terms and the two scales cancel the quadratic term. Use fourth derivatives for displacements less than a quarter of the distance to zero, and boundedness with the fourth moment elsewhere. The error is $O(\min(1,p^{-4}/(x+y)^2))$. Convert the even trigonometric polynomial back to $x,y$ and multiply by the two reciprocal polynomials. This gives the claimed approximation bound, with coefficient bound by the Chebyshev recurrence, fixed linear changes of variables and bounded Fourier coefficients.

\para{A Single Bounded Reading.} A small absolute bias in each numerator would accumulate over the blocks. Lemma~\ref{lem:readpoly} preserves every zero of the full polynomial in expectation, including zeros caused by cancellation.
\begin{lemma}[Gaussian polynomial reading]\label{lem:readpoly}
Let $Y\sim N(x,\sigma^2\mathrm{Id})$ in fixed dimension $d$, and let $P$ have degree $O(p)$ and absolute coefficient sum $e^{O(p)}$, $p\ge1$. For $\lambda\asymp p/(1+p\sigma^2)$ with $2\lambda\sigma^2\le1/2$, one real reading has
\begin{equation}\label{eq:gate}
 \E_x\widehat P=P(x)H_p(\lambda\|x\|^2),\qquad
 H_p(s)=e^{-s}\sum_{b=0}^p s^b/b!,\qquad
 \|\widehat P\|_\infty\le \exp(Cp\log(\ee+p\sigma^2)).
\end{equation}
The reading is linear in the coefficients of $P$.
\end{lemma}
\begin{proof}
Set $R(x)=P(x)\sum_{b=0}^p(\lambda\|x\|^2)^b/b!$ and $\omega=1-2\lambda\sigma^2$. With $\Delta$ the Laplacian, use $\widehat P(Y)=\omega^{-d/2}e^{-\lambda\|Y\|^2/\omega} \left(e^{-\sigma^2\Delta/(2\omega)}R\right)(Y/\omega).$ The exponential of the Laplacian is a finite sum here. Completing the square gives mass $e^{-\lambda\|x\|^2}$ and makes $Y/\omega$ normal with mean $x$ and covariance $(\sigma^2/\omega)\mathrm{Id}$. Its expectation operator $e^{\sigma^2\Delta/(2\omega)}$ by Gaussian moments cancels the inverse. For the bound, $R$ still has coefficient sum $e^{O(p)}$ since $\lambda=O(p)$. On a monomial of degree $b$, the inverse gives the expectation at $Y/\omega+\mathrm i\sigma G/\sqrt\omega$ for a standard Gaussian $G$, again by moments. With the exponential weight, the magnitude is at most $C^b(1+\sqrt{b/\lambda}+\sigma\sqrt b)^b$ up to a fixed factor. This proves \eqref{eq:gate}.
\end{proof}

Take $T=C_T\zeta_\nu S$. One vector of estimates at the distinct levels in $\{j_0,j-1,j,j_1\}$ gives the input $x=(\Delta a_j,a',z_j-z_{j_0},U,z_{j_1}-z_{j_0})/T$
with isotropic noise after padding, $\sigma\le C/(\zeta_\nu\sqrt X)$. Write $p'=p_T\asymp J\sqrt{\zeta_\nu}$, so $p'\sigma^2 E_1\lesssim D_1$. Use \eqref{eq:coordinate} and apply Lemma~\ref{lem:readpoly} to the entire polynomial $P(x)=\frac{\Delta a_j D_j}{T^3} P_T(a'/T,b'/T,U/T),\quad Z_j=T\widehat P$.
Its degree in $A_w$ is $O(p')$, also after the linear reading, so the sup norm controls variation up to $O(p')$ by partitioning at derivative zeros. For $U\le T$ the input is bounded. Choose $\lambda=c p'/(1+p'\sigma^2)$ with $c$ small. Then $1-H_{p'}(\lambda\|x\|^2)\le e^{-10p'}$ by the exponential series, below the error scale in the approximation bound for $P_T$. For arbitrary $U$ we have $H_{p'}(s)\le 2^{p'}e^{-s/2}$ and $\|x\|\asymp U/T$. This bounds $H_{p'}|P_T|$ by $e^{Cp'E_1}$ by maximizing each weighted monomial as above. Hence
\begin{equation*}
 \begin{aligned}
 \|Z_j\|_\infty+\operatorname{TV}_w Z_j&\le T e^{C p_T E_1} &&\text{all inputs},\\
 |\mathbb E Z_j-F_j|&\lesssim\mathcal E_j &&(U\le T),\\
 |\mathbb E Z_j|&\lesssim\Delta a_j\Delta_{\rm sl}(T/U)^2e^{Cp_T E_1} &&(U>T).
 \end{aligned}
\end{equation*}
For the third line, $|D_j|\le U^2\Delta_{\rm sl}$. Bound $(U/T)^4 H_{p'}|P_T|$ by $e^{Cp'E_1}$ using the same exponential envelope. The four extra powers only increase the degree by four, and $\log(\ee+p'\sigma^2)=O(E_1)$. This gives the decaying factor $(T/U)^2$ after multiplication by $\Delta a_j D_j/T^2$. In particular the expectation vanishes exactly on a linear block. The estimator reuses the measurements of the endpoints even when an index occurs several times.

\para{Combining Blocks Across Directions.} The response in Section~\ref{sec:choose} must handle a maximizer near the first bid, one just beyond a large jump and one near the end of a long menu. We combine the local estimator with coarser endpoints and check the resulting function for all $w$ at once.

\para{A Low Prefix.} Given a prefix $1,\ldots,b$ with $b-1\ge2^{D_2}$, distribute increments in order as equally as possible among leaves having at least as many left turns as right turns. Leave other leaves empty. Nonempty leaves $\mathcal L$ have lengths $n_{\mathcal L}$ satisfying $2^{D_2}n_{\mathcal L}\le Cm$. Query cumulative height at each subtree boundary. On a path to a nonempty block each left turn has height at least the right block endpoint and each right turn at most the left endpoint. At least $D_2/2$ turns are left, so $d\ge U/(2S)$. For $a_b\le2HS$ we also have $d\le2H$. Set $C_T\ge32$ and draw one scale with probabilities proportional to $(\nu+2)^{-2}$, then sample a path by its rule. On a nonempty leaf, draw one increment with probability $1/n_{\mathcal L}$ per increment. Compute $Z_j$ from fresh data, multiply by the path weight and $2^{D_2}n_{\mathcal L}$ and divide by the scale probability. The result has block expectation $\sum_{j,\nu}W_\nu\E Z_j(C_T\zeta_\nu S,w)$ with common coefficients for every increment.

For $\nu\ge0$ the actual magnitude and variation are bounded by $C m \varpi J^2 \zeta_\nu(\nu+2)^2\exp(CJ\sqrt{\zeta_\nu}E_1-c\epsilon K_0\rho \zeta_\nu)$.
This can be made arbitrarily small by increasing $K_0$ since $m\varpi\le C\exp(R)$. The base term is used only for $J>1$, where $m\varpi=\exp(2-A)$ and $JE_1=c_0A$, so choose $c_0$ small first. These bounds hold even if the height assumptions fail.

First sum the scales with $U>T=C_T\zeta_\nu S$. Even for an incorrect prefix, $d\ge U/(2S)>4\zeta_\nu$. When $d\le32H$ both adjacent thresholds are within $O(e^{-cm_{\zeta_\nu}})$ of $Q$, including the constant term at the base. The last scale cannot occur in this range. When $d>32H$ the longitudinal bound in \eqref{eq:pathweight} controls all terms, including the last. In either case $|W_\nu|\lesssim e^{-cm_{\zeta_\nu}}$. By the bounds on $\E Z_j$, $\sum_j\Delta a_j=U$ and $U(T/U)^2\le T$, the sum of absolute contributions in the block is at most $C\Delta_{\rm sl}\sum_\nu T\exp(Cp_TE_1-cm_{\zeta_\nu})\lesssim \varpi\Delta_{\rm sl}$,
since $T/\varpi=C_T\zeta_\nu J^2$, $p_T\asymp J\sqrt{\zeta_\nu}$ and $m_{\zeta_\nu}\gtrsim\epsilon K_0\rho \zeta_\nu$.

For $U\le T$ the errors total $O(\varpi\Delta_{\rm sl})$ by the definition of $\mathcal E_j$ and $\sum_\nu|W_\nu|\lesssim1$. Let $\zeta_*$ be the first scale with $U\le C_T\zeta_* S$ in the scale distribution. The coefficient of $F_j$ telescopes to $G_\circ\ge0$ if the base is usable and to $G_{\zeta_*}$ otherwise. If $\zeta_*>1$ then $U>C_T\zeta_*S/2$ and $d\ge C_T\zeta_*/4$. For $d\le32H$ the latter coefficient is then nonnegative and bounded below by a positive constant on a successful prefix, as is $G_\circ$ there. If $J=1$ and $\zeta_*=1$, $U\le C_T \varpi$ so the whole target is within the error allowance. For $d>32H$ any negative contribution costs at most $CU\Delta_{\rm sl}e^{-cXd^2}\lesssim \varpi\Delta_{\rm sl}$ since $U\le2Sd$ and $XH^2\gg\log(HJ^2)$. If no scale is usable the first bound covers everything, and this cannot occur on a successful prefix.

The targets vanish in the negative case. In the positive case they are nonnegative and a successful prefix recovers a fixed fraction up to the same error. Summing $\Delta_{\rm sl}$ over blocks bounds the loss even for an incorrect prefix by $O(\varpi)$. This uses only the readings along the sampled path.

\para{Endpoints and Jumps.} Apply Lemma~\ref{lem:bracket} to the increasing heights. For threshold half-width $s$ the walk takes $O(\log(1+b)+\log(1/p))$ readings of standard deviation a small multiple of $s$ at failure probability $p$. Interpret a right sentinel as no crossing. On inputs outside the two cases the walk still respects its cap.

For a list of $b_0$ consecutive differences between ordered endpoints satisfying
\begin{equation*}
 b_0HS\exp(C_{12}J\sqrt H E_1)\le\lambda_* ,
\end{equation*}
sample one pair with all pairs equally likely and target $\sum_j\Delta a_j\chi_0(g_j/a_j)$, where $\chi_0$ is smooth, one on $[-c_1/4,\infty)$ and zero below $-c_1/2$. Use the angular polynomial constructed above with $T=C_s HS$. Apply \eqref{eq:gate} once to its product with $\Delta a_j/T$ on $x=(\Delta a_j,a_j,z_j)/T$ and multiply by $b_0T$. Now $p'=p_T\asymp J\sqrt H$, $p'\sigma^2\lesssim J/(XH^{3/2})=o(1)$. Set $\lambda=C_b p'$ for a large fixed $C_b$, then choose $C_s$ large. The factor $H_{p'}$ lies in $[0,1]$ and is at least half for $a_j\le2HS$. Up to $T$ the error relative to this weighted target is $O(\Delta a_j\min(1,(\varpi/a_j)^2))$. Above $T$ the absolute expectation is at most $C\Delta a_j e^{-p'(a_j/T)^2}$ since $H_{p'}(s)\le2^{p'}e^{-s/2}$ dominates the polynomial. Both errors sum to $O(\varpi)$ by decreasing integrals. The restriction on $b_0$ therefore suffices for arbitrarily small magnitude and variation by taking $C_{12}$ large and $\lambda_*$ small.

Split all increments evenly into $B_*=\min\{m-1,\lceil\exp(C_{13}(R+J\sqrt H E_1+\log(2H)))\rceil\}$
consecutive intervals. Locate $3HS/2$ with half-width $HS/2$ on their endpoints. With probability $0.99$ we get $a_b\le2HS$, $a_{b'}\ge HS$ or $b=m$ with $a_m\le2HS$, at cost $O(h(1+\log B_*)/(HS)^2)\lesssim hX/S^2$. Use the prefix construction up to $b$ and the short list on its leaf endpoints, using all prefix levels directly when $b-1<2^{D_2}$. Also use the short list within $[b,b']$ if present. The bounds $b_0\le2^{D_2}$ and $b_0\le1+m/B_*$ imply the required bound on $b_0$ since ${D_2}\le L/4$, $J\sqrt H E_1=o(L)$ and $C_{13}$ is large.

If $a_{j_*}\le HS/2$, a successful location covers the maximizer. Earlier endpoints contribute positively. In the final interval the short list reaches $j_*$. Within a prefix block its right endpoint suffices if $g_{j_1}\ge-c_1a_{j_1}/4$, and otherwise the chord target pays the missing span. Since $G\lesssim a_{j_*}$, a fixed amplification suffices. A failed location still has expected contribution at least $-C\varpi$ and in the negative case absolute expectation $O(\varpi)$ by the preceding block and endpoint bounds.

\para{Reusing the Same Interval for Longer Spans.} No further search is needed up to $2T_e$. On a successful location every maximizer at or before $b$ is covered by the prefix argument, even when $a_{j_*}>HS/2$, since then $a_{j_*}\le a_b\le2HS$. Suppose $b'$ exists. Reuse the randomly selected increment $j$ of $(b,b']$ used by the short list. For $j'\in\{b,b',j\}$ use the indicator $I_{j'}=\ind_{\{\hat z_{j'}\ge Z_0,\ \hat g_{j'}\ge-c_1 Z_0/4\}},\quad Z_0=c'HS$.
Use standard deviation at most $CS/\sqrt X$ in the $(a,z)$ coordinates, forming $\widehat g$ by \eqref{eq:coordinate}. Include $\Delta z_j$ in the vector of differences before padding, so its error is independent of the indicator in the ideal law. The extra response is $T_e(I_b+I_{b'})+(b'-b)I_j [\widehat{\Delta z_j}]_{[-4T_e,4T_e]}$.
This uses a constant number of readings. The clipped mean lies in $[0,\Delta z_j]$ and is at least $\Delta z_j/2$ for $\Delta z_j\le2T_e$ since $T_e\sqrt X/S=C_e\sqrt{D_2}$. Each indicator has bounded variation in $w$. Both magnitude and variation are arbitrarily small, since $(1+m/B_*)T_e$ is small by the choice of $C_{13}$ and $T_e=C_e \varpi J^2 H^{40}$.

If $a_{j_*}>HS/2$ and $z_{j_*}\le2T_e$, choose $c'$ small so $z_{j_*}\ge8Z_0$. When $b'\le j_*$, also $z_{b'}\ge2Z_0$ since $a_{b'}\ge HS$. For $b<j_*<b'$ either $z_b\ge2Z_0$ or the increments through $j_*$ with $z_j\ge2Z_0$ sum to at least $z_{j_*}-2Z_0$. Each such endpoint or sampled level has nonnegative score and passes with probability at least $1/2$. This gives expected gain $\Omega(z_{j_*})$ in the uncovered cases. The expectation stays nonnegative on any interval.

In the negative case $g_{j'}\le-c_1z_{j'}$. Use the height test below $Z_0/2$ and the score test above it. Even for an incorrect interval the absolute expectation is at most $C e^{-cXH^2}\left(T_e+\sum_j\Delta z_j e^{-cX(z_j/S)^2}\right) \lesssim e^{-cXH^2}(T_e+S/\sqrt X)=O(\varpi)$ by integration and $XH^2\gg\log(T_e/\varpi)$. This finishes the small response after fixed amplification.

\para{Large Spans.} For large spans locate the first crossing with $z_j\ge T_e$ and earlier $z_{j'}\le2T_e$, allowing no result if $z_m\le2T_e$. Remeasure both increments and clip them to be nonnegative. Use $g_j(w)$ computed from these increments directly, including when $\hat v<u$. Set $E=1$ if $w(\hat v+u)/u\ge1/4$ and estimated score is at least $-c_1T_e/2$. At failure probability $\exp(-K'L)$ the cost is $O(h(L+\log m)/T_e^2)\lesssim hX/S^2$. On success the test rejects positions with $t_i\le-1$ and $v_1\lesssim\hat v+u$ by the same negative upper bound on $\Delta g/\Delta z$, including at low forecasts. The check accepts the positive case on the active interval with $z_{j_*}>2T_e$. A union over subsets leaves at most $n\varpi$ failed positions except with probability $C\exp(-cn\varpi L)$.

\para{Simultaneous Bounds for All Directions.} Conditional on earlier data, the ideal readings and randomizations are independent across platforms (pad with dummy batches). For bounded functions of bounded variation, symmetrization and the ordered-weight bound in Appendix~\ref{ap:windowgain} with independent fair signs give $\E\sup_w|\sum_i(F_i(w)-\E F_i(w))|\lesssim\sqrt n$, also with the weights of Appendix~\ref{ap:hull} and including jumps and one-sided limits. Bounded differences controls deviations $Cn\varpi$ at risk $Ce^{-cn\varpi^2}$. Apply \eqref{eq:simulation} with the same ideal centering.

\para{Outer Menu Regimes.} If $D_1$ is bounded by the fixed threshold above, then for large $L$ we have $|N-L|\ge c_* L$. When $N\le(1-c_*)L$ take $J=c'L$, $T_e=\varpi J^2$, $c'$ small. Use the large-span test above. For remaining spans the positive maximizer satisfies $a_{j_*}\le C_0'T_e$. Use all $m-1$ increments as one short list with $T=C_s C_0'T_e$, standard deviations $T/\sqrt{KL}$, and degree $O(J)$. The same reading applies since $p_T\sigma^2$ is small for large $K$. Its weight is at least half through $C_0'T_e$ and the same integral bound gives error $O(\varpi)$. The positive gain through the maximizer is at least $a_{j_*}/2-O(\varpi)$ and the negative target is zero. Magnitude and variation are bounded by $CmT\exp(CJ)$, small since $m\varpi\le\exp(1-c_* L)$. Normalized cost is $O(hL/T_e^2)=O(h/(\varpi^2L^3))$.

When $N\ge(1+c_*)L$ take $T_e=\varpi$ and set the small response to zero. Below $2\varpi$ the gain $G=O(\varpi)$ fits the error allowance. Run only the crossing test with cost $O(hN/\varpi^2)$. The batch count may now exceed every polynomial in $L$. Use the real Walsh design with $O(k/(u^2\varpi^2))$ trials per batch. As in \eqref{eq:joint} its normalized error vector has conditional directional proxy $c_{\rm err}\varpi^2\|v\|^2$ for arbitrarily small fixed $c_{\rm err}$. Use Lemma~\ref{lem:bracket} with $T=C(N+L)$ and validate the selected score with $T$ fresh readings. Thus $p$ specified failures cost at most $\exp(-K' Lp)$ for arbitrarily large fixed $K'$. The union over $p=\lceil n\varpi\rceil$ costs at most $(\ee/\varpi)^p$. Thus the same failed-position bound holds without assuming independence across decoded platforms. In all regimes $T_e\to0$ and $h(L+N)/T_e^2\lesssim h\fr_m(L)/\varpi^2$. This proves the menu estimates used in Appendix~\ref{ap:hull}.

\section{Lower Bound Proofs}\label{app:lower}
We prove the three lemmas used in Section~\ref{sec:lower} to bound the number of trials from below. We first determine how strongly an acceptable plan must favor the better member of each pair. We then bound how much the observations reveal about that member and derive the three necessary costs in Lemma~\ref{lem:lower}.

For a horizon of $t$ trials, write $z=tI$. To handle adaptive choices of panels, we condition on the past and the seed before trial $t'$. For $k_{t'}=|K_{t'}|$ and $d_{t'}=h_{k_{t'}}$, use $u^2d_{t'}/k_{t'}\le I$, $d_{t'}\le h_+$ and $u^2/k_{t'}\le I/h$ before averaging.

\subsection{Proof of Lemma~\ref{lem:pair-corr}}\label{ap:windowlower}
For the paired markets in Section~\ref{sec:pairs}, we prove Lemma~\ref{lem:pair-corr} by combining the value and ROI requirements. Eliminating the total activation weight leaves a lower bound on the difference between the weights assigned to favorable and unfavorable platforms.

\begin{proof}[Proof of Lemma~\ref{lem:pair-corr}]
We form $p=\lfloor n/2\rfloor$ pairs. We assign opposite signs $\varsigma_i=\pm1$ within each pair with independent fair orientations, and zero to a singleton. Fix $B=n$, $c_0=1/2$, $2\le R_*\le5$ and $\tau=(c_0-R_*u)/(c_0+R_*u)$. Both forecasts are $c_0$. The first means are
\[
 (c_0+R_*u\varsigma_i,\ c_0-R_*u\varsigma_i).
\]
Add increments $(g,8g)$ with $g=u(j-1)/(1000(m-1))$ for $m>1$ and zero otherwise. The first slope is at most $13/3$. Let $y_i$ be the activation weight, $M=\sum_i y_i$, $Z=\sum_i\varsigma_i y_i$, and $G$ the total incremental value. Then
\[
 V=c_0M+R_*uZ+G,\qquad
 \frac{P-\tau V}{1+\tau}=R_*u(M-Z)+\frac{8-\tau}{1+\tau}G .
\]
Only favorable first bids are optimal, with $V^*=(c_0+R_*u)p$. Eliminating $M$ in \eqref{eq:reliable} gives \eqref{eq:corr}.
Indeed $c_0(8-\tau)/(1+\tau)\ge R_*u$. More generally, replacing $R_*\varsigma_i$ by $X_i$ forces $\sum_i X_i y_i\ge R_*p-n$ whenever $V^*\ge(c_0+R_*u)p$.
\end{proof}

\subsection{Proof of Lemma~\ref{lem:separated}}\label{ap:common}
To prove Lemma~\ref{lem:separated} in Section~\ref{sec:necessary}, we bound the information in a trial that separates a pair. Since the policy chooses its activation weights after observing the trials, we first relate the correlation of these weights with the signs to the information in the entire history.

\begin{lemma}[Correlation after observing a history]\label{lem:exposure}
Let $\sigma$ consist of $p$ independent fair signs and $H$ be any history. Set $M=\E[\sigma\mid H]$. Let $v_j$ be the total variation between the two laws of $H$ for the two signs at $j$ given the other signs. For any history-dependent $c_j\in[-1,1]$,
\[
 \tfrac12\E\|M\|^2\le\mathrm{MI}(\sigma;H),\qquad
 \E\left|\textstyle\sum_j c_j\sigma_j\right|
 \le\sqrt p+\min\left\{\sqrt{2p\,\mathrm{MI}(\sigma;H)},\textstyle\sum_j\E v_j\right\}.
\]
\end{lemma}
\begin{proof}
We set $n_j=\E[\sigma_j\mid H,\sigma_{<j}]$. The martingale differences $c_j(\sigma_j-n_j)$ contribute at most $\sqrt p$ in $L^2$. Jensen, Pinsker and the chain rule give $\E\|M\|^2\le\sum_j\E n_j^2\le2\mathrm{MI}(\sigma;H)$. Use Cauchy--Schwarz or reveal all other signs to get $\E|n_j|\le\E v_j$ by the binary posterior formula.
\end{proof}

Changing the orientation of one pair changes only a few coin probabilities in a panel. We use Lemma~\ref{lem:coinmoments} to bound the resulting change in the law of the total, both here and in Appendices~\ref{ap:necessary} and~\ref{ap:smalldual}.
\begin{lemma}[Changing a bounded number of coins]\label{lem:coinmoments}
Let $P,Q$ be laws of the sum of $b$ independent coins with respective probabilities $p_j,q_j\in[c,1-c]$ differing in at most two places after reordering, where $0<c<1/2$ is fixed. For $a=2,4$, $\left\|{\dd P}/{\dd Q}-1\right\|_{L^a(Q)} \lesssim b^{-1/2}\sum_j |p_j-q_j|$.
In particular the square of the right side bounds relative entropy up to a constant.
\end{lemma}
\begin{proof}
Intermediate likelihood ratios are bounded, so change one coin at a time. Represent each common coin as fair with probability $2c$ and residual otherwise. Reveal selectors and residual outcomes (conditioning back contracts norms). With $J$ fair coins, take the changed coin fair as reference too. Exchangeability gives relative density $1+(2p-1)U$ at parameter $p$, with $U$ the mean of $J+1$ fair signs. Densities are at least $2c$ and $\E|U|^a\lesssim\E(1+J)^{-a/2}\lesssim b^{-a/2}$ by binomial tails. Apply the chi-square bound for entropy.
\end{proof}

\para{Two Coin Blocks.} We take $c_0=1/2$, $2\le R_H\le3$ and use the forecasts, $\tau$ and increments of Appendix~\ref{ap:windowlower} at $R_*=R_H$. In each column add $0.02$ to the sum of two independent blocks. The first has two coins of weight $0.36$ with probabilities $1/2\pm R_0u/0.72$. The second has two of weight $0.08$ with probabilities $1/2\pm\gamma u/0.16$ and a fair coin of the same weight. Use the indicated sign for both biased coins in an oriented block and one of each sign in a neutral block. Reverse signs for payment. Use neutral blocks on a singleton. With $R_0\le3$ and $\gamma\le1/8$ the probabilities lie in $[1/8,7/8]$ and samples are at most $0.98+8u/1000$. In pair $j$ use opposite first-block orientations given by the independent fair sign $\sigma_j$. The second block is neutral in the source and uses opposite orientations given by $Z_j\in\{-1,1\}$ in the target. The two means are $1/2\pm uX_j$ in opposite orders, where $X_j=R_0\sigma_j$ or $R_0\sigma_j+\gamma Z_j$, respectively. Since $|X_j|\le4$, the first slope is at most three. Complete pairs reveal no orientation. The analysis history $H$ includes the seed and separate block counts, with only aggregate feedback used by the policy.

\begin{proof}[Proof of Lemma~\ref{lem:separated}]
Take the source market with $R_0=R_H=R_*$. Index each pair so that $\varsigma_{2j-1}=\sigma_j$. Pad the history with a fixed symbol after stopping. Fix all signs except $\sigma_j$ and condition on the same past and seed under both orientations. The policy chooses the same action. If the trial does not separate pair $j$, the two observation laws coincide. Otherwise, in each column only two of the $2k$ first-block coin probabilities change, each by $O(u)$. Lemma~\ref{lem:coinmoments} gives relative entropy $O(u^2/k)$ in either direction for each column. The two columns are independent, so their relative entropies add. The neutral second block and the bid increments do not depend on $\sigma_j$, so observing only the totals cannot increase this bound.

By independence and the chain rule,
\[
 \mathrm{MI}(\sigma;H_t)\le\sum_{j=1}^p\mathrm{MI}(\sigma_j;H_t\mid\sigma_{-j}),
\]
where $\sigma_{-j}$ lists all other signs. The seed is independent of the signs. Expand each term over trials using the chain rule. By convexity of relative entropy in its second argument, the information about $\sigma_j$ in a trial is at most the larger of the two directional bounds above, and is zero after stopping. At most $h_k$ pairs are separated on any history, so summing over pairs costs $O(u^2h_k/k)=O(I)$ per trial. Summing over $t$ trials proves the first bound. For the second, apply Lemma~\ref{lem:exposure} with coefficients $y_{2j-1}-y_{2j}$ on paths that stop by $t$ and zero otherwise.
\end{proof}

\subsection{Proof of Lemma~\ref{lem:lower}}\label{ap:necessary}
We prove the three bounds in Lemma~\ref{lem:lower} of Section~\ref{sec:necessary}. For \eqref{eq:baseLB}, we bound the cost of meeting the risk requirements, comparing bids and estimating error signs. For \eqref{eq:commLB}, we compare two markets with the same predictions. For \eqref{eq:otherLB}, we distinguish between one and several nonzero bid levels.

\para{Risk Requirements.} For any event $E$, passing from histories to its indicator and bounding the binary entropy by $\log 2$ gives
\begin{equation}\label{eq:binary}
 \KL(P\Vert Q)\ge P(E)\log(1/Q(E))-\log 2 .
\end{equation}

In the paired markets of Appendix~\ref{ap:windowlower}, stopping by $t$ with insufficient correlation has probability at most $\delta$. On a class with smaller errors, the policy must meet its deadline with probability at least $1-\beta$. To compare the two events we include signs, private randomness and observations in the history, padding after stopping with a fixed symbol. Lemma~\ref{lem:bounded-counts} uses the resulting comparison to bound the trial cost.

\begin{lemma}[Lower bound from three markets]\label{lem:bounded-counts}
Under the assumptions of Theorem~\ref{thm:full}, let $\pi$ be reliable and $t\ge q_\pi(\eta,\beta)$. If the prediction errors meet their bounds, the probability of returning an acceptable bid plan by $t$ is at least $1-\delta-\beta\ge1/3$. There exist three markets with common predictions and trial outcomes in $[0,1]$ for which the probability gap in the comparison below is at least $2(1-\beta)/3-\delta\ge1/9$. Consequently $tnu^2\gtrsim L_\delta$. In particular, $z\gtrsim L_\delta$ when $n$ is bounded.
\end{lemma}

\begin{proof}
When the prediction errors meet their bounds, the probability of returning an unacceptable bid plan is at most $\delta$, and the probability of exceeding $t$ is at most $\beta$. The union bound gives the first claim.

We use the market of Appendix~\ref{ap:windowlower} at $R_*=5$ with a fixed orientation, its reversal and a third market with all signs zero. Keep $\tau,B$ and forecasts fixed. Generate each first column independently by a Bernoulli draw times $0.9$ with the prescribed mean and add the stated increments. All probabilities stay in a fixed compact subinterval of $(0,1)$ and the observations are bounded by one. The two oriented markets require opposite signs of $Z$ since $p-n/5>0$. Either requires $M\ge p-1.001nu/(1/2+5u)>n/5$, whereas the zero market requires $M\le n/5$ by ROI. Hence any output is acceptable in at most one market.

We draw an independent index giving each market probability $1/3$. We compare always sampling the zero market, where predictions are exact, with sampling the indexed market. Include the index in both laws. Stopping on time with an output unacceptable for that index has probability at least $2(1-\beta)/3\ge4/9$ in the former and at most $\delta\le1/3$ in the latter. Even revealing the individual outcomes costs at most $Cnu^2$ in relative entropy per trial. Thus $tnu^2\gtrsim L_\delta$ by \eqref{eq:binary} and Pinsker for bounded exponents. Since $h/l\ge1/n$, this suffices for bounded $n$.
\end{proof}

\para{Bid Search with Exact Predictions.} Hide independent labels above the first level for \eqref{eq:baseLB}. Conditional mutual information is bounded by the largest pairwise relative entropy.
We use independent Bernoulli columns with first means and predictions $(0.05,0.005)$ and $\tau=0.1$. For $m\ge3$ draw each $\theta_i$ independently with equal probabilities on $\{2,\ldots,m\}$. Set $(v_*,p_*)=(0.52,0.052)$ at the label and $B=np_*$. With $e_j=1+|j-\theta_i|/(16m)$, use $(v_*-5ue_j,(v_*-5ue_j)/10)$ for $2\le j<\theta_i$ and $(v_*+ue_j,p_*+6ue_j)$ above it. Slopes are $0.1$ and $6$, nonzero means stay away from zero and one, and bidding all labels is feasible.
Every other level, including zero, loses at least $4.5u$ in value minus payment. Acceptability allows total loss at most $2nu$, hence weight at least $5n/9$ on the true labels. Under independent labels unrelated to the history, the probability of this event is at most $\exp[-n\,\kl(5/9,1/(m-1))]\le e^{-c n\log m}$ by the bounded-variable Chernoff bound. In the true law timely success has probability at least $1-\delta-\beta\ge1/3$. Thus $\mathrm{MI}(\theta;H)\gtrsim n\log m$ by \eqref{eq:binary} for large $n\log m$. Independence bounds this information above by $\sum_i\mathrm{MI}(\theta_i;H\mid\theta_{-i})$. Lemma~\ref{lem:coinmoments} charges $O(u^2/k)$ per participating label at a common history, giving $t\gtrsim n\log m/u^2$. Bounded $n\log m$ follows from the preceding baseline.

For $m=2$ orient one good and one bad platform independently in each pair, with any singleton good. Use increments $(5u,0.5u)$ on good platforms and $(5u,9.5u)$ on bad ones. Set $B=0.005n+0.5u\,\#\mathrm{good}$. Activating all platforms and upgrading just the good ones is feasible. The two upgrade scores are $\pm4.5u$, so on success the upgrade weights satisfy $\sum_{\rm good}(1-x_i)+\sum_{\rm bad}x_i\le4n/9$. The sum of good minus bad weights over pairs is at least $\lfloor n/2\rfloor-4n/9$. For large $n$ this has exponentially small probability under independent orientations unrelated to the output. A flip changes the count law only when exactly one member upgrades, costing $O(u^2/k)$. The preceding argument gives $t\gtrsim n/u^2$. For $m=1$ the menu term vanishes.

\begin{proof}[Proof of Lemma~\ref{lem:lower}]
For \eqref{eq:baseLB}, the bid search above gives the term $(I/u^2)n\log m$. In Appendix~\ref{ap:smalldual}, we prove $z\gtrsim L_\delta+s_\eta$, using Lemma~\ref{lem:bounded-counts} for bounded $n$. Together these bounds give $z\gtrsim D+s_\eta$. It remains to account for the excess $a$ above the threshold and to prove \eqref{eq:commLB} and \eqref{eq:otherLB}.

\para{Comparing Two Markets.} The two risks in Section~\ref{sec:necessary} constrain different events. A policy must usually finish on time when the predictions meet the error bound, and it must usually return an acceptable plan even when they do not. We compare two markets in both directions to use both requirements in \eqref{eq:commLB}. The size of a perturbation determines how much a single trial can reveal about the difference.

We use the two blocks of coins defined in Appendix~\ref{ap:common}. We first vary the second block to account for the two risk requirements.

For the second block let $F_i$ denote the count law with $i$ high and $2k-i$ low probabilities plus $k$ fair coins, and write $\alpha=\gamma u/0.08$. Then
\begin{equation*}
 \KL(F_i\Vert F_j)\lesssim \alpha^2(i-j)^2/k .
\end{equation*}
Lemma~\ref{lem:coinmoments} covers adjacent counts. Make two opposite coins fair. Given the count under this reference, let $\mu$ be the conditional mean of either sign and $\nu$ the conditional expectation of their product. The relative densities are $1\pm2\alpha\mu+\alpha^2\nu$ for the two neighbors and $1-\alpha^2\nu$ for the middle. The product of neighbors minus the square of the middle is $4\alpha^2(\nu-\mu^2)$. The covariance lies in $[-1/(k+1),0]$ by nonnegative variance of the sum of $k+2$ exchangeable signs and log concavity of the remaining count. All densities are bounded away from zero. Thus the absolute second difference of log mass is $O(\alpha^2/k)$ pointwise. Sum differences from either available adjacent step and take expectation to obtain the claimed entropy bound.

\para{Limits on Correlation.} Write $Y=L_\delta+L_\beta$, $\theta=(2-\eta)_+$ and $A_v(z)=n^{-1/2}+\min\{\sqrt{z/n},z/(nv)\}$, omitting the second argument when $v=0$. First take $v'=u/\sqrt{k_+}$ for $k_+<n/2$ and zero otherwise. In the neutral source experiment Lemma~\ref{lem:coinmoments} costs $O(u^2/k)$ per split when one sign is flipped. Apply the chain rule conditional on the other signs and sum $u^2d_{t'}/k_{t'}\le I$ per trial to get $\mathrm{MI}(\sigma;H)\lesssim z$. For the other bound in Lemma~\ref{lem:exposure}, telescope the successive observation kernels, using one orientation up to each trial and the other thereafter. At a common history the conditional total variation is zero for intact pairs and $O(u/\sqrt k)$ per split by the same lemma. Averaging the fixed prefix orientation costs at most a factor of two. When $k_+<n/2$, $d_{t'}/\sqrt{k_{t'}}\le\sqrt{k_+}$ and $\sum_j\E v_j\lesssim tu\sqrt{k_+}=z/v'$. Write $y_j$ here for the difference of activation weights in pair $j$, set to zero on late paths. Thus $\E|\sigma^\top y|\lesssim n A_{v'}(z)$, and the same bound holds with $\sigma$ replaced by $M=\E[\sigma\mid H]$ by conditional Jensen.

\para{One Perturbation for Both Costs.} Write $A=A_{v'}(z)$, $R_L=2-\theta$, $R_H=2+C_1 A$ and $\Delta=R_H-R_L$. Choose $C_1$ large, then $c$ small. For $z>cn$ use $\signcost(\varrho)\lesssim n$. For $z\le cn$, $z\gtrsim1$ makes $C_1A$ small. A gap $\Delta$ bounded below then forces $\theta$ bounded below, so $z\gtrsim Y$ suffices. Assume henceforth that $\Delta$ is small enough for $\gamma\le1/8$. For direction $\iota=+1$ use $R_0=R_L$, and for $\iota=-1$ use $R_0=R_H$. Choose $(\gamma,e)=(8\Delta,0)\quad\text{if }h_+\Delta\le1,\quad (\gamma,e)=(\sqrt{\Delta},1)\quad\text{otherwise}$.
In both cases $\gamma^2\le\Delta$ and $\gamma<R_L$. Under the target law $Q$ draw the signs $Z_j$ independently given $\sigma$, with means $\iota(4\Delta/\gamma)\sigma_j$. Under the source law $P$ first generate the neutral history. Only then attach auxiliary signs, conditionally independent given $(H,\sigma)$ with means $\E_P[Z_j\mid H,\sigma]=\iota(4\Delta/\gamma)(\sigma_j-eM_j)$. All these means lie in $[-1,1]$. Use $X_j=R_0\sigma_j+\gamma Z_j$ as a common statistic of the augmented data under both laws. It describes the target market.

For $e=0$ the labels have the target prior and could have been drawn in advance. Conditional on the labels only the second block changes. By the entropy bound for $F_i,F_j$, with $w_{t'}$ the signed split vector in trial $t'$, $\KL(P\Vert Q)\lesssim \gamma^2\sum_{t'}\E_P[(u^2/k_{t'})(w_{t'}^\top Z)^2] \le Czh_+\Delta^2$ since $|w_{t'}^\top Z|\le d_{t'}\le h_+$. For $e=1$ expand the joint density in the order in which the source draws its labels. Changing the label means costs at most $C(\Delta/\gamma)^2\E_P\|M\|^2\lesssim z(\Delta/\gamma)^2$ by Lemma~\ref{lem:exposure}. In the history likelihood the first block cancels. Expand the second block's log mass in the change of count. Its linear term is a function of $H$ times $w_{t'}^\top Z$ and averages to zero since $\E_P[Z\mid H]=0$. The pointwise second difference proved above bounds the remainder by $C\gamma^2u^2(w_{t'}^\top Z)^2/k_{t'}$. In fact, by conditional independence given $(H,\sigma)$, $\sum_{t'}\E_P[(u^2/k_{t'})(w_{t'}^\top Z)^2]\le z+ 16(\Delta/\gamma)^2\sum_{t'}\E_P[(u^2/k_{t'})(w_{t'}^\top(\sigma-M))^2]\lesssim z .$ Here the covariance proof of \eqref{eq:postsize} applies to the first coin block, whose conditional mean changes by a constant times $u$ per signed split and whose conditional noise variance is $O(k_{t'})$. Thus $\KL(P\Vert Q)\lesssim z((\Delta/\gamma)^2+\gamma^2)\lesssim z\Delta$. This expansion allows the auxiliary labels to depend on the final history.

\para{Overrun Risk.} For $\iota=-1$ the source has amplitude $R_H$. By \eqref{eq:corr} and $\E_P|\sigma^\top y|\lesssim nA$, choosing $C_1$ large makes the probability of a timely successful answer at most $1/16$ since $R_Hp-n\gtrsim C_1nA$. Hence $P(T>t)\ge1-\delta-1/16$. In the target,
$\E_Q X_j^2=R_H^2-8R_H\Delta+\gamma^2\le R_L^2-c'\Delta$,
and the range of the square has length $4R_H\gamma$. Independence gives probability at most $\exp(-cn\Delta^2/\gamma^2)\le\exp(-cn\Delta)$ of leaving $\cG_\eta$. Therefore $Q(T>t)\le\beta+\exp(-cn\Delta)$. Since $n\Delta\gtrsim\sqrt n$, the two probabilities are separated by a positive constant for large $n$ even at the largest risks. Binary comparison costs $\Omega(\min(L_\beta,n\Delta))$. Since the entropy upper bound is at most $Cz\Delta$ and $z/n$ is sufficiently small, the truncation at $n\Delta$ cannot bind.

\para{Reliability.} For $\iota=+1$ the source belongs to $\cG_\eta$ and $P(T\le t)\ge1-\beta$. If $e=1$, $\E_P\|M\|^2\lesssim z$ implies $|\sigma^\top M|\le p/4$ outside a set of arbitrarily small constant probability. On this event, or always for $e=0$, $\E_P[\gamma\sigma^\top Z\mid H,\sigma]=4\Delta(p-e\sigma^\top M)\ge3\Delta p$.
The conditional probability that $\gamma\sigma^\top Z<\Delta p$ is at most $\exp(-cn\Delta^2/\gamma^2)$. Hence $\sum_j|X_j|\ge R_Hp$ with high constant probability since $\gamma<R_L$. Also $\gamma Z^\top y$ has conditional mean $4\Delta(\sigma-eM)^\top y$ and conditional standard deviation at most $\gamma\sqrt p$. Thus $\E_P|X^\top y|\lesssim nA$. Taking $C_1$ large gives probability at least $1/2$ under $P$ to $\{T\le t,\ \textstyle\sum_j|X_j|\ge R_Hp,\ X^\top y<R_Hp-n\}$.
Under $Q$ the middle condition makes the bid plan activating the favorable member of each pair feasible. Its value is at least $(1/2+R_Hu)p$. Eliminating total activation as in \eqref{eq:corr} forces $X^\top y\ge R_Hp-n$ on success. The event therefore has probability at most $\delta$ under $Q$, giving entropy $\Omega(L_\delta)$. Together the two directions yield
\begin{equation}\label{eq:qtest}
 z\min\{h_+(\theta+A_{v'}(z))^2,\ \theta+A_{v'}(z)\}\gtrsim Y .
\end{equation}

\para{Very Few Observations per Coordinate.} Suppose $k_+<n/2$. In the interpolation argument set $k=l$, $J_*=J_l$. To improve $v'$ to $v$ when $lJ_l/k_+$ is large, take $J=\lfloor c_0J_*\rfloor\ge2$, $R'=c_1\sqrt{kJ}$. Use a fixed even density $f$ proportional to $(1-64^2x^2)_+^2$. Interpolate on $J+1$ equally spaced points in $[-1/64,1/64]$ the linear functional on polynomials $(P(R')-P(-R'))/(2R')$. The resulting odd signed measure $\Delta$ has mass zero, first moment one, and $\|\Delta\|_{\rm TV}\le (CR')^J/R',\quad \|\Delta*f^{*k}\|_1\le C/R'$.
For the first bound the Lagrange denominator at node $j$ is $(32J)^{-J}j!(J-j)!$. For the second, the score of a sum is the conditional average of the scores, so finite Fisher information gives $\|(f^{*l})'\|_1\le C/\sqrt l$. Split the $k$ factors into $J+1$ groups to bound the $(J+1)$-st derivative norm by $(C\sqrt{J/k})^{J+1}$. Compare with the difference of translates by $\pm R'$ divided by $2R'$. Taylor terms through $J$ cancel. The remainder is bounded by $\frac{(C\sqrt{J/k})^{J+1}}{(J+1)!} [(R')^J+64^{-J-1}\|\Delta\|_{\rm TV}]\le (C'c_1)^{J+1}/R'.$ Choose $c_1$, then $c_0$, small. Since $\log(CR')\lesssim\log(\ee k)$, $3u\|\Delta\|_{\rm TV}\le1$.

Replace the first block by $0.36$ plus independent noise of density $f$ and noise of law $\pi+R_0u\varsigma_i\Delta$, where the symmetric probability $\pi$ contains $3u|\Delta|$ with remaining mass at zero. Reverse signs for payment. The block lies in $0.36+[-1/32,1/32]$ and a split flip has total variation $O(u/\sqrt{kJ_*})$ after convolution. Every panel supplies at least $k$ copies of $f$, and convolution with further noise contracts total variation. Summing over at most $tk_+$ splits gives $O(tk_+u/\sqrt{lJ_l})=O(z/v)$. The bound on $\E|\sigma^\top y|$ in Lemma~\ref{lem:exposure} becomes $C(\sqrt n+z/v)$. For bounded $J_l$ the ordinary block suffices since $v\asymp v'$ when $k_+<n/2$. With $R_H=R_0=\min(\eta,3)$ for $\eta>2$ and a neutral second block, the ordinary information bound and this new bound force $z\gtrsim\min(n,\signcost(a))$ for $a$ larger than a sufficiently large multiple of $n^{-1/2}$.

To replace $v'$ by $v$ in \eqref{eq:qtest}, bounded $lJ_l/k_+$ needs only a constant adjustment. For large $lJ_l/k_+$ the ordinary bound suffices if $z\ge nv^2$ or $\theta\ge v$. Otherwise take $A=n^{-1/2}+z/(nv)$ using the interpolated first block. Since $z\gtrsim1$, $n^{-1/2}\lesssim v$, and $h_+v=u\sqrt{lJ_l}\lesssim1$ since $J_l$ large implies $u\le 1/l$ and $J_l\le l$, so $h_+\Delta=O(1)$. Use only $\gamma=8\Delta,e=0$ in both directions. The source second block stays neutral and the first block is the same on the two sides. Hence the entropy is still $O(zh_+\Delta^2)=O(z\min(h_+\Delta^2,\Delta))$ without a posterior covariance estimate for the interpolated noise.

For $a=O(n^{-1/2})$ the excess cost is $O(1+\sqrt n v)$. If $\sqrt n v$ is large and $z<c\sqrt n v$, then $\theta=0$ for a positive excess and $A_v(z)\lesssim n^{-1/2}$. This would give $zh_+/n\lesssim c h_+ v^2$ in contradiction to \eqref{eq:qtest} with $v$. The same argument applies when $\theta\le n^{-1/2}$. For $k_+\ge n/2$ we use $v=0$ and the ordinary information bound, including for the excess at $\eta>2$. Finally for $\varrho\ge d$ either $z\gtrsim\signcost(\varrho)$ or $\min(\sqrt{z/n},z/(nv))\lesssim \varrho$ with the usual convention at zero. In the latter case apply \eqref{eq:qtest} with $\theta\le \varrho$ and $Y\asymp y$, using the baseline at $d=1/4$. If $\varrho<n^{-1/2}$ then $\signcost(\varrho)\le1+\sqrt n v$ is already covered by the small-gap argument. This proves \eqref{eq:commLB} and completes \eqref{eq:baseLB}.

\para{Dependence on the Number of Bids.} To finish \eqref{eq:otherLB} for $m=1$, we bound the derivatives of the marginal likelihood in Appendix~\ref{ap:projection}, use them to compare two Gaussian experiments in Appendix~\ref{ap:quadratic} and transfer the comparison to bounded observations in Appendix~\ref{ap:transfer}. This gives the logarithmic term in $H_1(\varrho)$. For $m\ge2$, the construction in Appendix~\ref{ap:interpolation} gives \eqref{eq:otherLB} by hiding a profitable increase among higher bids. This proves the last bound in both cases.
\end{proof}

\subsection{Posterior Estimates}\label{ap:smalldual}
For the baseline bound \eqref{eq:baseLB} in Section~\ref{sec:necessary}, we prove $z\gtrsim L_\delta+s_\eta$. To account for rare large errors, we approximate the posterior by a product law on prescribed amplitudes and charge the residuals of unmatched small means to the selected panels.

\para{Markets and Posterior Size.} Set $c_0=12/25$, $R_H=51/25$, $a_0=uR_H$, $A=51u/8$, $b_0=-3u/4$, $\Lambda=\max(1,1/(32u))$. Use $B=n$, $\tau=(c_0-a_0)/(c_0+a_0)$, both forecasts $c_0$ and the increments of Appendix~\ref{ap:windowlower}. Use opposite parameters $x_j,-x_j$ in each pair, $|x_j|\le\Lambda$, and zero on a singleton. For local parameter $x$, multiply two independent counts by $8/25$. Their generating functions are $QF_{Ax}$ and $QF_{-Ax}$, where
\[
 Q=(1+t)/2,\quad T=t-1,\quad
 F_\lambda=Q^2+\lambda QT+(b_0+\lambda^2/2)T^2 .
\]
The means are $c_0\pm a_0x$. The first slope is below eight and samples never exceed $24/25+8u/1000$. The outer masses $1/4+b_0+\lambda^2/2\pm\lambda/2$ are at least $1/16$ since $|\lambda|\le51/128$. The middle mass $1/2-2b_0-\lambda^2>1/3$ ensures log concavity. Complete pairs satisfy
\[
 F_\lambda F_{-\lambda}=Q^4+2b_0Q^2T^2+(b_0+\lambda^2/2)^2T^4 .
\]

Under the dense law $P_*$ let $x_j=\sigma_j$ be independent fair signs. For $p=\lfloor n/2\rfloor$ and activation weights $y_i$, success requires $\sum_j\sigma_j(y_{2j-1}-y_{2j})\ge p-n/R_H\ge n/102-1/2$ by \eqref{eq:corr}. For large $n$, a fixed output meets this condition with probability at most $e^{-cn}$ over independent signs. Bounded $n$ is covered by Lemma~\ref{lem:bounded-counts} since $s_\eta\le n$.

Let $H_t$ be the history, $w_{t'}$ the signed split indicator in trial $t'$, $M_{t'}=\E_*[\sigma\mid H_{t'}]$ and $M=M_t$. A split flip changes one $F_\lambda$ to $F_{-\lambda}$. Under the reference $Q^2$ their difference $2\lambda QT$ has relative density $4\lambda$ times the conditional average of two fair signs. By exchangeability with the $k$ common fair coins the proof of Lemma~\ref{lem:coinmoments} gives second and fourth moments $O((u^2/k)^{a/2})$ for $a=2,4$, also relative to either law since the masses are comparable. For both columns multiply the two likelihood ratios, using independence and bounded ratios. Thus the entropy is $O(u^2/k)$. Intact pairs cost zero. Condition on all other signs, sum the costs $O(u^2d_{t'}/k_{t'})$ over trials and use Lemma~\ref{lem:exposure}. Thus $\E_*\|M\|^2\lesssim z$. Setting weights to zero on late paths, Lemma~\ref{lem:exposure} bounds expected absolute correlation by $\sqrt p+O(\sqrt{pz})$. For large $n$ and $z<cn$ with $c$ sufficiently small, timely success has probability at most $1/12$, hence $P_*(T>t)\ge1-\delta-1/12\ge7/12$. The posterior satisfies
\begin{equation}\label{eq:postsize}
 \E_*\|M\|^2\lesssim z,\qquad
 \sum_j\E_*M_j^4\lesssim z(z+1)/h,\qquad
 \sum_{t'\le t}\E_*\big[(u^2/k_{t'})(w_{t'}^\top(\sigma-M))^2\big]\lesssim z .
\end{equation}
For the second inequality reveal the other signs separately for each $j$. The enlarged posterior mean has martingale differences with conditional second and fourth moments at most $C(I/h) w_{t',j}^2$ and $C(I/h)^2 w_{t',j}^2$. Indeed the update is the difference of the two observation densities times $2p(1-p)$ divided by their mixture for prior probability $p$. Use the split moments above and bounded mass ratios. Expanding the fourth power, the linear term vanishes and $2|x\Delta^3|\le x^2\Delta^2+\Delta^4$. For the sum over coordinates use the sharper per-trial bounds with $u^2/k_{t'}$ in place of $I/h$ and $\sum_jw_{t',j}^2\le d_{t'}$. The accumulated expected squared means before trial $t'$ sum to $O(t'I)$, so the fourth-moment increment is at most $C(I/h)t'I+CI^2/h$. Sum and apply Jensen back to $M$. For the last inequality put $v_{t'}=\Var(w_{t'}^\top\sigma\mid H_{t'-1})$. The covariance of $w_{t'}^\top\sigma$ with the value count is $Av_{t'}$, unchanged on replacing the centered contrast by $w_{t'}^\top(M_{t'}-M_{t'-1})$. Conditional Cauchy--Schwarz gives, for $d_{t'}>0$, $\E_{t'-1}\|M_{t'}-M_{t'-1}\|^2\gtrsim \frac{u^2v_{t'}^2}{d_{t'}(k_{t'}+u^2v_{t'})}.$ For $v_{t'}\ge d_{t'}$ this controls $(u^2/k_{t'})v_{t'}$ since $d_{t'}/v_{t'}+u^2d_{t'}/k_{t'}\le2$. Otherwise that quantity is at most $I$. Sum by orthogonality and project onto the larger terminal history.

\para{Comparing a Fixed Action.} In this comparison alone write $h=\max(1,h_k)$, so $u^2h/k\le I$ even at $k=n$. For the value count $Y$ at a fixed action let $Z=|y-\E_\sigma Y|/\sqrt k$, $U$ the split and $V$ the complete pairs. Put $\chi=w^\top(x-\sigma)$. There is a mean-zero score $G$ under the true signs with second moment $O(a_0^2/k)$ such that
\begin{equation*}
 \log\frac{P_\sigma(y)}{P_x(y)}
 \le-\chi G+\frac{Ca_0^2}{k}\left[\chi^2+(1+Z^4)
 \left(h+\sum_{j\in U}x_j^2+k^{-1}\sum_{j\in V}x_j^2\right)\right].
\end{equation*}
Designate $J=\lceil k/2\rceil$ fair coins with sign sum $S_J$. Put $b=A\chi/J$ and $G=(2A/J)\E_\sigma[S_J\mid Y=y]$. If $|b|>1/4$, both the log ratio and $|\chi G|$ are $O(k)$ by bounded mass ratios and $A|\chi|\lesssim k$, while $A^2\chi^2/k\gtrsim k$. Otherwise shift these coins to $1/2+b$. Conditional Jensen and $\log(1+2bs)\ge2bs-Cb^2$ for $s=\pm1$ bound the log ratio of the shifted to original law below by $\chi G-CA^2\chi^2/k$.
The score is centered with second moment at most $4A^2/J$. For $k=1$ the remaining equal-mean change below is bounded directly by its coefficients since all masses are bounded below.

We record a coefficient bound for the remaining steps. For $k\ge2$ there are $\lfloor k/2\rfloor\asymp k$ untouched fair coins. Neutralizing up to four other count units to fair coins changes probabilities within constant factors. Replacing $a\le4$ neutral factors $Q$ by $T$ multiplies the coefficient at $y$ by $2^a$ times the conditional product mean of $a$ distinct fair signs. Given their group's sum $s$ among $N$ fair signs this mean is $P_a(s)/(N)_a$, where $P_0=1,P_1=s$ and $P_{a+1}=sP_a-a(N-a+1)P_{a-1}$ by separating repeats. Thus the multiplier is at most $C_a(1+Z'^a)k^{-a/2}$ in absolute value, with $Z'=|y-\E_\sigma Y-A\chi|/\sqrt k$. Indeed the remaining count is log concave by convolution, so the conditional fair count increases stochastically with $y$ by the likelihood ratio order. Its complement does too. Hence the conditional quantiles move by at most one per unit. Couple to an unconditional total by the same quantile and use the bounded-sum moment bound. Neutralization changes the mean by $O(1)$.

Move the split parameters $\lambda_i$ linearly from their signed initial values to their signed targets and $b$ linearly to zero. Then $\sum_i\dot\lambda_i=-J\dot b=A\chi$. All $J$ shifted coins are interchangeable. Pairing their derivative with each split derivative leaves, per unit of $\dot\lambda_i$, the factor $F'_{\lambda_i}(Q+bT)-F_{\lambda_i}T = bQT^2+(b\lambda_i-b_0-\lambda_i^2/2)T^3$.
Here the prime denotes differentiation in $\lambda_i$. The absolute coefficients summed with $|\dot\lambda_i|$ are $O(A^2(h+\sum_U x_j^2))$ by Cauchy--Schwarz, $|b_0|\lesssim A$ and $|\dot\lambda_i|\le A(1+|x_i|)$. The multiplier bound therefore charges this log change at most $CA^2(h+\sum_U x_j^2)(1+Z'^2)/k$. Finally move the complete pairs. Only the fourth power changes, at cost at most $CA^2(1+x_j^2)(1+Z'^4)/k^2$ per pair. Substitute $Z'\le Z+A|\chi|/\sqrt k$. The extra terms are absorbed by $CA^2\chi^2/k$ since $A|x_j|\lesssim1$ and $A|\chi|\lesssim k$. This proves the log likelihood bound for value. For payment use the opposite shift and score. Add the two log bounds, using their combined score and the maximum of the two standardized deviations for $Z$.

\para{Fitting the Posterior.} For a fixed product prior $\Pi$, allow a terminal product law $\nu$ with coordinate means $V_j\in\{0,M_j\}$ and second moments at most $Cg$, $g\ge1$. At fixed history the dense log likelihood is at most the posterior average of the conditional log likelihood. Jensen bounds the comparison log likelihood below by its $\nu$ average minus $\KL(\nu\Vert\Pi)$. Subtracting and averaging gives
\begin{equation}\label{eq:fit}
 \KL(P_*^t\Vert P_\Pi^t)
 \lesssim \E_*\KL(\nu\Vert\Pi)+zg+\sum_{t'\le t}\E_*\big[(u^2/k_{t'})(w_{t'}^\top(V-M))^2\big].
\end{equation}
Indeed the score sum $\sum_{t'} w_{t'}G_{t'}$ has second moment $O(z)$ conditionally averaged over the true experiment. The term with $\sigma$ has mean zero, and the term with $V$ costs $O(z)$ by \eqref{eq:postsize}. For the quadratic term use \eqref{eq:postsize} and the product variance bound $Cgd_{t'}$ in trial $t'$. For the remaining term, apply the bound $Cg$ on each second moment under $\nu$ before averaging $Z^4$, then sum $u^2\max(1,d_{t'})/k_{t'}\le I$ per trial.

For the point mass at zero take $V=0$. Since $(w_{t'}^\top M)^2\le d_{t'}\min(h_+,\|M\|^2)$, the entropy is $O(z(1+\min(h_+,z)))$. Comparing the late probabilities $7/12$ or more and at most $\beta$ gives $z\gtrsim\psi$ when $z<cn$, including the infinite exponent by absolute continuity. In the reverse direction compare the zero-label experiment to an independent random orientation, including that orientation in both histories. The same fixed-action bound starting at zero has mean score term zero and average $\chi^2\le d_{t'}$. Thus the reverse entropy is $O(z)$. In the zero experiment the event of stopping on time below the correlation threshold has probability at least $1-\beta-e^{-cn}$, as the orientation is independent of the output. In the dense experiment it has probability at most $\delta$. For large $n$ the gap is bounded below even at $\delta=\beta=1/3$, so binary relative entropy gives $z\gtrsim L_\delta$ (Pinsker for bounded exponents).

For $0<R=\min(1,\eta^2)$ put $\rho=R/128^2$. On the grid $j/J$, $|j|\le J=\lceil C_0/\sqrt\rho\rceil$, put masses proportional to $\exp(-4j^2)$. Its product lies outside $\sum x_j^2\le2\rho n$ with probability at most $\exp(-n)$, using the exponential moment at $J^2$. The latter set belongs to $\cG_\eta$. Fit every $M_j$ by adjacent grid points, mixing the whole prior and the first signed grid point for $|M_j|<1/J$. Convexity for large entries and chi-square for small ones give cost $CM_j^2/R$. Thus \eqref{eq:fit} and the late event imply $z\gtrsim R \bar L_\beta$, proving the remaining claim for $L_\beta\ge n$ or $\eta\ge 2^{-10}$.

\para{Intermediate Exponents.} Let $L_\beta\le n$, $H=h_+$, $g=\min(\sqrt{L_\beta},H,\Gamma)$, $s=L_\beta/g$ with $\Gamma,W$ from Appendix~\ref{sec:coef}. If $g=\min(\sqrt{L_\beta},H)$ or $gR$ is bounded below, the preceding bounds suffice. Otherwise suppose $z\le c s$ and set $v_0=\sqrt{g/H},\quad v_1=\min(1,\sqrt{s/(hR)}),\quad D_1=c_2\log(\ee+1/(gR))/g,\quad \lambda=L_\beta/(\rho n)$.
Then $g\ge G_0$ and $\Phi_R(v_0/u),\Phi_R(Rng/(sH))\le g$. Indeed for $x$ the argument of $\omega$ in $G_1$ or $G_2$, $w=gR<1$ satisfies $xw^{1+\nu}\ge\log(1+x)\ge\log(1+xw^\nu)$ with $\nu=1/2$ or $2$, respectively. For small $c_2$ and then small $gR$, $R\le D_1\le g,\quad D_1\le\Lambda v_0,\quad D_1\le Rn v_0^2/s,\quad \Phi_R(D_1)\lesssim g$.
Indeed, for $gR$ sufficiently small the strictly concave function $t\mapsto\log(1+t/(gR))-t$ vanishes at zero and is positive at $\log(1/(gR))$. Thus $\Phi_R(x)\le g$ for $x>0$ implies $gx\ge\log(1/(gR))$. Apply this to $v_0/u$ and $Rng/(sH)$ and take $c_2\le1/2048$ sufficiently small. The bound on $G_0$ bounds $D_1$ by $g$, and direct substitution gives the last inequality. In particular $\lambda D_1/v_0^2\lesssim g$ even when $\lambda$ is large.

Use half the grid prior above. Give each additional pair $\pm x$ total mass $c_3 w_x\rho e^{-\lambda x^2}/x^2$, and put the remaining mass at zero. Write $A=D_1/v_0$. Use the following lists, adding the masses of coincident atoms.
\begin{itemize}
\item[$\bullet$] If $D_1\le1$, start at $\sqrt{D_1}$ and double up to one, taking the last point exactly at one. Use weights $2^{-j}$ starting at $j=0$. If $D_1>1$ this list is empty.
\item[$\bullet$] If $A\ge\sqrt{D_1}$, include $A$ with weight one. Also include $A/2^j$ for positive integers $j$ with $A/2^j\ge g/v_1$. When this latter list has $N>0$ entries give each weight $1/N$.
\end{itemize}
Indeed $g/v_1\ge\sqrt{D_1}$, $A\le\Lambda$, and $N\le1+\log_2(v_1/v_0)\lesssim\log(\ee W/R)$ by $(v_1/v_0)^2\le\min(H/g,Hs/(hgR))\le W/R$, so $\log(1+N)\lesssim g^2$. Each added squared amplitude is at least $D_1\ge R$, and the total weight is bounded. Since $\lambda\rho\le1$, the grid contributes at most $C\lambda/J^2$ to the excess exponential moment and the atoms at most $c_3\lambda\rho\sum w_x$. Choose $C_0$ large and $c_3$ small. Thus $\E_\Pi e^{\lambda x_j^2}\le1+\lambda\rho$ and the probability of leaving $\cG_\eta$ is at most $e^{-L_\beta}$.

For $v=|M_j|<v_0$ leave the prior unchanged. The last term in \eqref{eq:fit} then costs at most $Czg$ since $d_{t'}^2v_0^2\le d_{t'}g$. For $v>v_1$ use the grid, costing in total expectation at most $Cz(z+1)/(hRv_1^2)\lesssim z$ by \eqref{eq:postsize} when $v_1<1$. In the middle mix the prior with a same-sign atom $x\ge v$ of weight $v/x$. The second moment is at most $\rho+vx$ and the entropy price at most $(v/x)\log(1+Cvx/(w_x\rho))+\lambda vx$. If $v\ge\sqrt{D_1}$ then $D_1\le1$ since $v\le1$. The first list gives $v\le x\le2v$ with $w_x\gtrsim\sqrt{D_1}/v$. The cost is $O((g+\lambda)v^2)$ by $\Phi_R(D_1)\lesssim g$ and $\log(v/\sqrt{D_1})\lesssim gv^2$. Otherwise $v_0\le v<\sqrt{D_1}$, so $A>\sqrt{D_1}$. This case covers the whole middle range when $D_1>1$. Use $x=A$ if $vA\le g$. If $vA>g$, take the smallest point among $A$ and its halvings that is at least $g/v$. Then $g\le vx\le2g$. Both choices satisfy $x\ge v,\quad D_1\le vx\le2g,\quad \lambda vx\le(\lambda D_1/v_0^2)v^2\lesssim gv^2$.
The log term costs $O(v^2\Phi_R(D_1))$ plus at most $(v^2/g)\log(1+N)$ for a halving. The second moments are $O(g)$ in every case. Equations~\eqref{eq:postsize} and~\eqref{eq:fit} now bound the entropy by $Cz(g+\lambda)$. The common late event has probabilities at least $7/12$ and at most $2e^{-L_\beta}$. Hence $z\gtrsim L_\beta/(g+\lambda)\asymp\min(s,nR)$, with bounded exponents covered by $L_\delta$. This proves the verification part of \eqref{eq:baseLB}.

\subsection{Likelihood Derivatives}\label{ap:projection}
For the one-bid bound \eqref{eq:otherLB} in Section~\ref{sec:necessary}, conditioning on labels can lose the logarithmic factor. Repeated measurements can give a large Gram eigenvalue even with short columns. We control marginal likelihood curvature by replacing $\sigma$ with $-3\sigma$ and projecting one of two identical factors onto same-sign columns of a random partition. A rare amplitude absorbs large scores.

We fix the seed and a finite horizon. Let $H=Y^0=A^0X+N^0$ be the raw Gaussian history with predictable rows, independent standard Gaussian innovations and zero signal rows after stopping. Put $B^0=(A^0)^\top A^0$, $Z^0=(A^0)^\top(Y^0-A^0X)$. Write $b_i=B^0_{ii}$ and $w_i=Z_i^0$. Let $q>0$ be sufficiently small and $M\ge2$ fixed. For $q/2\le p\le2Mq\le1/2$, give each coordinate independently the law
\begin{equation}\label{eq:mix}
 \mu_{p,\upsilon}=(1-\epsilon)[(1-p)R_1+pR_3]+\mu_{\rm aux}(\upsilon),\qquad 0\le\epsilon\le1/2,
\end{equation}
where $R_a$ assigns equal probabilities to $\pm a$ and the auxiliary measure is independent of $p$ and has fixed mass $\epsilon$. Keep branch labels even for overlapping atoms. Write $D_{\rm all}$ for ordinary coordinates (the $R_1$ branch). Let $\mathcal L$ be the marginal log density. We use $K=C\exp(C\alpha)$ with constants allowed to increase. Put $A_*=100$, $\ell=\log(1/q)$ and $T_*=\ell/(A_*-2)$. We bound the negative curvature by a sum over ordinary coordinates.

\begin{lemma}[Curvature of the marginal log density]\label{lem:curvature}
For the Gaussian history $H$ with prior \eqref{eq:mix}, if $3b_i\le\alpha$ for every $i$ and $\tr B^0\le Cz$ on every path, then
\begin{equation}\label{eq:curv}
 -\mathcal L_{pp}(H)\le K\,\Phi(H),\qquad
 \Phi(H)=\E\!\left[\sum_{i\in D_{\rm all}}
 (b_i+w_i^2)\min\{e^{A_*|w_i|},q^{-1}e^{2|w_i|}\}\mid H\right].
\end{equation}
\end{lemma}

We first derive a representation for the hidden coordinates. We then give two Gaussian identities and a partition bound. In Appendix~\ref{ap:quadratic} we use them to finish the proof of Lemma~\ref{lem:curvature}.

\para{Revealing Large Residuals.}
Add independent copies $Y^j=A^0X+N^j$ for $j=1,3$ at the realized rows and write $Z^j=(A^0)^\top N^j$. The statistic
\[
 R=Z^0+Z^1-2Z^3=(A^0)^\top(Y^0+Y^1-2Y^3)
\]
depends only on observations. On the complement of $\mathcal I=\{i:|R_i|\le T_*\}$ reveal the branch, amplitude and sign. For this enlarged history $H^+$ with log density $\widetilde{\mathcal L}$,
$-\mathcal L_{pp}=\E[-\widetilde{\mathcal L}_{pp}\mid H]-\Var(\widetilde{\mathcal L}_p\mid H)$.
At fixed observations the revealed set is fixed, so there is no selection derivative. In the enlarged likelihood the prior factors on revealed positions separate from the sum over the other labels. We first bound the negative curvature of this latter factor, denoting its log by $\mathcal L^{\rm hid}$.

Set $D=D_{\rm all}\cap\mathcal I$. Given $H^+$, average over the posterior of $D,X_{D^c}$ by $\E_+$ and then over remaining signs $\sigma=X_D$ by $\pi$. Stack the three designs on $D$ as $A$ with columns $a_i$, Gram matrix $B$ and diagonal $\alpha_i=3b_i$. Set $Z=Z^0+Z^1+Z^3$ on $D$.

\para{Deleting a Sign.} Put $W=Z+\mathrm iG$ for independent $G\sim N(0,B)$ and average over $\pi,G$ by $\mathcal T$. At a fixed history, a shift $v$ has likelihood ratio $\exp(v^\top Z-v^\top Bv/2)=\E_G\exp(v^\top W)$. Thus $L_i=\sigma_i e^{-\sigma_i W_i}$ satisfies $\mathcal T(L_iU)=0$ for exponential polynomials $U(W)$ with no explicit $\sigma_i$. Indeed for $U=e^{v^\top W}$ the shift first deletes coordinate $i$ then adds $v$, cancelling the exterior signs. Extend by linearity and differentiation.

Put $f_s(x)=e^{-4sx}-1$, $F_i=f_{\sigma_i}(W_i)$ and $F=\sum_{i\in D}F_i$. Replacing $R_1$ by $R_3$ is the shift $-4\sigma_i$ at an ordinary position. Two derivatives act on distinct positions, so
\[
 (1-p)\mathcal L^{\rm hid}_p=\mathbb E_+\mathcal TF,\qquad
 (1-p)^2(\mathcal L^{\rm hid}_{pp}+(\mathcal L^{\rm hid}_p)^2)
   =\mathbb E_+\mathcal T\left(F^2-\sum_i F_i^2\right).
\]
Jensen gives
\begin{equation*}
 -(1-p)^2\mathcal L^{\rm hid}_{pp}
 \le\mathbb E_+\left[(\mathcal TF)^2-\mathcal TF^2+
                         \mathcal T\sum_i|F_i|^2\right].
\end{equation*}
Write $D_0=K\E_\pi\sum_i(\alpha_i+Z_i^2)e^{10|Z_i|}$. Gaussian second moments bound the diagonal term inside the brackets by $D_0$. We must compare the first two squares without putting a conjugate on $F$.

\para{Two Gaussian Identities.} For independent standard real Gaussian vectors $G',G''$ let $\xi=(G'+\mathrm iG'')/\sqrt2$, $\zeta_i=a_i^\top\xi$. Any real-coefficient exponential polynomial $C$ with $\mathcal TC=\mathcal TF$ satisfies
\begin{equation}\label{eq:copy}
 (\mathcal TF)^2\le
 \mathcal T\mathbb E_\xi[C(W+\zeta,\sigma)C(W+\bar\zeta,\sigma)].
\end{equation}
Indeed the right side is $\E_\pi(\E_G C(W,\sigma))^2$. On two exponentials the factor $\exp(v^\top Bw)$ from $\xi$ cancels the cross term from the shared $G$. We also use, for analytic exponential polynomials and an independent copy $\xi'$,
\begin{equation}\label{eq:decouple}
 \mathbb E_\xi|\textstyle\sum_i u_i(\xi)v_i(\xi)|^2
 \le\mathbb E_{\xi,\xi'}|\textstyle\sum_i u_i(\sqrt2\xi)v_i(\sqrt2\xi')|^2 .
\end{equation}
Condition on $(\xi+\xi')/\sqrt2$. Positive analytic moments of the independent difference vanish, so conditional Jensen gives the inequality.

\para{Random Partition.} Split ordinary indices independently and fairly into $U,V$. Then $F_U=2\sum_{i\in U} F_i$ and $F_U^2$ average to $F$ and $F^2+\sum_iF_i^2$. In Jensen's bound on $-(1-p)^2\mathcal L^{\rm hid}_{pp}$, apply \eqref{eq:copy} to $F_U$ and compare with $\mathcal TF_U^2$ on average.

For each $\nu=\pm1$ restrict the second group to $S=\{j\in V:\sigma_j=\nu\}$. For an independent standard normal vector $N^2$ use the sign-independent weights $Z^2=(A^0)^\top N^2,\quad W^\flat=Z^0-Z^1+Z^2=(A^0)^\top(Y^0-Y^1+N^2), \quad d_j=\sech(8W^\flat_j)$.
Let $r_\nu(t)=(e^{2\nu t}-1)/(2\nu)$ and $\kappa_i=r_\nu(\sqrt2\zeta_i)$ in the second Gaussian space of \eqref{eq:decouple}. Their Gram entries are $(e^{8B_{ij}}-1)/4$. Put $\lambda=64(1+(e^{8\alpha}-1)/4),\quad P=(\lambda\,\mathrm{Id}+\sum_{j\in S} d_j \kappa_j \kappa_j^*)^{-1},\quad T_{ij}=\kappa_i^*P \kappa_j .$ The real symmetric matrix $T$ has $|T_{ij}|\le1/64$, $T_{ii}\le K\alpha_i$ and $T\diag(d\ind_S)T\preceq T$. For $R_i=\lambda P\kappa_i$, $\operatorname{Gram}(R)\preceq\lambda T$ and $\|R_i\|^2\le K\alpha_i$.

For $x=W+\zeta$ put $Q_i^\nu(x)=\sigma_i e^{(\nu-\sigma_i)x_i}$ and $r_i=r_\nu(\zeta_i)$ inside each $\nu$ term. Direct substitution gives
\begin{align*}
 Q_i^\nu(x)&=L_i e^{\nu W_i+2\nu\zeta_i}-2\ind_{\{\sigma_i=\nu\}}r_i,\\
 f_{\sigma_i}(x_i)-2\sum_\nu\nu e^{-4\nu x_i}Q_i^\nu(x)
 &=F_i-4e^{-4\sigma_i x_i}r_{\sigma_i}(\zeta_i)^2
     -2L_i\sum_\nu\nu e^{-3\nu W_i-2\nu\zeta_i}.
\end{align*}
Denote the left side of the second line by $g_i(x)$. A superscript $+j$ forces $j$ into $S$. With $\E_2$ over $N^2$ alone set $C(x,\sigma)=2\sum_{i\in U}g_i(x) +2\sum_{\nu=\pm1}\sum_{i\in U,j\in V} e^{-4\nu x_i}Q_i^\nu(x)Q_j^\nu(x) \E_2[d_j T_{ij}^{+j}].$ At $x=W$ the added terms vanish under $\mathcal T$ by deletion. In the pair term the matrix coefficient uses neither explicit sign. Thus $\mathcal TC=\mathcal TF_U$.

\para{Rank-One Update.} Flipping a sign in $U$ changes one summand. Flipping a sign in $V$ gives a rank-one update.

Expand $C(W+\zeta,\sigma)-F_U=\sum_E L_E U_E$ with $L_E=\prod_{i\in E}L_i$ and $U_E$ free of explicit signs in $E$. The sets $E$ contain at most one member of either group. In \eqref{eq:copy} the cross term with $F_U$ costs $O(D_0)$. Indeed analytic averaging sets $\zeta=0$. A mark in $V$ then vanishes by deletion. A single mark $i\in U$ can interact only with $F_i$, and its coefficient is bounded by $C|W_i|e^{3|Z_i|}$.

For the remaining product it suffices to bound
\begin{equation}\label{eq:differences}
 C_0\,\mathcal T\sum_{E,J}\exp(2\textstyle\sum_{i\in E}|Z_i|)
 \E_\xi\|\partial_J^\sigma U_E\|^2 .
\end{equation}
Here $J$ is disjoint from $E$ and contains at most one index from each group. For a product with marks $E,E'$ expand the first coefficient in the explicit signs of $J=E'\setminus E$ at fixed $W$. Deletion kills all terms missing any sign of $J$, leaving the mixed half-difference times those signs. Do the same for the second coefficient and use $2|ab|\le |a|^2+|b|^2$. Given $E,J$ there are at most four possible $E'$. If $E$ already contains an index of $U$, its coefficient uses no explicit sign from $U$, so $E\cup J$ contains at most one index of $U$ in a nonzero term.

\para{The Four Coefficients.} Fix $\nu$. Before averaging in $N^2$ write $Y_i=e^{-4\nu x_i}r_i$, $U_\nu=\{i\in U:\sigma_i=\nu\}$. The single-index part of $2g_i$ containing $L_i$ costs $O(D_0)$ by the same bound as for the cross term, now using the Gaussian moments of $\zeta_i$. The rest is shown below. The last column gives the factor in the Hilbert norm after \eqref{eq:decouple}, apart from constants and the displayed endpoint exponentials. Let $y_i$ denote $Y_i$ evaluated with $\sqrt2\zeta$ in the first space, so $\|y_i\|^2\le K\alpha_i e^{8|Z_i|}$.
\[
\begin{array}{c|l|l}
 E & U_E\ \text{for this sign} & \text{factor}\\ \hline
 \emptyset &-8\sum_{i\in U_\nu}Y_i(r_i-\sum_{j\in S}T_{ij}d_j r_j)
    &\mathcal A=\sum_{i\in U_\nu} y_i\otimes R_i\\
 \{i\}&-4e^{-3\nu W_i-2\nu\zeta_i}\sum_{j\in S}T_{ij}d_j r_j & \kappa_i-R_i\\
 \{j\}&-4e^{\nu W_j+2\nu\zeta_j}d_j\sum_{i\in U_\nu}T_{ij}^{+j}Y_i &d_j c_j^{+j}\\
 \{i,j\}&2e^{-3\nu W_i+\nu W_j-2\nu\zeta_i+2\nu\zeta_j}d_jT_{ij}^{+j}
    &d_j T_{ij}^{+j}
\end{array}
\]
Here $i\in U,j\in V$ and $c_j=\sum_{i\in U_\nu}T_{ji}y_i$. The first row uses $\kappa_i-\sum_{j\in S}T_{ij}d_j \kappa_j=R_i$.

\para{Averaging the Partition.} The following bound holds for arbitrary vectors $y_i$ fixed before the fair partition, also after tensoring them with vectors whose norms share a common bound.
\begin{equation}\label{eq:inner}
 \E_{U,V}\left[\lambda^{-1}\|\mathcal A\|^2+\sum_{j\in S}d_j\|c_j\|^2\right]
 \le 4\sum_{i:\sigma_i=\nu}d_i^{-1}\|y_i\|^2 .
\end{equation}
Indeed the left side before averaging is $\|\sum_{i\in U_\nu}y_i\otimes P^{1/2}\kappa_i\|^2$ by the definition of $P$. Replace $U_\nu$ by $S$ plus their signed difference. On $S$, the map with columns $\sqrt{d_i}P^{1/2}\kappa_i$ has norm at most one. On the difference, first bound $P\preceq\mathrm{Id}/\lambda$ and then average the independent fair signs. Only $\sum_i\|\kappa_i\|^2\|y_i\|^2/\lambda$ remains, over $\sigma_i=\nu$. This proves \eqref{eq:inner}.

\para{Differences.} A half-difference at $i\in U$ just picks out $y_i$ in a sum over $U_\nu$, up to a signed factor $1/2$. For $a\in V$ write $+$ and $-$ for insertion and removal at $a$, leaving any forced $j$ in place. Rank-one inversion gives
\begin{equation*}
 T^-_{ij}-T^+_{ij}=\frac{d_a T^+_{ia}T^+_{aj}}{1-d_aT^+_{aa}},\qquad
 R^-_i-R^+_i=\frac{d_a T^+_{ia}R_a^+}{1-d_aT^+_{aa}} .
\end{equation*}
The denominators are at least $63/64$. Summing with $y_i$ replaces $T^+_{ia}$ by $c_a^+$ for the corresponding changes of $c_j$ and $\mathcal A$. No iterated update is needed.

\subsection{Likelihood Comparison}\label{ap:quadratic}
For the single-bid bound \eqref{eq:otherLB} in Section~\ref{sec:necessary}, we compare the laws of the Gaussian observations under two error distributions. We first sum the differences in \eqref{eq:differences} over the two groups in the random partition to finish the proof of Lemma~\ref{lem:curvature}. We then use the curvature bound \eqref{eq:curv} to control relative entropy in both directions.

\begin{proof}[Proof of Lemma~\ref{lem:curvature}]

With no index of $V$ in $E\cup J$, \eqref{eq:inner} handles $\mathcal A$. A single index $i$ in $U$ costs at most $K\alpha_i e^{10|Z_i|}$ since both $\kappa_i$ and $R_i$ have squared norm at most $K\alpha_i$.

\para{Summing over the Second Group.} Let $D_V=(E\cup J)\cap V$ be nonempty. It contains one index $a$ or two distinct indices $a,j$, in which case $a$ is the difference index. Before squaring, Cauchy--Schwarz gives
\begin{equation*}
 \|\E_2 B_*\|^2\le K\E_2\!\left[\exp(-20\textstyle\sum_{f\in D_V}|Z_f^2|)\|B_*\|^2\right]
\end{equation*}
for any of the coefficients $B_*$ since the opposite exponential moment is bounded by $K$.

In the posterior sum flip the signs on $D_V$ to $\nu$, so that the matrices with the indicated indices inserted are precisely those of the new state. At most four original states give this state. The posterior mass ratio is at most $K\exp(2\sum_{f\in D_V}|Z_f|)$ by the Gaussian likelihood, and every coordinate of $Z$ changes by $O(\alpha)$. We use the new coordinates below. Define $W_{aj}=d_j|T_{aj}|^2$ if $j$ is present and $W_{aj}=1$ otherwise. Apply the rank-one updates for $T$ and $R$ to the four rows. Including the weights in \eqref{eq:differences} and the exponential weight from Cauchy--Schwarz, we bound the squared contributions by
\[
 K\prod_{f\in D_V}\left[d_f e^{6|Z_f|-20|Z_f^2|}\right]\,
 d_a W_{aj}
 \begin{cases}
 \|c_a\|^2,& (E\cup J)\cap U=\emptyset,\\
 e^{10|Z_i|}|T_{ia}|^2,&(E\cup J)\cap U=\{i\}.
 \end{cases}
\]
Here an inner sum $c_a$ still uses the original $y_i$. The exponent six allows two each for deletion, the endpoint exponential and the posterior ratio. An extra $R_a$ has norm at most $K$. A marked first-group index either selects a summand $y_i$ or carries the factor $e^{-3\nu W_i}$, which explains the second line.

Since $Z=W^\flat+(2Z^1+2Z^2+Z^3)-3Z^2$, each bracket is at most $2\exp(6|2Z_f^1+2Z_f^2+Z_f^3|)$. Sum the two exponential signs per endpoint. Returning to conditioning on $H,X$ tilts $(N^1,N^2,N^3)$ by $(2v,2v,v)$, where $v=\sum_{f\in D_V}\pm6a_f^0$ and $a_f^0$ is column $f$ of $A^0$. This costs $e^{9\|v\|^2/2}\le K$. Both $W^\flat$ and $R$ stay fixed, so neither the weights nor the membership of $\mathcal I$ changes. The preceding posterior flips at fixed observations also preserve the revealed labels.

Together the sign change and tilt multiply $y_i$ in $c_a$ by $e^{\langle a_i^0,t\rangle}$ with a common $\|t\|\le C\sqrt\alpha$ for each set of marks. To sum before choosing $t$, put $\mathcal E(x)=(x^{\otimes f}/\sqrt{f!})_{f\ge0}$. Its inner products are $e^{\langle x,y\rangle}$. Thus a single replacement $y_i\mapsto y_i\otimes\mathcal E(a_i^0)$ bounds all these squared norms up to $K$ by contraction against $\mathcal E(t)$. It remains independent of the partition.

Now sum over $j\in S$ if present, using $\sum_{j\in S}d_j|T_{aj}|^2\le T_{aa}\le1/64$. Sum over $a\in S$ using \eqref{eq:inner} for the first line and $\sum_{a\in S} d_a|T_{ia}|^2\le T_{ii}\le K\alpha_i$ for the second. All cases therefore cost at most $K\sum_i d_i^{-1}(\alpha_i+Z_i^2)e^{10|Z_i|}$. Given $H,X$, the three fresh coordinates $Z_i^j$ are independent normals of variance $b_i$. For $s=|w_i|$, using $d_i^{-1}\le e^{8|W_i^\flat|}$ and dropping the indicator of $\mathcal I$ gives a conditional bound $K(b_i+s^2)e^{18s}$ per ordinary position by Gaussian exponential moments. On $\mathcal I$, $s\le T_*+|Z_i^1-2Z_i^3|$. Replacing $16s$ in the exponent by this bound times sixteen and using $16T_*\le\ell$ yields $K(b_i+s^2)q^{-1}e^{2s}$. Take the smaller bound.

\para{Revealed Positions.} The negative curvature of a revealed prior factor is $1/(1-p)^2$, $1/p^2$ or zero on the ordinary, triple or auxiliary branch. Given $H,X$, its reveal probability is $\pi_T(w,b)=\Prob(|w+\sqrt{5b}\,G|>T_*)$ for $G\sim N(0,1)$, $w=w_i$, $b=b_i$. After averaging the copies, replace $3\sigma$ by $\sigma$ in the original posterior sum. In ordinary coordinates the triple-to-ordinary mass ratio is $[p/(1-p)]e^{2\sigma w-2b}$ and the triple residual is $w-2\sigma b$. The charge per ordinary position is thus at most
\[
 C\pi_T(w,b)+Cq^{-1}e^{2s}\pi_T(w-2\sigma b,b).
\]
For $a=0,\pm2$ we have $\pi_T(w+ab,b)\le K(b+s^2)\min\{1,e^{(A_*-2)(s-T_*)}\}$. For $s\ge1$ or $b\ge1/8$ use the trivial bound and two exponential moments. Otherwise $T_*\ge2$ forces $|\sqrt{5b}G|>3/4$ on the event, so the same estimates with an extra factor $C bG^2$ supply the factor $b$. Since $q^{-1}e^{-(A_*-2)T_*}=1$, conditioning back on $H$ proves \eqref{eq:curv}.
\end{proof}

\para{A Bounded Comparison Direction.} Set $S=17/8$. We construct a symmetric signed measure $\nu$ of mass zero on $[-S,S]$ with $\|\nu\|_{\rm TV}\le C e^{(1-\theta)\ell}$ for a fixed $\theta>0$, using total absolute mass. For $s=|w|$ and $b\ge0$ we need
\[
 \int e^{tw-bt^2/2}\,\dd\nu(t)
 \ge C^{-1}e^{-Cb}(b+s^2)\min(e^{A_*s},e^{\ell+2s})-Ce^{Cb}b .
\]
Choose $\theta$ small, then $D_*$ large and finally $\ell$ sufficiently large. Set
\[
 N=\lfloor(1-\theta)\ell/D_*\rfloor,\quad
 \nu=\sum_{j=1}^N e^{D_*j}\nu_j,\qquad
 \nu_j=2^{-2j}\sum_{i=0}^{2j}(-1)^i\binom{2j}{i}\delta_{-S+iS/j}.
\]
Each direction has zero mass and unit absolute mass, giving the claimed norm. By symmetry take $w=s$. Write $f(t)=e^{ts-bt^2/2}$ and $D_j=\int f\,\dd\nu_j$. Repeated integration yields
\[
 D_j=2^{-2j}\int_{[0,S/j]^{2j}}f^{(2j)}(-S+\textstyle\sum_i t_i)\,\dd t_1\cdots\dd t_{2j} .
\]
The derivative divided by $f$ is the monic polynomial $P_{2j}(s-bt)$ with $P_0=1,P_1=x,P_{k+1}=xP_k-kbP_{k-1}$. These are characteristic polynomials of tridiagonal matrices with zero diagonal and off-diagonals $\sqrt{ib}$. The row sums bound all roots in absolute value by $2\sqrt{2jb}$. For $s\ge C_0(b+\sqrt{bj})$, comparison with the derivative at $b=0$ therefore gives
\[
 D_j\ge 2^{-2j}e^{-bS^2/2}\sinh^{2j}(Ss/(2j)).
\]
This is at least $e^{Ss-C_3j-C_3b}$ for $s\ge j$, and at least $ce^{-Cb}s^2$ for $j=1$.

All remaining indices together lose at most $Ce^{Cb}b$. Indeed, if $s<C_0(b+\sqrt{bj})$ and $j\le b$, then $s\le2C_0b$ and the total variation bound for each $\nu_j$ suffices. For $j>b$, $s\le2C_0\sqrt{bj}$, so the same root bound gives
\[
 |D_j|\le e^{Ss}\left[\frac{S}{2j}(s+Sb+2\sqrt{2jb})\right]^{2j}\le(C_4 b/j)^j .
\]
The weighted sum is at most $e^{C_4 e^{D_*}b}-1$. If $s<C_5(b+\sqrt b)$ the error term already covers the desired positive part. Otherwise choose $C_5$ large enough that the positive estimate holds at $j=1$ and at every $j\le s$, with $b+s^2\lesssim s^2$. Use $j=1$ for $s<1$ and $j=\lfloor s\rfloor\ge s/2$ for $1\le s\le N$. Large $D_*$ then gives the required $e^{A_*s}$ bound. For $s\ge N$ the term $j=N$ contributes at least $\exp(Ss+(1-2\theta)\ell-D_*-C_3b)$ when $D_*\ge C_3/\theta$. Put $\lambda=(S-2)/2$ and $2\theta<\lambda/(A_*-2)$. Comparing slopes on both sides of $s=\ell/(A_*-2)$ gives
$Ss+(1-2\theta)\ell\ge\min(A_*s,\ell+2s)+\lambda s$.
The last exponential factor covers $s^2$, proving the claim.

\para{A Probability Law Throughout the Comparison.} Let $H_*=a_\alpha(2Mq)^2$, $\epsilon=H_*\|\nu\|_{\rm TV}$ and use
\[
 \mu_{\rm aux}(\upsilon)=R_1*(H_*|\nu|+\upsilon\nu),\qquad 0\le\upsilon\le H_* .
\]
Here $*$ denotes convolution. The measure is nonnegative with mass $\epsilon$ and $|X_i|\le1+S$. For any such family with $\epsilon\le1/2$, differentiate the original likelihood, writing each shift from an ordinary atom. This gives
\[
 (1-\epsilon)(1-p)\mathcal L_\upsilon
 =\E\!\left[\sum_{i\in D_{\rm all}}\int e^{tw_i-b_it^2/2}\,\dd\nu(t)\ \middle|\ H\right].
\]
The comparison just proved and $\sum b_i\lesssim z$ imply $\mathcal L_\upsilon\ge-Kz$ and $\Phi(H)\le K[(1-\epsilon)(1-p)\mathcal L_\upsilon+Kz]$. Replacing the coefficient by one costs at most another $Kz$ for negative derivatives. Thus Lemma~\ref{lem:curvature} gives history-independent $1\le a_\alpha,A_\alpha\le Ce^{C\alpha}$, chosen independently of the reserve mass, with
\begin{equation*}
 \boxed{\mathcal L_{pp}+a_\alpha\mathcal L_\upsilon\ge-A_\alpha z.}
\end{equation*}

\para{Two Comparisons.} Include the seed in $P_{p,\upsilon}$ and set $J(p,\upsilon)=\KL(P_{p_s,0}\Vert P_{p,\upsilon})$. Average the differential inequality for $\mathcal L$ under the source including the seed before choosing targets. Then $J\ge0$, $J(p_s,0)=0$, $J_{pp}+a_\alpha J_\upsilon\le A_\alpha z$. Finite support, positive ordinary mass and finite-horizon Gaussian likelihood moments for bounded predictable rows justify differentiation (one-sided at boundaries).

Take $p_s$ strictly between $p_0,p_1$ and $L=|p_1-p_0|$, with $a_\alpha L^2\le H_*$. On the rectangle up to this height, $F=2A_\alpha z[(p-p_0)^2-\upsilon/a_\alpha]$ is nonpositive on top and at $p_0$. If $J>F$ everywhere at $p_1$, $J-F$ has a negative minimum (test the source) away from these edges. There its second $p$ derivative and first $\upsilon$ derivative are nonnegative, contradicting the bound $-A_\alpha z$ for their weighted sum when $z>0$ (use a positive perturbation at zero). Hence $\min_\upsilon J(p_1,\upsilon)\le2A_\alpha zL^2$. Use $(p_0,p_s,p_1)=(q/2,q,Mq),(2Mq,Mq,q)$ with fixed $M\ge2$, $2Mq\le1/2$ and $\epsilon\le C_M e^{C\alpha}q^{1+\theta}\le q/(1+S)^2$ as ensured in Appendix~\ref{ap:transfer}. This gives deterministic shifts $\upsilon_i\le C_M e^{C_M\alpha}q^2$ satisfying
\begin{equation}\label{eq:twokl}
 \KL(P_{q,0}\Vert P_{Mq,\upsilon_1})+\KL(P_{Mq,0}\Vert P_{q,\upsilon_2})
 \le C_M\exp(C_M\alpha)zq^2 .
\end{equation}

\subsection{Bounded Observations}\label{ap:transfer}
To prove \eqref{eq:otherLB} in Section~\ref{sec:necessary} for $m=1$, we transfer the Gaussian comparison in Appendix~\ref{ap:quadratic} to bounded trial outcomes. A single additive error for the full history could exceed the failure or overrun probability. We therefore compare the two observation laws one row at a time.

Take centered noise on $[-1/128,1/128]$ of variance $s^2>0$. Let $g_k,G_k$ be the density and CDF of $k$ independent copies summed and divided by $s\sqrt k$. Compare $q_a(x)=g_k(x-a)$ with the density $p_a$ of a transformed $N(a,1)$. Use the identity for arbitrary shifts with $b'=1$, or $G_k^{-1}\circ\Phi_{\rm N}$ for $|a|\le1$ with $b'=a^2$. We construct noise giving squared Hellinger distance $O(b'k^{-10})$ for large $k$ and sets $E_a$ satisfying
\begin{equation*}
 P_a(E_a^c)\le Cb'\exp(-ck),\qquad
 \int_{E_a}p_a^2/q_a\le1+Cb'k^{-10}.
\end{equation*}

\para{Moment Matching.} For a smooth cutoff to the fourth power $\chi$, supported on $[-1,1]$, positive inside and one near zero, take density $\varphi(x)(\chi(x/J)+\chi(x)\sum_{j=0}^{13} c_jx^j)$ before rescaling. Match standard normal moments through degree thirteen. The Gram matrix under $\chi\varphi$ is positive definite and missing moments vanish as $J$ grows, so $c_j\to0$, ensuring positivity on the interior for fixed large $J$. Rescale to the stated support. The fourth power bounds the fourth score moment even under small exponential tilts.

For a normalized sum the score is the conditional mean of the normalized sum of scores by convolution. Independence and centering bound its fourth moment for any mix of standardized noise, its small centered tilts and centered normals of comparable variance. This bounds the density derivative in $L^1$ and hence the density in supremum norm. Splitting into $j+1$ comparable blocks and differentiating $j$ distinct blocks bounds any fixed $j$th derivative in supremum norm.

For a sufficiently small fixed $c_2>0$ we claim that throughout $|x|\le3c_2\sqrt k$,
\begin{equation*}
 |G_k(x)-\Phi_{\rm N}(x)|+|g_k(x)-\varphi(x)|+|g_k'(x)-\varphi'(x)|
 \le C k^{-6} e^{-0.48x^2},\qquad g_k(x)\ge c e^{-0.51x^2}.
\end{equation*}
Replace one standardized summand at a time by a normal. Tilt the remaining variables at $\lambda=x/\sqrt k$, with moment generating functions at most $\exp(0.505\lambda^2)$ for small $c_2$. Undoing the tilt on their normalized density $h_0$ gives $|h_0^{(j)}(x-\theta z/\sqrt k)|\lesssim_j(1+|x|^j)\exp(-0.495x^2+3c_2|z|)$ for $0\le\theta\le1$ by the derivative bounds. Taylor expansion in $z/\sqrt k$ cancels through degree thirteen for all three comparisons, leaving $O(k^{-7}e^{-0.48x^2})$ per replacement by exponential moments. For the lower bound tilt instead at $\kappa'(\lambda)=x/\sqrt k$ for the noise log moment generating function $\kappa$. The same argument to degree two at the tilted mean gives density within $O(k^{-1/2})$ of the matching normal with variance bounded above and away from zero. Undoing the tilt costs exponent $-x^2/2+O(|x|^3/\sqrt k)$, as required.

\para{One Truncation for Both Maps.} Take $D=\{|x|\le c_2\sqrt k\}$ for the quantile map and $D=\{|x-a|\le c_2\sqrt k\}$ for the identity. We show $\int_D\frac{(p_a-q_a)^2}{q_a}\le C b'k^{-12},\quad \int_{D^c}(\sqrt{p_a}-\sqrt{q_a})^2\le C b'e^{-ck}.$ The identity case follows from the Gaussian approximation for $g_k$ at $x-a$ and exponential tails. For $w=\Phi_{\rm N}^{-1}\circ G_k$, $p_a(x)=g_k(x)e^{aw(x)-a^2/2}$. Integrating the lower bound one unit toward each tail gives both probabilities at least $ce^{-0.53x^2}$ on $D$, so $|w|\lesssim1+|x|$ and $|w-x|\lesssim k^{-6}e^{0.05x^2}$ by normal tails and the mean value theorem. Comparing $(w-a)p_a$ and $-g_k'(x-a)$ with $(x-a)\varphi(x-a)$ gives $|\partial_a(p_a-q_a)|\lesssim k^{-6}e^{-0.39x^2}$ for $|a|\le1$. Integrate from zero using $p_0=q_0$ and $q_a\gtrsim e^{-0.55x^2}$. On $D^c$ both laws have exponentially small mass (use the normal likelihood ratio for $p_a$). The score bound for the sum and the normal score give bounded fourth moments for both shifts, since $w(X)\sim N(a,1)$ under $p_a$. Thus the square-root derivatives have exponentially small $L^2(D^c)$ norm by Cauchy--Schwarz. Integrate again from zero.

On $D^c$ the squared root difference controls $p_a$ where $p_a>2q_a$ and $(p_a-q_a)^2/q_a$ elsewhere. Taking $E_a=D\cup\{p_a\le2q_a\}$ and integrating $p_a^2/q_a=2p_a-q_a+(p_a-q_a)^2/q_a$ proves the stated bounds on $P_a(E_a^c)$ and the truncated second moment and the Hellinger bound.

\para{Sequential Transfer.} For row $j$ from trial $t'$, write $\tilde k_j=k_{t'}$ and $d_j=h_{\tilde k_j}$. Use the quantile map if the predictable bound $a_j^*=Cud_j/\sqrt{\tilde k_j}\le1$ and the identity otherwise, fixing a default action on impossible histories. Over $2t$ rows, $b'_j\le\min(1,(a_j^*)^2)\le Cu^2(h/l)^2 \tilde k_j$ and $\tilde k_j\ge l$ give $\sum_j b'_j \tilde k_j^{-10}\lesssim zh\,l^{-10}$ and $\sum_j b'_j e^{-c\tilde k_j}\lesssim zh e^{-c'l}$. For $z\lesssim h\log(\ee h)$ and large $l$, discarded probabilities sum to $O(e^{-c''l})$ and conditional second-moment bounds multiply to at most two. Iterating Cauchy--Schwarz on the kept histories and multiplying conditional affinity bounds gives
\begin{equation*}
 P_{\rm G}(E)\le\sqrt{2P_{\rm bd}(E)}+C e^{-cl},\qquad
 \|P_{\rm G}-P_{\rm bd}\|_{\rm TV}=o(1).
\end{equation*}
We give the policy the transformed rows and use the raw history to bound the information in them. Conditioning on truth and applying Jensen extends both comparisons to joint laws with a common prior.

\para{Deadline Event.} For Lemma~\ref{lem:lower} we need a posterior bound valid for every data-dependent bid plan.

Suppose a prior $\mu$ has $\E\exp(v^\top X)\le\exp(\|v\|^2/2)$ and the Gaussian design has trace at most $z_0$. For fixed history let $p_x$ be the likelihood at $x$, $p$ its mixture and $Q$ the mixture under $N(0,2\,\mathrm{Id})$. Write $\pi$ for the posterior and $K_H=\KL(\pi\Vert\mu)$. We claim
\begin{equation*}
 \Pr(K_H>2z_0+2y)\le e^{-y}.
\end{equation*}
The Gaussian integral with $B=A^\top A$ gives $\log(p_x/Q)\le\tfrac12\log\det(\mathrm{Id}+2B)+\|x\|^2/4$ by translating by $x$ and dropping a hyperbolic cosine bounded below by one. For $\bar x=\E_\pi X$, the entropy inequality gives $\|\bar x\|^2\le2K_H$. By concavity, $K_H=\E_\pi\log(p_X/p)\le\log(p_{\bar x}/Q)+\log(Q/p)\le z_0+K_H/2+\log(Q/p)$. Apply Markov to $Q/p$. For \eqref{eq:mix} rescale $X,A$ by $8/25,25/8$.

Use $Y=L_\delta+L_\beta$, $T_0=\min(Y/d^2,\sqrt{nY})$, $x=T_0/h$. It suffices to prove $z\gtrsim h\log(1+x)$, by Appendix~\ref{ap:closed}. The case $Y\ge n$ follows from \eqref{eq:baseLB}. Otherwise \eqref{eq:commLB} gives $z\gtrsim\sqrt{T_0Y}$ since $\sqrt{T_0Y}\le\min(Y/d,(nY^2)^{1/3})$. Suppose $z<c h\log(1+x)$ and put $q=d+\sqrt{(1+z)/n}$, $a'=z/T_0$. Then $q\lesssim a'$ and $zq^2/Y\lesssim a'+(a')^2$. For each fixed $K$, choosing $c$ sufficiently small gives $\exp(Kz/h)(q+zq^2/Y)\lesssim_K c$ since $\sqrt{1+x}\log(1+x)/x$ is bounded. Also $xY/h\lesssim c^2\log^2(1+x)$, so $Y/l\lesssim c^2$, $x\lesssim h^2$ and $z\lesssim h\log(\ee h)$. The contradiction regime has large $l$.

Take large constants $C_L,C_H$ and then still larger $M$ and define $p_0=\lfloor n/2\rfloor,\quad r_0=2-d-C_Lq,\quad r_+=2+C_H\sqrt{(1+z)/n}$.
Each pair draws \eqref{eq:mix} independently. Use means $(1/2\pm ur_0X_i,1/2\mp ur_0X_i)$ and forecasts $(1/2,1/2)$, also the singleton means. Take $B=n$ and $\tau=(1/2-ur_+)/(1/2+ur_+)$. Add independent bounded noises as above. Since $|X_i|\le25/8$, $1\le r_0\le2$ and $r_+\le3$, each sample differs from $1/2$ by at most $25/64+1/128<1/2$. Each Gaussian row has at most $d_j$ nonzero entries of magnitude at most $Cu/\sqrt{\tilde k_j}$. Its squared norm is $O(I)$, so the trace is $O(z)$ and we may take $\alpha=Ctu^2/l=Cz/h$ to cover three copies. The preceding bound on $\exp(Kz/h)q$, with $K$ chosen large relative to $1/\theta$, ensures $\epsilon(1+S)^2\le q$ for small $c$. Both $\ell$ and $T_*$ can be made arbitrarily large. Thus \eqref{eq:twokl} charges an arbitrarily small multiple of $Y$ in total for $(q,0)\longrightarrow(Mq,\upsilon_1)$ and $(Mq,0)\longrightarrow(q,\upsilon_2)$.

The auxiliary branch contributes at most $q$ to the second moment. At either low endpoint $p=q$ we have $r_0^2\E X_i^2\le(2-d-C_Lq)^2(1+9q)\le(2-d)^2-c_Lq$. Here $d<1/4$ and $\eta\ge2-d$. Boundedness and variance $O(q)$ of $X_i^2$ give exceptional prior mass $\exp(-\Omega(nq))$ by Bernstein. At either high endpoint $p=Mq$, except with probability $\exp(-\Omega(nq))$, at least a fraction $Mq/4$ belong to the triple branch and at most $2q$ to the auxiliary branch, by binomial tails. Even if the latter have zero magnitude, $\sum_i|X_i|\ge p_0(1+Mq/2-2q)$. Hence $r_0\sum_i|X_i|\ge r_+p_0$ and choosing the favorable side of each pair is feasible. Write $M_y=\sum_i y_i$ and $U=\sum_i r_0X_i(y_{2i-1}-y_{2i})$. Since $V=M_y/2+uU$ and $P-\tau V=(1+\tau)u(r_+M_y-U)$, elimination as in \eqref{eq:corr} forces $U\ge r_+p_0-n\ge c' C_H\sqrt{n(1+z)}$. Given the magnitudes, signs are fair. For any fixed bid plan the prior success probability is at most $\exp(-K_0(1+z))$ for an arbitrarily large fixed $K_0$ by choice of $C_H,M$, using $nq/(1+z)\ge1/q$. With $y=z+\log100$ in the tail bound for $K_H$, all but probability $\exp(-z)/100$ of histories have posterior entropy $O(1+z)$. On each such history \eqref{eq:binary} bounds every bid plan's posterior success probability by $1/16$ for large $K_0$.

We consider the timely event $E=\{T\le t\}$. In the bounded experiment $P_L(E^c)\le\exp(-L_\beta)+\exp(-\Omega(nq))$ and $P_H(E\cap\text{failure})\le\exp(-L_\delta)$. The latter probability under the Gaussian law is at least $(15/16)(P_H(E)-\exp(-z)/100)$. Since $nq\ge1+z$ and $z\gtrsim Y$, the sequential transfer bound gives in the Gaussian experiments $P_L(E)\ge3/5,\quad P_H(E)\le2/5,\quad P_L(E^c)\le Ce^{-c'L_\beta},\quad P_H(E)\le Ce^{-c'L_\delta}.$ The constant gaps use total variation, the small probabilities use the truncated second moment. Binary entropy along the two arrows now costs $\Omega(L_\delta)$ and $\Omega(L_\beta)$, respectively, using the constant gaps for bounded exponents. This contradicts \eqref{eq:twokl} and proves the logarithmic term.

\subsection{Multiple Bid Levels}\label{ap:interpolation}
To prove \eqref{eq:otherLB} in Section~\ref{sec:necessary} for $m\ge2$, we must account for policies that offset a poor choice of platforms by raising their bids. We hide a profitable increase among the higher bids. We couple two priors on bid increases to the first-bid orientations and bound what an adaptive search can learn. For small $q$, use $L,N,A,R,D_1,E_1$ from Appendix~\ref{ap:batch} at $\varpi=q$ and put $L_*=L+N$. With $J_1=\max(1,A/E_1)$ and $S_1=R+J_1 E_1$, assume $B'=tu^2q^2/l\le B_0=cS_1/(D_1J_1^4)\asymp\fr_m(L).$ At one position draw $\theta$ with equal probabilities on $\{2,\ldots,m\}$ and set
\[
 d_j(v,w)=
 \begin{cases}
 (0,0),&j<\theta,\\
 (10+w,7+6w),&j=\theta,\\
 (v,6v),&j>\theta .
 \end{cases}
\]
Under a common reference law take at most $2t$ scalar observations with predictable levels $j_s$ and columns $c_s\in\{1,2\}$. The adapted scores $X_s$ vanish at omitted positions and satisfy $\E_{s-1}X_s=0$, $|X_s|\le Cq$, $\E_{s-1}X_s^2\le Cu^2q^2/l$. Let $F(v,w)$ be the expectation of a statistic in $[-1,1]$ under likelihood $\prod_s(1+X_s d_{j_s,c_s}(v,w))$, averaging over $\theta$ and the policy seed. Both the reference and statistic are parameter independent. Put $J=\lceil KJ_1\rceil,\quad W=C_0J^2,\quad V=4(W+20),\quad X=B_0V^2,\quad H=\log(L_*/X),\quad V_e=2V\cosh(H/2).$ Write $\mathcal D=[V,V_e]\times[4,W]$.

We need the same priors for all the statistics in this class. This lets us change the distribution of a hidden upgrade even when the policy chooses bids adaptively.

\begin{lemma}[Priors for a hidden bid level]\label{lem:hidden-priors}
Fix a sufficiently small $\epsilon_0>0$. For sufficiently small $q$ and $B'\le B_0$ with the constants chosen as in the proof, we can choose two probability measures $\pi_+,\pi_-$ independently of the statistic. The measure $\pi_+$ puts half its mass at $(V,0)$ and the rest on $\mathcal D$, while $\pi_-$ is supported on $\mathcal D$. Every $F$ in the class above satisfies
\begin{equation}\label{eq:priors}
 \left|\int F\,d(\pi_+-\pi_-)\right|\le\epsilon_0 q .
\end{equation}
\end{lemma}
\begin{proof}
We bound the dependence on $w$, interpolate on the rectangle and then choose a common pair of priors by convex separation.

\para{One Reference Law for All Hidden Levels.} By conditional second moments the polynomial $F$ satisfies $|F(v,w)|\le\exp(CB'(1+|v|^2+|w|^2))$ for complex arguments. On the imaginary axis we save a factor $m$ after subtracting an affine function of $w$. For $q(|y|+1+|w|)$ sufficiently small there exists $L_y$ affine in $w$ with
\begin{equation*}
 |F(\mathrm i y,w)-L_y(w)|\le\frac Cm\exp\!\left(CB'(y^2+(1+|w|)^2)\right).
\end{equation*}

Put $D=\sum_s X_s^2$ and $S_{\theta,c}=\sum_{s:j_s=\theta,c_s=c}X_s$. For small $\lambda q$, $\E_0 e^{\lambda^2D}+\E_0\cosh(\lambda\|S\|)\le 2e^{C\lambda^2B'}$. Indeed $e^{\lambda^2X_s^2}\le1+2\lambda^2X_s^2$ and the Hessian norm of $\cosh(\lambda\|x\|)$ is at most $\lambda^2\cosh(\lambda\|x\|)$. Conditional centering cancels the linear Taylor term, so both expectations grow by factors at most $1+C\lambda^2u^2q^2/l$ per observation.

At $v=\mathrm i y$ the product above $\theta$ has modulus at most $e^{Cy^2D}$. At $\theta$ the log product is $z_\theta+O(b^2D_\theta)$ with $b=1+|w|$, $z_\theta=(10+w,7+6w)^\top S_\theta$, $D_\theta=\sum_{s:j_s=\theta}X_s^2$. Replacing this product by $1+z_\theta$ defines $L_y$ after averaging. Summing absolute remainders including other factors costs at most $Cb^2(\|S\|^2+D)\exp(Cb\|S\|+C(b^2+y^2)D)$. Absorb the prefactor into the exponential, apply Cauchy--Schwarz with both moment bounds and divide by $m-1$ to obtain the affine approximation bound.

\para{One Contour for All Interpolation Degrees.} Interpolate $F(v,\cdot)$ at $j+1$ Chebyshev extrema of $[4,W]$ and evaluate at zero, calling the result $P_j(v)$. The weights sum to one and have absolute sum $|T_j((W+4)/(W-4))|\le e^{Cj/\sqrt W}$ by alternation. Take $C_0$ large so this is at most $1.1$ for $j=J$. Put $G_j=P_{j+1}-P_j,\quad j\ge J,\quad \Lambda=\osc_{\mathcal D} F+\epsilon_0 q$.
Each difference kills all polynomials through degree $j$, in particular $L_y$. For a fixed large $M_0$, use Cauchy's formula on the same circle $|w|=W\exp(M_0+E_1/8)$ for every $j$. The Taylor remainder on $|w|\le W$ costs at most twice the supremum on the circle times $\exp[-j(M_0+E_1/8)]$. Since $B'W^2\le X$ and $e^{E_1/4}\lesssim D_1^{1/4}$, this gives
\[
 \frac{|G_j(v)|}{Ce^{Cj/\sqrt W}}\le
 \begin{cases}
 \Lambda,&v\in[V,V_e],\\
 e^{CB'(1+|v|^2+W^2)},&v\in\mathbb C,\\
 m^{-1}\exp(CB'y^2+C_{M_0}D_1^{1/4}X-j(M_0+E_1/8)),&v=\mathrm i y,\ |y|\le V_e .
 \end{cases}
\]

Here $X\asymp c S_1/D_1$ for fixed $K,C_0$ and $A+R\le S_1\lesssim L_*$. Since $L_*\le3L$ for $N\le2L$ and $D_1=E_1=J_1=1$, $S_1\asymp L_*$ otherwise, $\log(L_*/S_1)\le D_1+C$. Thus small $c$ gives $H\ge2$ and $(D_1^{1/4}+H)X\lesssim c(1+|\log c|)S_1$. Also $B_0 V_e^2\lesssim L_*$ and $V_e$ grows at most polynomially in $L$ (bounded for $N>2L$). Hence $q(V_e+W e^{M_0+E_1/8})=o(1)$ as required by the affine approximation on the imaginary axis.

\para{Transport to the Special Point.} On $0\le a\le\pi$, $|b|\le H$ put $v=2V\sin((a+\mathrm i b)/2)$. The left and right edges map to the imaginary axis and to $[V,V_e]$, respectively. The point $v=V$ is $(\pi/3,0)$. Write $u_j=\log|G_j(v)/\Lambda|$, $D_j'=R+jE_1$. Using $\log(1/(mq))=A-R-1$, $A\le jE_1/K$ and $X\cosh H\lesssim L_*$ gives $u_j(0,b)\le-12j-D_j'/32+CX\cosh b,\quad u_j(\pi,b)\le j,\quad u_j(a,\pm H)\le C'(L_*+j)$.
Choose $M_0$ large, then $K,C_0$ large and finally $c$ small, using $S_1\le D_j'$ to absorb $C_{M_0}D_1^{1/4}X$.

Interpolate the constant parts on the two vertical edges linearly in $a$ and add the harmonic function $C''X(1+D_j'/L_*)\, \frac{\cos(\lambda(a-\pi/2))\cosh(\lambda b)}{\cos(\lambda\pi/2)}, \quad \lambda=1-1/H .$ On the vertical edges the added term is at least $C''X\cosh b/\ee$, and on the horizontal edges at least $C''(L_*+D_j')/(2\ee)$. Take $C''$ sufficiently large independently of $c$ and apply the subharmonic maximum principle. At the target the extra cost is $O(XH(1+D_j'/L_*))$, at most $D_j'/96$ for small $c$ since $S_1\lesssim L_*$ and $S_1\le D_j'$. Hence $u_j(\pi/3,0)\le-3j$ for every $j\ge J$.

At $v=V$, $P_j(V)\to F(V,0)$ by the Taylor bound on $|w|=2W$ and $e^{C/\sqrt W}<2$. Summing the differences gives $|F(V,0)-P_J(V)|\le\Lambda/100$. The negative mass of the initial weights is at most $0.05$, hence $F(V,0)\le\max_{\mathcal D}F+0.05\operatorname{osc}_{\mathcal D}F+0.02\Lambda$.
For probability measures $\mu,\nu$ on $\mathcal D$ the minimum of $F(V,0)+\mu F-2\nu F$ is therefore at most $\epsilon_0q$. The statistic class is closed under pre-randomization and negation. If finitely many inequalities could not hold simultaneously, convex separation would give a violating convex combination. Weak compactness of pairs of measures on the compact rectangle and continuity give one pair for the entire class. Take $\pi_+=(\delta_{(V,0)}+\mu)/2$ and $\pi_-=\nu$. This proves \eqref{eq:priors}.
\end{proof}

\para{Deployment in the Hidden-Level Market.} To prove \eqref{eq:otherLB} it suffices by Appendix~\ref{ap:closed} to show $IQ_\eta(\beta)\gtrsim\min(nq^2,h\fr_m(L)/q^2)$ for small $q$ and $(2-\eta)_+\le c_0q$, taking $q$ a large constant times $\varrho$. The baseline covers constant $\varrho$ since $h(1+N)\lesssim D$, and also $l\le3n/4$ or bounded $nq^2$. Assume $l>3n/4$, $nq^2$ large, $z<c'nq^2$ and $B'=zq^2/h\le B_0$.

Add a common control atom, taking $\widetilde\pi_\pm=2\pi_\pm/3+\delta_{(V,4)}/3$. The positive prior has mass $1/3$ at the special point and at least $1/3$ at the control. The negative prior has no special mass. Pair the platforms as before with $d_0=\lfloor n/2\rfloor$, $d_L=\lfloor n/4\rfloor$. Give the first $d_L$ pairs base $\mu_i=6u$ and all others including the singleton $\mu_i=0.55$. Draw independent orientations with opposite signs $\varsigma_i$ in a pair and zero on the singleton. Put $a=(2-(2-\eta)_+)u$. Forecast $(\mu_i,\mu_i)$ and use means $(\mu_i+a\varsigma_i,\mu_i-a\varsigma_i)$, always in the class.

Put $\rho=uq^6/(1+N)$. On high-base platforms increments at $j\ge2$ are $(1,2)\rho j/m$. On low-base platforms draw $(v,w)$ independently from $\widetilde\pi_\pm$ according to the sign and independently draw a hidden level $\theta$ with probability $1/(m-1)$ per level in $\{2,\ldots,m\}$. Use increments
\[
 \begin{cases}
 (1,\kappa_i)\rho j/m,&2\le j<\theta,\quad \kappa_i=(\mu_i-a \varsigma_i)/(\mu_i+a \varsigma_i),\\
 (10+w,7+6w)u q,& j=\theta,\\
 (v,6v)u q+(1,12)\rho j/m,& j>\theta .
 \end{cases}
\]
The low-base positive first slope tends to $1/2$ and the slope into the hidden level is at least $7/10-o(1)$. The negative first slope is at most $2$ and $w\ge4$ gives hidden slope at least $31/14-o(1)$. The latter slopes are below six, with numerator gap $53uq+O(\rho)$. The next slope is between six and twelve since its unperturbed value is $6+53/(v-10-w)$. Later slopes equal twelve. The high-base first slope is at most $(0.55+2u)/(0.55-2u)<2$. Omit absent segments. All means are legal since $qV_e=o(1)$. We specify the observation laws below.

We take $\tau=2$ and budget $B=\sum_{j=1}^{d_0}(\mu_{2j-1}-a)+(1/3+1/100)7u q\,d_L$.
The count $N_0$ of special positions lies in $(1/3\pm1/100)d_L$ except with probability $2\exp(-\Omega(d_L))$. On this event, selecting the positive member of every pair at level one and upgrading only special positions to the hidden level is feasible. Unused budget is at most $0.14uq d_L$ and value minus payment is $2ad_0+3uq N_0$. Write $y_i$ for activation, $x_i$ for mass on the hidden bid, setting both to zero when late. Let $Z=\sum_i \varsigma_i y_i,\quad E=\sum_{i:\,\mu_i=6u,\ \varsigma_i=1} [\ind_{(V,0)}(i)(1-x_i)+\ind_{(V,4)}(i)x_i]$.
The special upgrade adds $3uq$ to value minus payment, the control loses $17uq$, and other changes improve it by at most $O(\rho)$. Thus any timely successful bid plan satisfies $2aZ+3u q(N_0-E)+C n\rho \ \ge\ 2a d_0+3u qN_0-0.14u q\,d_L-2nu$.
If $E\ge d_L/10$, then $Z\ge c_1nq$. Indeed the net margin is at least $0.16uq d_L$ whereas $2nu-2ad_0\le c_0nuq+2u$. Take $c_0$ small and $nq^2$ large.

\para{A Bounded Experiment.} For either column let $\Delta$ be its increment above level one and use opposite signs for the two columns, positive for value. Return $\mu_i-7u/2+5uC_i+2uD_i+N_i,\quad C_i\sim\mathrm{Bernoulli}(1/2\pm a\varsigma_i/(5u)),\quad D_i\sim\mathrm{Bernoulli}(1/2+\Delta/(2u)).$ Take independent draws within and across columns, platforms and times. On low-base platforms $N_i=0$. On high-base platforms use a centered density proportional to $\cos^2(16\pi x)$ on $[-1/32,1/32]$. Low-base draws lie in $[2.5u,9.5u]$, high-base draws within $3.5u+1/32$ of $0.55$. The means are as specified and both probabilities lie in $[0.1,0.9]$ for small $q$ since $qV_e=o(1)$. Since each panel contains at least $l>3n/4$ platforms and at most $2d_L$ have low base, at least $n/4$ independent noises enter each total.

Fix all parameters except one coin probability $p$. Write $b_*=5u$ for the first coin and $2u$ for the second. The conditional density of a total at a fixed past is $g_p=(1-p)g+p g(\cdot-b_*)$. Its score $Z=(g(\cdot-b_*)-g)/g_p$ is centered, bounded by ten and satisfies $\E_p Z^2\lesssim\|\sqrt{g(\cdot-b_*)}-\sqrt g\|_2^2 \lesssim u^2/l$.
Indeed the noise has finite Fisher information. The score for translating the sum is the conditional expectation of the average of the high-base noise scores given the total, by differentiating the convolution. Its second moment is $O(1/l)$, so integrate the derivative of the square root over the shift. Changing $p$ by $b$ has exact density ratio $1+bZ$ and relative entropy cost $O(b^2u^2/l)$ in either direction.

Removing the $\rho$ terms at one low-base position costs $O(\rho\sqrt{t/l})=O(q^5\sqrt{B'}/(1+N))=o(q)$ in total variation by the chain rule and Pinsker. Use upgrade probability $1/2$ as reference and expose the two columns successively with both actions fixed in advance. This gives the likelihood with $X_s=qZ/2$ and a reference independent of $\theta$. Thus Lemma~\ref{lem:hidden-priors} applies conditional on all other market parameters to statistics of history and seed. The deployed mass $x_i=x_{i,\theta}$ also depends on $\theta$ and needs a separate bound.

For $N<L/2$, $B'\lesssim L^{-3}$. With a common hidden level the special and control points differ by $(4,24)uq$ at just that level. The score bound gives history distance $O(\sqrt{B'})=o(1)$ for every choice of the other parameters. Given orientations, sample each positive low-base position independently from the special atom, the explicit control atom, or the remaining component, each with probability $1/3$. Let $D_i'$ equal $1,-1,0$, respectively. Then $E\ge N_0-\sum_i D_i'x_i$. For $i\ne j$ fix the other draws and all hidden levels and test the statistic $x_ix_j$ under the special and control choices at $i$. The distance bound gives $\E[D_i'D_j'x_ix_j]=o(1)$ with a common bound. The diagonal contributes at most $d_L$, so the sum has second moment $o(d_L^2)$. For $N\ge L/2$ compare the special point to the reference with no increments. Its likelihood $L_\theta$ satisfies $\E_0 L_\theta^2\le\exp(CB'V^2)$. By Cauchy--Schwarz and the fact that the squared bid weights sum to at most one, $\mathbb E_* x_i\le(m-1)^{-1/2}\exp(CB'V^2)+o(q)=o(1)$.
Indeed $B'V^2\le X\lesssim cN$ with sufficiently small $c$. Thus for $N\ge L/2$ the total weight on special upgrades is $o(d_L)$ in probability by Markov's inequality. In both regimes the count bound on $N_0$ now gives $\Prob(E\ge d_L/10)=1-o(1)$.

\para{Correlation on the Actual Law.} Given other orientations let $v_j$ be the history total variation for the two signs of pair $j$. First hold all increments fixed and swap only the two first-level coins. Intact pairs give exactly the same law because the unordered probabilities agree. A split costs $O(u^2/l)$ in relative entropy. Sum the expected splits under the original law before changing the increments. Each panel splits at most $n-l=h$ pairs and fixing the starting sign costs at most a factor two on averaging. The chain rule, Pinsker and Cauchy--Schwarz therefore give $O(\sqrt{nz})$ in total variation summed over pairs. Now switch the upgrade priors on the two positions using Lemma~\ref{lem:hidden-priors} and restore their small increments for the new signs. This yields $\sum_j\mathbb E v_j\le C\sqrt{nz}+Cn(\epsilon_0 q+o(q))$.
Lemma~\ref{lem:exposure} directly gives $\E|Z|\le\sqrt{d_0}+\sum_j\E v_j$. Choose $\epsilon_0,c'$ small and $nq^2$ large. Then $\Prob(Z\ge c_1nq)\le1/32$. Subtracting this and the exceptional count event leaves probability at least $1-1/32-o(1)>2/3\ge\delta+\beta$ of a late or failed answer, a contradiction.

\end{document}